\documentclass[a4paper,11pt]{article}
\pdfoutput=1
\usepackage{jheppub}
\usepackage{mathtools}
\usepackage{xcolor}
\usepackage{float}
\usepackage[T1]{fontenc}
\usepackage[normalem]{ulem}

\definecolor{SKdiss}{HTML}{0047AB}
\definecolor{SKnoise}{HTML}{C04B00}
\colorlet{revision}{black}
\newcommand{\rev}[1]{#1}
\newcommand{\readedit}[1]{#1}

\newcommand\dd{\mathrm{d}}
\newcommand\im{\mathrm{i}}

\title{Dissipative fractonic gauge theories}

\author[a]{Stephen Angus,}
\author[b]{Yuji Hirono,}
\author[c,d]{Genki Yoshimura}

\affiliation[a]{Center for Quantum Spacetime, Sogang University,\\
35 Baekbeom-ro, Mapo-gu, Seoul 04107, Republic of Korea}
\affiliation[b]{Institute of Systems and Information Engineering,
University of Tsukuba,\\
1-1-1 Tennodai, Tsukuba, Ibaraki 305-8573, Japan}
\affiliation[c]{Department of Physics, The University of Osaka,\\
1-1 Machikaneyama, Toyonaka, Osaka 560-0043, Japan}
\affiliation[d]{Graduate School of Science and Technology,
University of Tsukuba,\\
1-1-1 Tennodai, Tsukuba, Ibaraki 305-8573, Japan}

\emailAdd{sangus@sogang.ac.kr}
\emailAdd{hirono@iit.tsukuba.ac.jp}
\emailAdd{gyoshimura@kern.phys.sci.osaka-u.ac.jp}

\abstract{
Systems with fractons exhibit restrictions on the mobility of charges.
Gauge theories with such restrictions have been
constructed using higher-form symmetries whose charges do not commute
with spatial translations. So far, this approach has been developed
for nondissipative systems. In this work, we extend it to include
dissipation and thermal fluctuations using the Schwinger--Keldysh
formalism.
We illustrate the construction using gauge theories dual to Cosserat
elasticity---a theory of elastic media supporting both acoustic phonons
and local rotational modes---in two and three spatial dimensions.
Applying the resulting Schwinger--Keldysh effective theory to bending
waves along a screw dislocation in three dimensions, we calculate
their dispersion and damping and show that resonant coupling to a
gapped rotational mode can produce a second attenuation peak in
addition to the one due to transverse sound.
}

\begin{document}
\maketitle
\flushbottom

\section{Introduction}
\label{sec:introduction}

Symmetry provides a way to understand universal behavior shared by
systems with different microscopic dynamics. Effective field theory
describes such behavior at low energies and long wavelengths in terms
of the relevant degrees of freedom. Their symmetry transformations
constrain the allowed interactions, while the details of the microscopic
system enter through the coefficients of the effective action.

Higher-form symmetries extend this approach to systems whose charged
operators are supported on lines or surfaces, rather than at
points~\cite{Gaiotto:2014kfa}.\footnote{Pedagogical accounts of these
symmetries and their applications can be found in
refs.~\cite{Bhardwaj:2024,SchaferNameki:2024,Gomes:2023,BrennanHong:2023}.}
For example, in the case of Maxwell theory in four spacetime dimensions, Wilson and 't Hooft lines
are charged under electric and magnetic one-form symmetries. These line operators can
represent the trajectories of charged probes, while the photon, the
propagating mode of the gauge field,
can be understood as the
Nambu--Goldstone mode of the spontaneously broken one-form
symmetry~\cite{Lake:2018,Hofman:2018,Hidaka:2021}.
More broadly, generalized symmetries provide a framework
for characterizing phases of matter beyond local order
parameters~\cite{McGreevy:2023}.

In some gauge theories, charged probes can move only along particular
directions or are immobile in isolation. Such restrictions arise, for
example, from charge and multipole conservation in tensor gauge
theories~\cite{Pretko:2016lgv} and are a characteristic feature of
systems with fractons~\cite{NandkishoreHermele:2019,PretkoChenYou:2020}.
The interplay between multipole
conservation and translations can be organized through the multipole
algebra~\cite{Gromov:2019multipole}, while mobility restrictions can be expressed in
terms of the allowed configurations of line operators. The original
fracton--elasticity duality relates conventional two-dimensional
elasticity, described by the displacement field, to the scalar-charge
tensor gauge theory~\cite{Pretko:2017ga}. Disclinations and dislocations
map to gauge charges and dipoles, respectively, while the two phonons
map to the two gapless gauge-field modes. The bending dynamics of elastic
plates is dual to a tensor gauge theory with vector
charges~\cite{Manoj:2021plates}.
Fracton--elasticity duality has also been extended to supersolids
and superfluid vortex
crystals~\cite{PretkoRadzihovsky:2018supersolid,Nguyen:2020vortex}.

A symmetry-based construction of gauge theories with restricted line
operators was developed in ref.~\cite{Hirono:2024symmetry}. Its starting
point is a set of higher-form symmetries whose charges do not commute
with spatial translations, referred to as nonuniform higher-form
symmetries. Their algebra determines how the gauge fields mix under
gauge transformations and which combinations of the fields and their
derivatives are gauge invariant. In particular, gauge invariance can
restrict a Wilson line to extend only along specified spacetime
directions. The resulting theories reproduce scalar- and vector-charge
tensor gauge theories in suitable low-energy limits.\footnote{For a
related construction using coupled vector gauge theories, see
ref.~\cite{RadzihovskyHermele:2020}.} They also possess
magnetic symmetries, whose commutation relations with translations
constrain the corresponding magnetic charged operators. In this way,
the electric and magnetic mobility restrictions can be traced to the
underlying symmetry algebra.

The framework developed in ref.~\cite{Hirono:2024symmetry} applies to conservative
gauge dynamics.  In order to incorporate relaxation and fluctuations, the construction must be
extended beyond an ordinary single-copy action. A systematic framework
for doing so is the Schwinger--Keldysh (SK) effective field theory,
which represents real-time evolution on forward and backward time
contours~\cite{Crossley:2015evo,Haehl:2018,Jensen:2018}. The fields are doubled,
and couplings between the two contours encode dissipation and noise.
For a thermal initial state, the dynamical
\rev{Kubo--Martin--Schwinger (KMS) symmetry constrains the effective
action at successive orders in fields and derivatives; at quadratic
order, it gives the equilibrium relation between fluctuations and
response~\cite{Glorioso:2017fpd,GloriosoLiu:2016}.} Meanwhile, coset methods
provide systematic constructions of non-equilibrium effective actions
and their thermal symmetry constraints~\cite{AkyuzGoonPenco:2024}.  A review of this
framework is given in ref.~\cite{LiuGlorioso:2018}. Applications include
the dissipative dynamics of Nambu--Goldstone
modes~\cite{MinamiHidaka:2018dissipative,Hongo:2021}. The SK approach has been
applied to photons associated with a spontaneously broken higher-form
symmetry~\cite{Yoshimura:2026photons}, while higher-form symmetries have
also been used to formulate dissipative hydrodynamics, including
magnetic-flux transport~\cite{Grozdanov:2017,Armas:2018}. Effective-action
constructions using higher-form symmetries can also describe magnetohydrodynamics and dual solids~\cite{GloriosoSon:2018mhd,Landry:2021higherform}, and
viscoelastic hydrodynamics admits an equivalent formulation in terms
of higher-form superfluids~\cite{ArmasJain:2020viscoelastic}.
Dissipative dynamics in higher-rank
gauge theories has also been studied from a hydrodynamic
perspective~\cite{Qi:2023hydrodynamics}; meanwhile, charge and multipole
conservation lead to distinct hydrodynamic theories with slow
relaxation~\cite{GromovLucasNandkishore:2020hydro}.

In this paper, we formulate an SK construction for gauge theories
with nonuniform higher-form symmetries. We start from the gauge fields
and transformation laws specified by the symmetry algebra and
construct their SK action directly. We impose unitarity and dynamical
KMS symmetry on the action.
For each model, we organize the derivative expansion and classify the
reversible and dissipative terms allowed by the symmetries.
We also examine the magnetic symmetries and their
algebra with translations, making explicit how the restrictions on
charged operators enter the dissipative theory.

As concrete applications, we construct dissipative gauge theories dual
to Cosserat elasticity in two and three spatial dimensions. In a
Cosserat solid, a local element has an independent orientation in
addition to its displacement~\cite{Eringen:1999microcontinuum}.
As shown in ref.~\cite{Hirono:2022cosserat}, this theory arises
naturally from a coset construction retaining the fields associated
with broken spatial translations and rotations. The symmetry
combines the displacement gradient and local rotation into the
relative deformation of a material element. The resulting elastic
energy gives a gap to the rotational modes, and eliminating them
at low energies recovers conventional elasticity.
We retain the rotational modes and consider a regime in which their
gap lies within the range of validity of the effective theory, allowing the dissipative response of all modes to be studied in tandem. 

In two spatial dimensions, the full Cosserat theory is dual to the
monopole--dipole gauge theory: the displacement and local rotation
are represented by coupled one-form gauge
potentials~\cite{Gromov:2019cosserat,Hirono:2022cosserat,Hirono:2024symmetry}.
Both descriptions contain two acoustic modes and one gapped
rotational mode. At long wavelengths and frequencies below the
rotational gap, integrating out this mode gives conventional
elasticity on the elastic side and the scalar-charge gauge theory
on the gauge side. The low-energy limit therefore reproduces the
earlier duality of ref.~\cite{Pretko:2017ga}. The surviving spatial
gauge field is a symmetric tensor $A_{ij}$ with transformation
$\delta A_{ij}=\partial_i\partial_j\alpha$, where $\alpha$ is the
scalar gauge parameter. Working with the parent monopole--dipole
theory allows us to study the dissipative dynamics of the rotational
mode together with this acoustic sector.

In three spatial dimensions, the defects are lines and
couple to two-form gauge potentials through their
worldsheets~\cite{Beekman:2017dual3d}.  We derive the SK action and the complex
frequencies of the collective modes, retaining both the acoustic and
rotational sectors. The three-dimensional action and spectrum include
all eight electric and magnetic loss channels at the specified order. The dual formulation also expresses the relations
between dislocation and disclination currents as consequences of
gauge invariance.
In all, these
two examples demonstrate the construction for point defects and line
defects, respectively.

We further study waves propagating along a screw dislocation in three
spatial dimensions. The coupling between dislocation motion and elastic
waves is central to the dynamics and scattering of lattice
vibrations~\cite{Lund:2019dislocations}. We integrate out the bulk
fields of the Cosserat solid to obtain their contribution to the SK
action for the bending displacement of the line. Combining it with
the local defect action, we calculate the dispersion and attenuation
to leading order in the coupling to the bulk, retaining internal
dissipation and the associated thermal noise. In our numerical example,
the attenuation exhibits two peaks. The larger peak arises from
resonant coupling to transverse sound, while the smaller one is due
to a gapped mode in which the material rotates about the bulk wave
vector.

The rest of the paper is organized as follows. In
section~\ref{sec:nonuniform-symmetries}, we review nonuniform higher-form
symmetries, their gauge-field realization, and the associated mobility
restrictions. Section~\ref{sec:sk-construction} presents the SK
construction at a general level: field doubling, gauge transformations,
\rev{the constraints on the effective action, and dynamical KMS symmetry.} We apply this
framework to the monopole--dipole theory in $2+1$ dimensions in
section~\ref{sec:monopole-dipole} and to the two-form theory in $3+1$
dimensions in section~\ref{sec:two-form-theory}.
Section~\ref{sec:dislocation-dynamics} is devoted to a study of bending
waves on dislocations and their attenuation. We conclude in section~\ref{sec:discussion}.
Technical details of the duality transformations, operator
classification, mode calculations, and numerical evaluation are
collected in the appendices.

\section{Nonuniform higher-form symmetries and fractonic gauge theories}
\label{sec:nonuniform-symmetries}

In this section, we review the construction of gauge theories from
nonuniform higher-form symmetries, following
ref.~\cite{Hirono:2024symmetry}. These symmetries have charges that
do not commute with spatial translations. We show how this symmetry algebra
determines the gauge transformations and restricts the motion of
electrically and magnetically charged probes.

\subsection{Mobility restrictions from the symmetry algebra}
\label{sec:symmetry-algebra}

Let $X$ be flat spacetime of dimension $D=d+1$. A continuous
$p$-form symmetry has a $(p+1)$-form current $j$ satisfying
$\dd \star j=0$. Its charge is supported on a closed
$(d-p)$-dimensional surface $S$,
\begin{equation}
 Q(S)=\int_S\star j .
 \label{eq:higher-form-charge}
\end{equation}
The symmetry acts on charged $p$-dimensional operators through linking
or intersection with the charge surface~\cite{Gaiotto:2014kfa}.
For a one-form symmetry, the charged operators are lines. 
When such a line is timelike and identified as a probe worldline,
restrictions on the line
therefore constrain the motion of the probe.

A symmetry is nonuniform when its charge has a nonzero commutator
with a spatial translation. Consider two mutually commuting one-form charges
$Q(S)$ and $Q'(S)$ on the same closed surface $S$ and a fixed spatial direction $x^i$. With $P_i$ the corresponding
translation generator, take
\begin{equation}
 [\im P_i,Q'(S)]=Q(S),\qquad [\im P_i,Q(S)]=0,\qquad [Q(S),Q'(S)]=0 .
 \label{eq:minimal-nonuniform-algebra}
\end{equation}
Here $i$ is fixed and is not summed; all other spatial translations
commute with both charges. This is the electric one-form algebra of the minimal gauge
theory considered in ref.~\cite{Hirono:2024symmetry}.

\rev{Let $j$ and $k$ be two-form currents constructed
from the dynamical fields.} To realize the algebra in
eq.~\eqref{eq:minimal-nonuniform-algebra}, we introduce an explicit
dependence on $x^i$ in the second charge,
\[
 Q(S)=\int_S\star j,\qquad
 Q'(S)=\int_S(\star k-x^i\star j).
\]
Conservation of both charges requires the two integrands to be
closed. Using $\dd\star j=0$ in $\dd(\star k-x^i\star j)=0$, we obtain
\begin{equation}
 \dd\star j=0,\qquad
 \dd\star k-\dd x^i\wedge\star j=0 .
 \label{eq:minimal-current-conservation}
\end{equation}
\rev{When a translation acts on the dynamical fields, the response of
$Q'$ differs from the translation of its integration surface by a term
from the explicit factor $-x^i$. This term integrates to $Q$, giving
$[\im P_i,Q']=Q$, as we will see explicitly in terms of gauge fields in section~\ref{sec:electric-magnetic-symmetries}.}

We consider a phase in which the two continuous one-form symmetries
are spontaneously broken. The associated Nambu--Goldstone fields are
one-form gauge potentials, which we denote by $a$ and
$a'$~\cite{Hirono:2024symmetry}. We seek an effective action $I[a,a']$
whose equations of motion reproduce the conservation laws in
 eq.~\eqref{eq:minimal-current-conservation}. Under independent
variations of the two potentials, the variation of the action can be
written, after integration by parts, as
\begin{equation}
 \delta I[a,a']=\int_X\left[
 \delta a\wedge\frac{\delta I}{\delta a}
 +\delta a'\wedge\frac{\delta I}{\delta a'}\right] .
 \label{eq:minimal-action-variation}
\end{equation}
To reproduce the conservation laws in
 eq.~\eqref{eq:minimal-current-conservation}, we require
\begin{equation}
 \frac{\delta I}{\delta a}=-\dd\star j,\qquad
 \frac{\delta I}{\delta a'}=-\dd\star k+\dd x^i\wedge\star j .
 \label{eq:minimal-action-euler-derivatives}
\end{equation}
Taking the exterior derivative of each side of
eq.~\eqref{eq:minimal-action-euler-derivatives} and using $\dd^2=0$, we find
\[
 \dd\frac{\delta I}{\delta a}=0,\qquad
 \dd\frac{\delta I}{\delta a'}=\dd x^i\wedge\frac{\delta I}{\delta a}.
\]
These identities hold for arbitrary field configurations.
Let $\lambda$ and $\sigma$ be scalar functions with compact support in
the interior of $X$. By Stokes' theorem and the identities above,
\begin{equation}
 \begin{aligned}
  0 &= \int_X \dd\left(\lambda\frac{\delta I}{\delta a}
                 +\sigma\frac{\delta I}{\delta a'}\right) \\
    &= \int_X \left[(\dd\lambda+\sigma\,\dd x^i)\wedge\frac{\delta I}{\delta a}
       +\dd\sigma\wedge\frac{\delta I}{\delta a'}\right] .
 \end{aligned}
 \label{eq:minimal-gauge-variation-reduced}
\end{equation}
Comparing the second line with the variation in eq.~\eqref{eq:minimal-action-variation}, we read off the
gauge transformations
\begin{equation}
 \delta a=\dd\lambda+\sigma\,\dd x^i,\qquad
 \delta a'=\dd\sigma ,
 \label{eq:minimal-gauge-transformations}
\end{equation}
with independent parameters $\lambda$ and $\sigma$. These
transformations follow from the conservation-law structure without
specifying the constitutive expressions for $j$ and $k$.

These transformations immediately constrain the motion of charged
probes. Consider a charged probe whose worldline $C$ is parametrized
by $x^\mu=x^\mu(s)$. The corresponding electric Wilson lines are
\begin{equation}
 W_q(C)=\exp\left(\im q\int_Ca\right),\qquad
 W'_{q'}(C)=\exp\left(\im q'\int_Ca'\right),
 \label{eq:minimal-electric-lines}
\end{equation}
where $C$ is closed, or endpoint charges are included. The second is gauge invariant for any contour, while the first acquires a
factor $\exp[\im q\int_C\sigma\,\dd x^i]$. For $q\ne0$, invariance under
arbitrary local $\sigma$ requires
\begin{equation}
 \left.\dd x^i\right|_C=0,
 \qquad\text{or equivalently}\qquad \frac{\dd x^i}{\dd s}=0 .
 \label{eq:minimal-electric-mobility}
\end{equation}
Thus a $Q$-charged probe cannot move in the $x^i$ direction, but can
move in the other spatial directions. In
three spatial dimensions it is confined to a plane. Introducing
additional charges with the same type of commutator for other
translations restricts those directions as well.

More generally, for higher-form charges $Q_A$ of the same degree
with the commutation relations
\begin{equation}
 [\im P_\ell,Q_A]=(T_\ell)_A{}^BQ_B,\qquad [Q_A,Q_B]=0 ,
 \label{eq:general-translation-algebra}
\end{equation}
translating the charge operators by $\delta x^\ell$ is equivalent to
displacing a probe by $-\delta x^\ell$. Displacing a probe with charges
$q_B$ by an infinitesimal $\delta x^\ell$ therefore changes its charges by
\begin{equation}
 \delta q_A=-\delta x^\ell\langle[\im P_\ell,Q_A]\rangle
 =-\delta x^\ell(T_\ell)_A{}^Bq_B .
 \label{eq:charge-change-under-translation}
\end{equation}
Since the charges are conserved, an isolated probe with charges $q_B$
can move with velocity $v^\ell$ only if
\begin{equation}
 v^\ell(T_\ell)_A{}^Bq_B=0\qquad\text{for every }A .
 \label{eq:algebraic-mobility-condition}
\end{equation}
Charged operators are therefore subject to the corresponding mobility
restrictions.

\subsection{Example: a minimal gauge theory}
\label{sec:electric-magnetic-symmetries}

We now construct a minimal gauge theory that realizes the
symmetry algebra in eq.~\eqref{eq:minimal-nonuniform-algebra} and then
examine its magnetic symmetries. For the gauge transformations in
eq.~\eqref{eq:minimal-gauge-transformations}, the gauge-invariant
field strengths can be introduced as
\begin{equation}
 f=\dd a-a'\wedge \dd x^i,\qquad f'=\dd a' .
 \label{eq:minimal-field-strengths}
\end{equation}
The mixed term in $f$ cancels the variation of $\dd a$. The field
strengths obey the Bianchi identities
\begin{equation}
 \dd f=-f'\wedge \dd x^i,\qquad \dd f'=0 .
 \label{eq:minimal-bianchi}
\end{equation}
From these field strengths, we construct the quadratic Maxwell-type action
\begin{equation}
 I[a,a']=-\frac{1}{2}\int_X\left(
 g^{-2}f\wedge\star f+g'^{-2}f'\wedge\star f'\right),
 \label{eq:minimal-maxwell-action}
\end{equation}
with positive couplings $g^2,g'^2$. Varying $a$ and $a'$ gives the source-free equations of motion
\begin{equation}
 \dd(g^{-2}\star f)=0,\qquad
 \dd(g'^{-2}\star f')-g^{-2}\dd x^i\wedge\star f=0 .
 \label{eq:minimal-electric-conservation}
\end{equation}
Comparing with eq.~\eqref{eq:minimal-action-euler-derivatives}, we
identify $j=g^{-2}f$ and $k=g'^{-2}f'$. The conserved electric one-form charges
on closed $(d-1)$-surfaces are
\begin{equation}
 Q(S)=\int_Sg^{-2}\star f,\qquad
 Q'(S)=\int_S(g'^{-2}\star f'-x^ig^{-2}\star f).
 \label{eq:minimal-electric-charges}
\end{equation}
The charge $Q'(S)$ is invariant under smooth deformations of $S$
that do not cross charged operators. To see this, write its integrand as
\begin{equation}
 \alpha\coloneqq g'^{-2}\star f'-x^ig^{-2}\star f,
 \qquad \dd\alpha=0,
 \label{eq:minimal-electric-closed-form}
\end{equation}
where closure follows from eq.~\eqref{eq:minimal-electric-conservation}.
The change in $Q'(S)$ under an infinitesimal deformation of $S$
generated by a vector field $v$ is the integral of the Lie derivative
$\mathcal L_v\alpha$. By Cartan's formula,
\begin{equation}
 \mathcal L_v\alpha
 =\dd(\iota_v\alpha)+\iota_v\dd\alpha
 =\dd(\iota_v\alpha),
 \qquad
 \int_S\mathcal L_v\alpha
 =\int_{\partial S}\iota_v\alpha=0 .
 \label{eq:minimal-cartan-integral}
\end{equation}
Here $\iota_v$ is the interior derivative, which contracts a form with
$v$. The last equality follows from Stokes' theorem and $\partial S=0$.
In particular, a rigid translation of $S$ along $x^i$ corresponds to
$v=\partial_i$, for which $\mathcal L_v\alpha=\partial_i\alpha$. Thus
\begin{equation}
    \int_S\partial_i(g'^{-2}\star f'- x^ig^{-2}\star f) = 0.
    \label{eq:total-translation}
\end{equation}
Under a translation generated by $P_i$, the fields in $\alpha$
transform while the explicit coordinate $x^i$ is held fixed.
Integrating over $S$ gives
\begin{equation}
 [\im P_i,Q'(S)]
 =\int_S\left\{\partial_i(g'^{-2}\star f')-x^i\partial_i(g^{-2}\star f)\right\}
 = \int_Sg^{-2}\star f=Q(S),
 \label{eq:minimal-electric-algebra}
\end{equation}
where in the second step we have used~\eqref{eq:total-translation}. Thus the electric one-form charges realize
eq.~\eqref{eq:minimal-nonuniform-algebra}. This demonstrates how explicit coordinate dependence is compatible
with locally conserved currents and topological symmetry operators
\cite{Hirono:2024symmetry}.

Magnetic charges instead follow from the Bianchi identities. Since
\begin{equation}
 \dd (f+x^if')=0,\qquad \dd f'=0,
 \label{eq:minimal-closed-magnetic-forms}
\end{equation}
we can define charges on a closed two-surface $S$ by
\begin{equation}
 Q^{\mathrm m}(S)=\frac{1}{2\pi}\int_{S}(f+x^if'),\qquad
 Q'^{\mathrm m}(S)=\frac{1}{2\pi}\int_{S}f'.
 \label{eq:minimal-magnetic-charges}
\end{equation}
Their algebra is
\begin{equation}
 [\im P_i,Q^{\mathrm m}]=-Q'^{\mathrm m},\qquad
 [\im P_i,Q'^{\mathrm m}]=0 .
 \label{eq:minimal-magnetic-algebra}
\end{equation}
As in the electric case, $P_i$ acts on the fields at fixed $x^i$.
Using $\int_S\partial_i(f+x^if')=0$, we obtain
\begin{equation}
 [\im P_i,Q^{\mathrm m}]
 =\frac{1}{2\pi}\int_{S}
 \left\{\partial_i f+x^i\partial_i f'\right\}=-Q'^{\mathrm m}.
 \label{eq:minimal-magnetic-algebra-derivation}
\end{equation}
Comparing eqs.~\eqref{eq:minimal-electric-algebra}
and~\eqref{eq:minimal-magnetic-algebra}, we see that the roles of
the two charges are exchanged under electric--magnetic duality.
From eq.~\eqref{eq:algebraic-mobility-condition}, probes
carrying $Q'^{\mathrm m}$ are therefore expected to be restricted in
their mobility.

The magnetic symmetries here have degree $d-2$. In $3+1$ dimensions
they are one-form symmetries, and their charged operators are
monopole worldlines. We assume compact gauge fields and no dynamical
charged matter that explicitly breaks these symmetries.

To determine the mobility of these monopoles, we introduce dual
one-form potentials $\widetilde a$ and $\widetilde a'$ in $3+1$
dimensions. The equations of motion~\eqref{eq:minimal-electric-conservation}
can be solved locally by writing~\cite{Hirono:2024symmetry}
\begin{equation}
 \widetilde f=\dd\widetilde a=2\pi g^{-2}\star f,\qquad
 \widetilde f'=\dd\widetilde a'+\widetilde a\wedge\dd x^i
 =2\pi g'^{-2}\star f' .
 \label{eq:minimal-dual-strengths}
\end{equation}
The dual field strengths are invariant under
\begin{equation}
 \delta\widetilde a=\dd \widetilde\lambda,\qquad
 \delta\widetilde a'=\dd \widetilde\sigma-\widetilde\lambda\,\dd x^i .
 \label{eq:minimal-dual-transformations}
\end{equation}
The corresponding magnetic lines are
\begin{equation}
 T_p(C)=\exp\left(\im p\int_C\widetilde a\right),\qquad
 T'_{p'}(C)=\exp\left(\im p'\int_C\widetilde a'\right).
 \label{eq:minimal-magnetic-lines}
\end{equation}
The first can follow any contour. The second transforms by
$\exp[-\im p'\int_C\widetilde\lambda\,\dd x^i]$, so for $p'\ne0$ it obeys
\begin{equation}
 \frac{\dd x^i}{\dd s}=0 .
 \label{eq:minimal-magnetic-mobility}
\end{equation}
Thus a probe carrying $Q'^{\mathrm m}$ cannot move in the $x^i$
direction, as expected from eq.~\eqref{eq:algebraic-mobility-condition}. Translating
such a probe along $x^i$ changes its charge under
$Q^{\mathrm m}$. Conservation of both charges forbids that displacement
unless additional charged objects are supplied.

The mobility restrictions derived above follow from gauge invariance and
therefore persist when dissipation is included without breaking the
symmetry. Dissipative coefficients determine the relaxation of the
allowed configurations and the attenuation of gauge-field modes.
In the next section, we introduce the Schwinger--Keldysh framework
used to construct dissipative effective actions in
sections~\ref{sec:monopole-dipole} and~\ref{sec:two-form-theory}.

\section{Schwinger--Keldysh construction of dissipative fractonic gauge theories}
\label{sec:sk-construction}

In this section, we explain how to construct dissipative effective
actions for gauge fields with the nonuniform transformation laws of
section~\ref{sec:nonuniform-symmetries}. We use the
Schwinger--Keldysh formalism~\cite{Crossley:2015evo,Glorioso:2017fpd,LiuGlorioso:2018},
which has been applied to higher-form symmetries in
refs.~\cite{Landry:2021higherform,Yoshimura:2026photons}.
We impose gauge invariance, unitarity, and dynamical KMS symmetry
on the effective action. \rev{This symmetry constrains interactions at different orders in
the fields and derivatives. At quadratic order it relates dissipation
to noise.} The power counting
and allowed operators are
specified for each model in sections~\ref{sec:monopole-dipole}
and~\ref{sec:two-form-theory}.

\subsection{Field doubling and gauge transformations}
\label{sec:sk-fields}

Real-time evolution of a density matrix involves both a forward and
a backward evolution operator. In the presence of an external source
$J$, evolution from $t_{\mathrm i}$ to $t_{\mathrm f}$ is generated by
\begin{equation}
 U[J]=\mathcal T\exp\left[-\im\int_{t_{\mathrm i}}^{t_{\mathrm f}}
 \dd t\,H[J](t)\right],\qquad H[0]=H .
 \label{eq:sk-time-evolution}
\end{equation}
Here $\mathcal T$ denotes time ordering, $H[J]$ is the Hamiltonian
with the source applied, and $H$ is the source-free Hamiltonian.
With sources $J_+$ and $J_-$ on the two branches, the normalized
generating functional is
\begin{equation}
 Z[J_+,J_-]=\operatorname{Tr}
 \left(U[J_+]\rho_\beta U[J_-]^\dagger\right),\qquad
 \rho_\beta=\frac{e^{-\beta H}}{\operatorname{Tr}e^{-\beta H}},
 \qquad \beta=T^{-1} .
 \label{eq:sk-generating-functional}
\end{equation}
We set $\hbar=k_{\mathrm B}=1$. Let $\phi$ collectively denote the
low-energy degrees of freedom. In the effective theory, the generating
functional is written as
\begin{equation}
 Z[J_+,J_-]=\int\mathcal D\phi_+\mathcal D\phi_-\,
 \exp\left(\im I[\phi_+,\phi_-;J_+,J_-]\right).
 \label{eq:sk-path-integral}
\end{equation}
Here $I$ is the Schwinger--Keldysh effective action. The path integral
includes the initial-state factors and the matching of the two branches
at the final time.

For every field and source we introduce average and difference
variables,
\begin{equation}
 \phi_r=\frac{\phi_++\phi_-}{2},\qquad
 \phi_a=\phi_+-\phi_-,\qquad
 \phi_\pm=\phi_r\pm\frac12\phi_a .
 \label{eq:sk-ra-fields}
\end{equation}
The $r$ fields describe the physical configurations, while the $a$ fields
encode the response and enforce the equations of motion in the classical
limit.

We impose gauge invariance independently on the two contour branches.
For the linear
Abelian gauge transformations considered here,
let $\epsilon_\pm$ collect the gauge parameters on each branch.
We write $\delta_\epsilon\phi$ for the change of the potentials under
a gauge transformation with parameters $\epsilon$. Since the
transformations are linear, the average and difference fields transform
with $\epsilon_r=(\epsilon_++\epsilon_-)/2$ and
$\epsilon_a=\epsilon_+-\epsilon_-$, respectively:
\begin{equation}
 \delta\phi_s=\delta_{\epsilon_s}\phi_s,\qquad s=r,a .
 \label{eq:sk-ra-gauge-transformations}
\end{equation}
For example, the minimal theory of section~\ref{sec:symmetry-algebra}
has, for $s=r,a$,
\begin{equation}
 \delta a_s=\dd\lambda_s+\sigma_s\dd x^i,\qquad
 \delta a'_s=\dd\sigma_s,\qquad
 f_s=\dd a_s-a'_s\wedge\dd x^i,\qquad f'_s=\dd a'_s .
 \label{eq:sk-minimal-gauge-blocks}
\end{equation}
Thus gauge-invariant field strengths are defined separately for the
$r$ and $a$ potentials. We construct the action from these fields
and their derivatives, and also examine terms whose gauge variation
is a total derivative.

\subsection{Constraints on the effective action and dynamical KMS symmetry}
\label{sec:effective-action}

Three conditions on the effective action follow from unitarity~\cite{Crossley:2015evo,Haehl:2018,Jensen:2018}:
\begin{align}
 I[\phi_r,0]&=0,
 \label{eq:sk-normalization}\\
 I[\phi_r,\phi_a]^*
 &=-I[\phi_r,-\phi_a],
 \label{eq:sk-reality}\\
 \operatorname{Im}I[\phi_r,\phi_a]&\geq0 .
 \label{eq:sk-positivity}
\end{align}
Here we have suppressed the sources, which obey the same conditions.
Equation~\eqref{eq:sk-normalization} excludes terms containing only
$r$ fields, while equation~\eqref{eq:sk-reality} requires real coefficients
for terms odd in $a$ fields and imaginary coefficients for terms even
in $a$ fields.
The terms linear in $\phi_a$ give the deterministic equations of
motion, including dissipative forces, while imaginary terms quadratic
in $\phi_a$ describe noise.

To describe a system in thermal equilibrium, we impose dynamical
KMS symmetry. We assume time-reversal invariance and work in the rest
frame of the medium at constant temperature $T$ and vanishing chemical
potentials.
\rev{Let $\phi^A$ be a component of the retained dynamical fields,
with $A$ labeling field species and tensor components, and let
$\eta_A=\pm1$ be its time-reversal parity.}
In the classical thermal regime $|\omega|/T\ll1$, the transformation is \cite{Glorioso:2017fpd,Yoshimura:2026photons}
\begin{align}
 \widetilde\phi_r^A(t,\boldsymbol x)
 &=\eta_A\phi_r^A(-t,\boldsymbol x),
 \label{eq:classical-dkms-r}\\
 \widetilde\phi_a^A(t,\boldsymbol x)
 &=\eta_A\left[\phi_a^A(-t,\boldsymbol x)
 +\im\beta(\partial_t\phi_r^A)(-t,\boldsymbol x)\right].
 \label{eq:classical-dkms-a}
\end{align}
\rev{There is no sum over $A$, and $\partial_t\phi_r^A$ is differentiated
before evaluation at $-t$. For gauge theories, these transformations applied to the gauge potentials in turn
induce transformations of the electric and magnetic fields, with
the time-reversal parities of the respective field components. We impose the
KMS condition on the action written in terms of these gauge-invariant fields.
Their component transformations and an explicit dissipation--noise
pair are given in appendix~\ref{app:kms-component-rules}.}

Dynamical KMS symmetry requires
\begin{equation}
 I[\widetilde\phi_r,\widetilde\phi_a]
 =I[\phi_r,\phi_a] .
 \label{eq:dkms-action-invariance}
\end{equation}
Since the transformation
shifts $\phi_a$ by a time derivative of $\phi_r$, it relates terms
with different numbers of $a$ fields and derivatives. At quadratic
order, this fixes the noise coefficients in terms of the dissipative
coefficients, giving the fluctuation--dissipation relation.

\section{Dissipative gauge theory dual to Cosserat elasticity in \texorpdfstring{$2+1$}{2+1} dimensions}
\label{sec:monopole-dipole}
\par\penalty0\relax
In ordinary elasticity, the displacement field $u_i$ describes the
local deformation, including its rotation. In two spatial dimensions,
Cosserat elasticity introduces a local rotation angle $\vartheta$ as
an independent field in addition to the displacement $u_i$ ($i=1,2$)~\cite{Eringen:1999microcontinuum}.
The elastic energy penalizes
the difference between $\vartheta$ and the rotation determined by
$u_i$, giving rise to a gapped rotational mode in addition to the
two acoustic phonons. Cosserat elasticity admits a dual description
in terms of coupled one-form gauge fields~\cite{Gromov:2019cosserat,Hirono:2022cosserat}.
In this section, we construct the Schwinger--Keldysh effective action
for this gauge theory and study how dissipation affects the three
modes. At energies well below the rotational gap, we integrate out
the rotational mode to obtain a dissipative scalar-charge gauge
theory dual to ordinary elasticity.

\subsection{Symmetry algebra, gauge structure, and mobility}
\label{sec:monopole-dipole-defects}

In the presence of topological defects, the displacement $u_i$ and
the orientation $\vartheta$ can be multivalued. Around an isolated
dislocation, the net change in displacement is the Burgers vector.
Around a disclination, the net change in orientation is the Frank
angle. The charges carried by these defects form a nonuniform
symmetry algebra with spatial translations. To see this, we define
the dislocation charge $\mathcal P_i^{\mathrm m}$ and the disclination
charge $\mathcal L^{\mathrm m}$ on a closed curve $C$ surrounding the
defects. In the linearized theory, they are given by
\begin{equation}
 \begin{aligned}
 \mathcal P_i^{\mathrm m}(C)&\coloneqq
 \oint_C\left[\dd u_i+
 \epsilon_{ij}(\vartheta\dd x^j+x^j\dd\vartheta)\right],
 \\
 \mathcal L^{\mathrm m}(C)&\coloneqq\oint_C\dd\vartheta .
 \end{aligned}
 \label{eq:md-elastic-defect-charges}
\end{equation}
Here $\epsilon_{12}=1$. In the absence of disclinations,
$\vartheta$ is single-valued on $C$, and the first integral reduces
to the usual Burgers vector $\oint_C\dd u_i$ because the additional
term is $\epsilon_{ij}\dd(x^j\vartheta)$. Since the integrands in
eq.~\eqref{eq:md-elastic-defect-charges} are closed away from defects,
we can interpret these charges as magnetic charges of the elastic
theory, by analogy with eq.~\eqref{eq:minimal-magnetic-charges}.

To obtain their translation algebra, we translate the fields while
holding the explicit $x^j$ fixed. The coordinate-dependent term
in eq.~\eqref{eq:md-elastic-defect-charges} then gives~\cite{Hirono:2024symmetry}
\begin{equation}
 [\im P_i,\mathcal P_j^{\mathrm m}]
 =\epsilon_{ij}\mathcal L^{\mathrm m},\qquad
 [\im P_i,\mathcal L^{\mathrm m}]=0 .
 \label{eq:elastic-magnetic-algebra}
\end{equation}
To see how this algebra restricts the motion of a disclination,
consider an isolated disclination at the origin. Translating it to
$\boldsymbol X$ gives the field configuration
\[
 u_i(\boldsymbol x)=u_i^{(0)}(\boldsymbol x-\boldsymbol X),\qquad
 \vartheta(\boldsymbol x)=\vartheta^{(0)}(\boldsymbol x-\boldsymbol X),
\]
where the superscript $(0)$ denotes the configuration of a disclination at the origin.
Changing variables to $\boldsymbol y=\boldsymbol x-\boldsymbol X$ in
eq.~\eqref{eq:md-elastic-defect-charges}, we can deform the integration
contour back to $C$ without changing the charges as long as it does
not cross the defect. The explicit factor $x^i=y^i+X^i$ then gives
\begin{equation}
 \mathcal P_j^{\mathrm m}(\boldsymbol X)
 =\mathcal P_j^{\mathrm m}(\boldsymbol 0)
 +\epsilon_{ji}X^i\mathcal L^{\mathrm m}.
 \label{eq:disclination-translation-charge}
\end{equation}
Thus the change in dislocation charge is perpendicular to the
displacement of the disclination. If the disclination cannot exchange
dislocation charge with its surroundings, conservation of
$\mathcal P_j^{\mathrm m}$ requires
\begin{equation}
 \frac{\dd\mathcal P_j^{\mathrm m}}{\dd t}
 =\epsilon_{ji}\mathcal L^{\mathrm m}\dot X^i=0 .
 \label{eq:disclination-immobility}
\end{equation}
For $\mathcal L^{\mathrm m}\ne0$, this implies $\dot{\boldsymbol X}=0$.

In the dual description, disclinations and dislocations couple electrically
to the dual one-form potentials
\cite{Gromov:2019cosserat,Hirono:2022cosserat}. The magnetic defect algebra of the elastic variables therefore
becomes the electric monopole--dipole algebra of the dual gauge
theory: a disclination carries monopole charge, and a dislocation
carries dipole charge. For a dislocation with velocity $v_i$ and
Burgers vector $b_i$, the glide constraint $\epsilon_{ij}v_i b_j=0$
restricts motion to the direction of the Burgers vector. This
constraint follows from particle-number conservation in the absence
of vacancy or interstitial transport and requires information beyond
the charge algebra~\cite{Pretko:2017ga,PretkoRadzihovsky:2018supersolid}.

We now write this algebra in the electric charge basis of the dual
gauge theory. There is a monopole one-form
charge $Q$ and a dipole one-form charge $Q^j$ for each spatial
direction. Choosing $Q=\mathcal L^{\mathrm m}$ and
$Q^j=-\epsilon_{j\ell}\mathcal P_\ell^{\mathrm m}$ for the corresponding
defect charges gives
\begin{equation}
 [\im P_i,Q]=0,\qquad [\im P_i,Q^j]=-\delta_i{}^jQ,\qquad
 [Q,Q^i]=[Q^i,Q^j]=0 .
 \label{eq:nonuniform-electric-algebra}
\end{equation}
Equation~\eqref{eq:nonuniform-electric-algebra} is the
monopole--dipole algebra of ref.~\cite{Hirono:2024symmetry}.

Following the construction in section~\ref{sec:nonuniform-symmetries},
we associate one-form gauge potentials $a$ and $\mathcal A_i$ with
$Q$ and $Q^i$, respectively. The nonzero translation commutator
requires their gauge transformations to mix:
\begin{align}
 \delta a&=\dd\lambda-\sigma_i\dd x^i,&
 \delta\mathcal A_i&=\dd\sigma_i,
 \label{eq:monopole-dipole-gauge-transformations}\\
 f&=\dd a+\mathcal A_i\wedge\dd x^i,&
 \mathcal F_i&=\dd\mathcal A_i .
 \label{eq:monopole-dipole-field-strengths}
\end{align}
Here $\lambda$ and $\sigma_i$ are gauge parameters, and $f$ and
$\mathcal F_i$ are the gauge-invariant field strengths. The mixing term
in $f$ cancels the variation of $\dd a$ under $\sigma_i$.
We refer to this gauge theory as the monopole--dipole theory.

We decompose the two-form field strengths into electric and magnetic
components as
\begin{equation}
 f=e_i\,\dd x^0\wedge\dd x^i+b\,\dd x^1\wedge\dd x^2,
 \qquad
 \mathcal F_i=\mathcal E_{ij}\,\dd x^0\wedge\dd x^j
             +\mathcal B_i\,\dd x^1\wedge\dd x^2 .
 \label{eq:md-field-strength-decomposition}
\end{equation}
In terms of the gauge potentials, these components are
\begin{equation}
 \begin{aligned}
 e_i&=f_{0i}=\dot a_i-\partial_i a_0+(\mathcal A_i)_0,&
 b&=f_{12}=\epsilon_{ij}\partial_i a_j-\epsilon_{ij}(\mathcal A_i)_j,
 \\
 \mathcal E_{ij}&=(\mathcal F_i)_{0j}
 =\partial_t(\mathcal A_i)_j-\partial_j(\mathcal A_i)_0,&
 \mathcal B_i&=(\mathcal F_i)_{12}
 =\epsilon_{jk}\partial_j(\mathcal A_i)_k .
 \end{aligned}
 \label{eq:md-electromagnetic-fields}
\end{equation}
A dot denotes a time derivative; in particular,
$\dot a_i\coloneqq\partial_t a_i=\partial a_i/\partial x^0$.
The index of $\mathcal B_i$ matches the label of the dipole potential. The
field strengths obey the Bianchi identities
\begin{equation}
 \dot b-\epsilon_{ij}\partial_i e_j+\epsilon_{ij}\mathcal E_{ij}=0,
 \qquad
 \dot{\mathcal B}_i-\epsilon_{jk}\partial_j\mathcal E_{ik}=0 .
 \label{eq:monopole-dipole-bianchi}
\end{equation}

Let us now examine the charged line operators. For a closed
spacetime contour $C$, the electric lines with monopole charge $q$
and dipole charges $q^i$ are
\begin{equation}
 W_q(C)=\exp\left(\im q\int_C a\right),\qquad
 \mathcal W_{\boldsymbol q}(C)=\exp\left(\im q^i\int_C\mathcal A_i\right).
 \label{eq:electric-line-operators}
\end{equation}
The dipole line is gauge invariant for any closed contour.
Under the gauge transformations in
eq.~\eqref{eq:monopole-dipole-gauge-transformations}, the monopole line transforms as
\[
 W_q(C)\longrightarrow
 \exp\left(-\im q\int_C\sigma_i\,\dd x^i\right)W_q(C).
\]
For $q\ne0$, gauge invariance under arbitrary local parameters
$\sigma_1$ and $\sigma_2$ requires the contour $x^\mu(s)$ to satisfy
\begin{equation}
 \frac{\dd x^1}{\dd s}=\frac{\dd x^2}{\dd s}=0 .
 \label{eq:electric-fracton-worldline}
\end{equation}
The isolated monopole is therefore immobile in both directions,
consistent with the immobility of the disclination in
eq.~\eqref{eq:disclination-immobility}. This
is the extension of eq.~\eqref{eq:minimal-electric-mobility} from one
restricted direction to all spatial directions.

In $2+1$ dimensions, the magnetic symmetries are zero-form symmetries
acting on local operators. The Bianchi identities imply
$\dd (f-x^i\mathcal F_i)=0$. The corresponding charges are~\cite{Hirono:2024symmetry}
\begin{equation}
 Q^{\mathrm m}(S_2)=\frac{1}{2\pi}\int_{S_2}
 (f-x^i\mathcal F_i),\qquad
 Q_i^{\mathrm m}(S_2)=\frac{1}{2\pi}\int_{S_2}\mathcal F_i,
 \label{eq:magnetic-higher-form-charges}
\end{equation}
and satisfy the algebra
\begin{equation}
 [\im P_j,Q^{\mathrm m}]=Q_j^{\mathrm m},\qquad
 [\im P_j,Q_i^{\mathrm m}]=0 .
 \label{eq:nonuniform-magnetic-algebra}
\end{equation}

\subsection{Leading-order Lagrangian and power counting}
\label{sec:monopole-dipole-power-counting}

To construct the SK theory, we introduce a copy of each gauge
potential on the forward and backward time branches,
$(a_+,\mathcal A_{+,i})$ and $(a_-,\mathcal A_{-,i})$, as in
section~\ref{sec:sk-fields}. Their average and difference fields are
\begin{equation}
 \begin{aligned}
 a_r&\coloneqq\frac{a_++a_-}{2},&
 a_a&\coloneqq a_+-a_-,
 \\
 \mathcal A_{r,i}&\coloneqq\frac{\mathcal A_{+,i}+\mathcal A_{-,i}}{2},&
 \mathcal A_{a,i}&\coloneqq\mathcal A_{+,i}-\mathcal A_{-,i} .
 \end{aligned}
 \label{eq:md-sk-potentials}
\end{equation}
Gauge transformations act independently on the two branches.
Applying eq.~\eqref{eq:md-electromagnetic-fields} to the $r$ and $a$
potentials defines $e_{s,i}$, $b_s$, $\mathcal E_{s,ij}$, and
$\mathcal B_{s,i}$, with $s=r,a$.

In $\mathcal E_{ij}=(\mathcal F_i)_{0j}$, the same rotation acts on
the dipole label $i$ and the spatial index $j$.
Rotational invariance allows different coefficients for the trace,
antisymmetric, and symmetric traceless parts of $\mathcal E_{ij}$.
To separate these contributions, we introduce the following projectors
acting on a rank-two tensor $X_{ij}$ in two spatial dimensions:
\begin{equation}
 \begin{aligned}
 (P_0X)_{ij}&=\frac12\delta_{ij}X_{kk},\\
 (P_1X)_{ij}&=\frac12(X_{ij}-X_{ji}),\\
 (P_2X)_{ij}&=\frac12(X_{ij}+X_{ji})-\frac12\delta_{ij}X_{kk} .
 \end{aligned}
 \label{eq:md-electric-projectors}
\end{equation}

The leading quadratic SK Lagrangian is
\begin{equation}
 \begin{aligned}
 \mathcal L_0^{(2)}={}&
 \frac{e_{a,i}e_{r,i}}A-\frac{b_ab_r}{\mathcal I}
 -\frac{\mathcal B_{a,i}\mathcal B_{r,i}}\rho
 \\
 &+\frac{(P_0\mathcal E_a)_{ij}(P_0\mathcal E_r)_{ij}}{2K}
 +\frac{2(P_1\mathcal E_a)_{ij}(P_1\mathcal E_r)_{ij}}\kappa
 +\frac{(P_2\mathcal E_a)_{ij}(P_2\mathcal E_r)_{ij}}{2\mu} .
 \end{aligned}
 \label{eq:md-leading-sk-lagrangian}
\end{equation}
We have parametrized the coefficients in terms of the phenomenological
parameters of Cosserat elasticity (see appendix~\ref{app:two-dimensional-duality}).
Here $A$ is the rotational gradient stiffness, $\mathcal I$ is the
rotational inertia density, and $\rho$ is the mass density. The elastic
moduli $K$, $\mu$, and $\kappa$ characterize compression, shear, and
relative rotation, respectively. We assume that all six coefficients
are positive. \rev{We consider parity-even
response at fixed temperature and neglect friction with a substrate.}

We assume that the rotational gap is small compared with the cutoff
of the effective theory. To describe the dynamics at frequencies
comparable to this gap, we count the gap, frequency, and wave number
at the same order in the derivative expansion.
To put the magnetic terms in eq.~\eqref{eq:md-leading-sk-lagrangian}
in canonical form, we normalize the potentials as
$\widehat a=a/\sqrt {\mathcal I}$ and
$\widehat{\mathcal A}_i=\mathcal A_i/\sqrt\rho$. The corresponding field strengths are
\begin{equation}
 \widehat f=f/\sqrt {\mathcal I}
 =\dd\widehat a+m\widehat{\mathcal A}_i\wedge\dd x^i,
 \qquad
 \widehat{\mathcal F}_i=\mathcal F_i/\sqrt\rho
 =\dd\widehat{\mathcal A}_i .
 \label{eq:md-normalized-curvatures}
\end{equation}
\rev{Here $m\coloneqq\sqrt{\rho/\mathcal I}$ is the strength of the
non-derivative mixing in the normalized field strength. Assigning
$[m]=1$ makes this term the same order as
$\dd\widehat a$. We hold $K/\rho$, $\mu/\rho$, $\kappa/\rho$, and
$A/\mathcal I$ at order zero. We denote the homogeneous rotational
gap by $M\coloneqq\sqrt{\kappa/\mathcal I}
=\sqrt{\kappa/\rho}\,m$, so this assignment also counts $M$ as
order one. We assign derivative
weights}
\begin{equation}
 [\partial_t]=[\partial_i]=[m]=[M]=1,\qquad
 [\widehat a_r]=[\widehat{\mathcal A}_{r,i}]=0,\qquad
 [\widehat a_a]=[\widehat{\mathcal A}_{a,i}]=1 .
 \label{eq:md-power-counting}
\end{equation}
\rev{ We assign weight zero
to the temperature and
to the transport times $\tau$ introduced below.
Since the corresponding ratios
of coefficients above have weight zero, normalizing the fields as in
eq.~\eqref{eq:md-leading-sk-lagrangian} gives}
\[
 \begin{aligned}
 &\left[\frac{e_r}{\sqrt A}\right]
 =\left[\frac{b_r}{\sqrt{\mathcal I}}\right]
 =\left[\frac{\mathcal B_r}{\sqrt\rho}\right]
 =\left[\frac{P_0\mathcal E_r}{\sqrt{2K}}\right]
 =\left[\frac{P_1\mathcal E_r}{\sqrt{\kappa/2}}\right]
 =\left[\frac{P_2\mathcal E_r}{\sqrt{2\mu}}\right]=1,
 \\
 &\left[\frac{e_a}{\sqrt A}\right]
 =\left[\frac{b_a}{\sqrt{\mathcal I}}\right]
 =\left[\frac{\mathcal B_a}{\sqrt\rho}\right]
 =\left[\frac{P_0\mathcal E_a}{\sqrt{2K}}\right]
 =\left[\frac{P_1\mathcal E_a}{\sqrt{\kappa/2}}\right]
 =\left[\frac{P_2\mathcal E_a}{\sqrt{2\mu}}\right]=2 .
 \end{aligned}
\]
\rev{For any normalized field strength $F$, the dynamical KMS
transformation in eq.~\eqref{eq:classical-dkms-a} preserves this
power counting since $[F_a]=[\im\beta\dot F_r]=2$.}

\subsection{Next-to-leading-order effective action and equations of motion}
\label{sec:monopole-dipole-action}

We now construct the Schwinger--Keldysh effective Lagrangian at
next-to-leading order. In terms of the power counting introduced in the
previous subsection, this amounts to identifying all terms of weight
four. These include quadratic terms with one additional derivative,
noise terms, and cubic interactions without additional derivatives.

Let us first consider the dissipative terms, which take the form
$F_a\partial_t F_r$. Each of the six sectors $e_i$, $b$, $\mathcal B_i$, and
$P_\ell\mathcal E$ ($\ell=0,1,2$) admits an independent dissipative
coefficient.

To see whether different sectors can mix, we first impose rotational
and reflection symmetries. These allow only two pairs to mix, namely
$e_i$ with $\epsilon_{ij}\mathcal B_j$ and $b$ with
$\epsilon_{ij}\mathcal E_{ij}$. In each pair, the electric field is
even under time reversal and the magnetic field is odd.
Onsager reciprocity therefore excludes dissipative mixing in both pairs, and thus dissipative mixing is excluded in all pairs of sectors.

We next consider reversible corrections. Using integration by parts
and the Bianchi identities, we can express these corrections as
bilinears with one spatial derivative (see appendix~\ref{app:md-operator-basis}).
In the electric sector, there are three independent ways to contract
the indices of $e_i\partial_j\mathcal E_{kl}$ using Kronecker deltas.
We denote the coefficients of the terms in which $i$ is contracted
with $j$, $k$, or $l$ by $\lambda_1$, $\lambda_2$, and $\lambda_3$,
respectively. In the magnetic sector, the only allowed term is
$b\,\partial_i\mathcal B_i$, with coefficient $\lambda_4$.

Through weight four, the SK Lagrangian takes the form
\begin{equation}
 \mathcal L
 =\mathcal L^{(2)}+\mathcal L^{(3)} ,
 \label{eq:md-full-sk-lagrangian}
\end{equation}
where the superscripts denote the powers of the field strengths.
Combining the leading terms in eq.~\eqref{eq:md-leading-sk-lagrangian}
with the reversible and dissipative corrections and the corresponding
noise terms, we obtain the following terms quadratic in the field strengths:
\begin{equation}
 \begin{aligned}
 \mathcal L^{(2)}={}&
 \frac{e_{a,i}e_{r,i}}A-\frac{b_ab_r}{\mathcal I}
 -\frac{\mathcal B_{a,i}\mathcal B_{r,i}}\rho
 \\
 &+\frac{(P_0\mathcal E_a)_{ij}(P_0\mathcal E_r)_{ij}}{2K}
 +\frac{2(P_1\mathcal E_a)_{ij}(P_1\mathcal E_r)_{ij}}\kappa
 +\frac{(P_2\mathcal E_a)_{ij}(P_2\mathcal E_r)_{ij}}{2\mu}
 \\[1mm]
 &+\lambda_1[e_{a,i}\partial_i\mathcal E_{r,jj}
                  +e_{r,i}\partial_i\mathcal E_{a,jj}]
 +\lambda_2[e_{a,i}\partial_j\mathcal E_{r,ij}
                         +e_{r,i}\partial_j\mathcal E_{a,ij}]
 \\
 &+\lambda_3[e_{a,i}\partial_j\mathcal E_{r,ji}
                         +e_{r,i}\partial_j\mathcal E_{a,ji}]
 +\lambda_4[b_a\partial_i\mathcal B_{r,i}
                         +b_r\partial_i\mathcal B_{a,i}]
 \\[1mm]
 &\color{SKdiss}-\frac{\tau_e}A e_{a,i}\dot e_{r,i}
 -\frac{\tau_b}{\mathcal I} b_a\dot b_r
 -\frac{\tau_{\mathcal B}}\rho\mathcal B_{a,i}\dot{\mathcal B}_{r,i}
 \\
 &\color{SKdiss}-\frac{\tau_{\mathcal E,0}}{2K}
 (P_0\mathcal E_a)_{ij}(P_0\dot{\mathcal E}_r)_{ij}
 -\frac{2\tau_{\mathcal E,1}}\kappa
 (P_1\mathcal E_a)_{ij}(P_1\dot{\mathcal E}_r)_{ij}
 -\frac{\tau_{\mathcal E,2}}{2\mu}
 (P_2\mathcal E_a)_{ij}(P_2\dot{\mathcal E}_r)_{ij}
 \\[1mm]
 &\color{SKnoise}+\im T\bigg[
 \frac{\tau_e}A e_{a,i}e_{a,i}+\frac{\tau_b}{\mathcal I} b_a^2
 +\frac{\tau_{\mathcal B}}\rho\mathcal B_{a,i}\mathcal B_{a,i}
 \\
 &\color{SKnoise}\hspace{4mm}+\frac{\tau_{\mathcal E,0}}{2K}(P_0\mathcal E_a)_{ij}(P_0\mathcal E_a)_{ij}
 +\frac{2\tau_{\mathcal E,1}}\kappa(P_1\mathcal E_a)_{ij}(P_1\mathcal E_a)_{ij}
 +\frac{\tau_{\mathcal E,2}}{2\mu}(P_2\mathcal E_a)_{ij}(P_2\mathcal E_a)_{ij}\bigg] .
 \end{aligned}
 \label{eq:md-real-space-sk-action}
\end{equation}
The dissipative terms in \textcolor{SKdiss}{blue}
are parametrized by six transport times $\tau$, one for each channel.
Dynamical KMS symmetry fixes the noise terms in \textcolor{SKnoise}{orange},
and noise positivity requires all six transport times to be nonnegative.

The terms cubic in the field strengths are given by
\begin{equation}
 \begin{aligned}
 \mathcal L^{(3)}={}&
 \frac12 g^{\mathcal E\mathcal E\mathcal E}_{ij,kl,mn}
 \mathcal E_{a,ij}\mathcal E_{r,kl}\mathcal E_{r,mn}
 \\
 &+g^{\mathcal E ee}_{ij,kl}
 \big[\tfrac12\mathcal E_{a,ij}e_{r,k}e_{r,l}
      +\mathcal E_{r,ij}e_{a,k}e_{r,l}\big]
 \\
 &+g^{\mathcal E\mathcal B\mathcal B}_{ij,kl}
 \big[\tfrac12\mathcal E_{a,ij}\mathcal B_{r,k}\mathcal B_{r,l}
      +\mathcal E_{r,ij}\mathcal B_{a,k}\mathcal B_{r,l}\big]
 \\
 &+g^{\mathcal E bb}_{ij}
 \big[\tfrac12\mathcal E_{a,ij}b_r^2+\mathcal E_{r,ij}b_a b_r\big]
 \\
 &+g^{eb\mathcal B}_{ij}
 \big[e_{a,i}b_r\mathcal B_{r,j}+e_{r,i}b_a\mathcal B_{r,j}
      +e_{r,i}b_r\mathcal B_{a,j}\big] .
 \end{aligned}
 \label{eq:md-cubic-sk-action}
\end{equation}
Each $g$ is a real constant invariant tensor whose superscript
identifies the fields it couples. To see why the three terms multiplying
$g^{eb\mathcal B}_{ij}$ have the same coefficient, consider the difference
of a single cubic interaction on the two branches,
\[
 g^{eb\mathcal B}_{ij}
 \left(e_{+,i}b_+\mathcal B_{+,j}-e_{-,i}b_-\mathcal B_{-,j}\right).
\]
Expanding in $r$ and $a$ fields and keeping the terms linear in the
$a$ fields gives the last line of eq.~\eqref{eq:md-cubic-sk-action}.
The same expansion fixes the relative coefficients for each of the
other couplings.

The tensors are symmetric under
exchange of identical fields and contain all rotationally invariant
contractions allowed by reflection symmetry. For example,
$g^{\mathcal E ee}_{ij,kl}$ is a linear combination of
$\delta_{ij}\delta_{kl}$ and
$\delta_{ik}\delta_{jl}+\delta_{il}\delta_{jk}$.
The fields $e_i$ and $\mathcal E_{ij}$ are a polar vector and a true
tensor, while $b$ and $\mathcal B_i$ are a pseudoscalar and an axial
vector. These reflection parities and time reversal, which requires
an even number of magnetic fields, select the five types of
couplings above.

The KMS variation of the cubic terms is a total time derivative, as shown in
appendix~\ref{app:complete-curvature-action}. No cubic noise partner
is needed through weight four: cubic dissipative terms and
field-dependent noise start at weight five, and terms with three
$a$ fields have weight six.

To obtain the equations of motion, we vary the action with respect
to $a_a$ and $\mathcal A_{a,i}$ and then set the $a$ fields to zero.
After integrating by parts, the terms linear in the $a$ fields in
eq.~\eqref{eq:md-full-sk-lagrangian} take the form
\[
 e_{a,i}G_{e,i}+b_aG_b+
 \mathcal E_{a,ij}G_{\mathcal E,ij}+\mathcal B_{a,i}G_{\mathcal B,i}.
\]
The contributions of eq.~\eqref{eq:md-cubic-sk-action} to these four
coefficients are, respectively, 
\[
 \frac{\partial\mathcal L^{(3)}}{\partial e_{a,i}},\qquad
 \frac{\partial\mathcal L^{(3)}}{\partial b_a},\qquad
 \frac{\partial\mathcal L^{(3)}}{\partial\mathcal E_{a,ij}},\qquad
 \frac{\partial\mathcal L^{(3)}}{\partial\mathcal B_{a,i}} .
\]
Variation of the temporal
potentials gives the two Gauss constraints on the first line below;
variation of the spatial potentials gives the evolution equations:
\begin{equation}
 \begin{aligned}
 \partial_iG_{e,i}&=0,&
 G_{e,i}+\partial_jG_{\mathcal E,ij}&=0,
 \\
 \partial_tG_{e,i}+\epsilon_{ji}\partial_jG_b&=0,&
 \partial_tG_{\mathcal E,ij}
 -\epsilon_{jk}\partial_kG_{\mathcal B,i}+\epsilon_{ij}G_b&=0 .
 \end{aligned}
 \label{eq:md-field-strength-eom}
\end{equation}
The physical $r$ fields also obey the Bianchi identities in
 eq.~\eqref{eq:monopole-dipole-bianchi},
\begin{equation}
 \dot b_r-\epsilon_{ij}\partial_i e_{r,j}
       +\epsilon_{ij}\mathcal E_{r,ij}=0,\qquad
 \dot{\mathcal B}_{r,i}
       -\epsilon_{jk}\partial_j\mathcal E_{r,ik}=0 .
 \label{eq:md-physical-bianchi}
\end{equation}

\subsection{Collective modes and attenuation}
\label{sec:monopole-dipole-modes}

We now study the dispersion relations and attenuation rates of the
collective modes of the gauge theory. To this end, we linearize the
equations of motion in eq.~\eqref{eq:md-field-strength-eom} about an
equilibrium state in which the electric and magnetic fields vanish.
The cubic interactions contribute only at second order in the $r$
fields. To linear order, $\mathcal L^{(2)}$ therefore gives the
following expressions for $G_{e,i}$, $G_b$, $G_{\mathcal E,ij}$,
and $G_{\mathcal B,i}$:
\begin{equation}
 \begin{aligned}
 G_{e,i}={}&\frac{e_{r,i}-\tau_e\dot e_{r,i}}A
 +\lambda_1\partial_i\mathcal E_{r,jj}
       +\lambda_2\partial_j\mathcal E_{r,ij}
       +\lambda_3\partial_j\mathcal E_{r,ji},
 \\
 G_b={}&-\frac{b_r+\tau_b\dot b_r}{\mathcal I}
 +\lambda_4\partial_i\mathcal B_{r,i},
 \\
 G_{\mathcal E,ij}={}&
 \frac{[P_0(\mathcal E_r-\tau_{\mathcal E,0}\dot{\mathcal E}_r)]_{ij}}{2K}
 +\frac{2[P_1(\mathcal E_r-\tau_{\mathcal E,1}\dot{\mathcal E}_r)]_{ij}}\kappa
 \\
 &+\frac{[P_2(\mathcal E_r-\tau_{\mathcal E,2}\dot{\mathcal E}_r)]_{ij}}{2\mu}
 -\big[\lambda_1\delta_{ij}\partial_k e_{r,k}
        +\lambda_2\partial_j e_{r,i}+\lambda_3\partial_i e_{r,j}\big],
 \\
 G_{\mathcal B,i}={}&
 -\frac{\mathcal B_{r,i}+\tau_{\mathcal B}\dot{\mathcal B}_{r,i}}\rho
 -\lambda_4\partial_i b_r .
 \end{aligned}
 \label{eq:md-explicit-constitutive-fields}
\end{equation}
We seek plane-wave solutions of eqs.~\eqref{eq:md-field-strength-eom}
and~\eqref{eq:md-physical-bianchi} proportional to
$\exp(-\im\omega t+\im kx^1)$, with $k\geq0$.
For $\omega\ne0$, the equations of motion express all electric
coefficients in terms of $G_{\mathcal B,1}$, $G_{\mathcal B,2}$,
and $G_b$. For example,
$\omega G_{\mathcal E,22}=kG_{\mathcal B,2}$ and
$\omega G_{\mathcal E,12}=kG_{\mathcal B,1}-\im G_b$.
Inverting eq.~\eqref{eq:md-explicit-constitutive-fields} and substituting
the field strengths into the Bianchi identities gives three equations
for these gauge-invariant amplitudes. The equation for $G_{\mathcal B,2}$
decouples, while $G_{\mathcal B,1}$ and $G_b$ mix.

The positive-frequency poles, with $j=\mathrm L,+,-$, are
\begin{equation}
 \omega_j=\Omega_j
 -\im\Gamma_j+\text{higher-order terms} .
 \label{eq:md-pole-expansion}
\end{equation}
The negative-frequency partner of each pole is $-\omega_j^*$.
Here $\Omega_j$ is the real frequency including reversible
corrections, and $\Gamma_j=-\operatorname{Im}\omega_j$ is the
amplitude attenuation rate. To identify the modes, recall that at leading order
$\mathcal B_i=\rho\epsilon_{ij}\dot u_j$ and
$b=-\mathcal I\dot\vartheta$ (appendix~\ref{app:two-dimensional-duality}).
Thus $G_{\mathcal B,2}=\dot u_1$ probes longitudinal motion, while
$G_{\mathcal B,1}=-\dot u_2$ and $G_b=\dot\vartheta$ probe transverse
motion and local rotation. The labels $\mathrm L,+,-$ denote
longitudinal sound and the two coupled transverse--rotational
branches. We retain first order in $\lambda_i$ and the transport
times. \rev{Their products affect attenuation only at the next
derivative order.}

The dispersion relations and attenuation rates are derived in
appendix~\ref{app:md-constraint-reduction}. We present the results for
longitudinal sound and the two coupled transverse--rotational branches
in turn.

The reversible correction to longitudinal sound vanishes at this order, so its real frequency is
\begin{equation}
 \Omega_{\mathrm L}=\sqrt{\frac{K+\mu}{\rho}}\,k .
 \label{eq:md-longitudinal-dispersion}
\end{equation}
\rev{The longitudinal attenuation is}
\begin{equation}
 \Gamma_{\mathrm L}=\frac{k^2}{2\rho}
 [K\tau_{\mathcal E,0}+\mu\tau_{\mathcal E,2}
 +(K+\mu)\tau_{\mathcal B}] .
 \label{eq:md-longitudinal-width-general}
\end{equation}
\rev{The coupled transverse displacement and rotation give the acoustic
branch $-$ and rotational branch $+$. We expand their frequencies and
attenuation rates at small $k$ using eqs.~\eqref{eq:md-mixed-frequencies}
and~\eqref{eq:md-mixed-attenuation}.}

\rev{In the long-wavelength limit, the acoustic branch has sound speed
$c_{\mathrm T}$, while the frequency of the rotational branch approaches
the gap $M$,}
\begin{equation}
 c_{\mathrm T}\coloneqq\sqrt{\mu/\rho},\qquad
 \Omega_+(0)=\rev{M}=\sqrt{\kappa/{\mathcal I}} .
 \label{eq:md-sound-speed-and-gap}
\end{equation}
The transverse acoustic frequency and attenuation are
\begin{equation}
 \begin{aligned}
 \Omega_-
 &=c_{\mathrm T}k
 +\bigg\{\frac{A-{\mathcal I}\mu/\rho}{8\rho c_{\mathrm T}}
 +\frac{c_{\mathrm T}}{2}
 \left[A(\lambda_2+\lambda_3)+{\mathcal I}\lambda_4\right]\bigg\}k^3
 +O(k^5),
 \\
 \Gamma_-&=\frac{\mu k^2}{2\rho}
 (\tau_{\mathcal E,2}+\tau_{\mathcal B})+O(k^4).
 \end{aligned}
 \label{eq:md-small-k-acoustic}
\end{equation}
For the rotational branch, they are
\begin{equation}
 \begin{aligned}
 \Omega_+
 &=\rev{M}+\bigg\{\frac{A/{\mathcal I}+\kappa/(4\rho)}{2\rev{M}}
 -\frac{\rev{M}}{2}
 \left[A(\lambda_3-\lambda_2)+{\mathcal I}\lambda_4\right]\bigg\}k^2
 +O(k^4),
 \\
 \Gamma_+&=\frac{\rev{M}^{2}}{2}(\tau_{\mathcal E,1}+\tau_b)
 +\left[\frac{A}{2{\mathcal I}}(\tau_e+\tau_b)
 +\frac{\kappa}{8\rho}(\tau_{\mathcal E,1}+\tau_{\mathcal B})\right]k^2
 +O(k^4).
 \end{aligned}
 \label{eq:md-rotational-gap-and-width}
\end{equation}
The leading Gauss constraint sets $k e_1=0$, so $\lambda_1$ does
not contribute to the dispersion relations at this order
(appendix~\ref{app:md-constraint-reduction}). The remaining reversible
terms first shift the frequencies at order $k^3$ for transverse
sound and $k^2$ for rotation.

Both acoustic attenuation rates vanish as $k^2$ at long wavelengths,
whereas the rotational mode can decay even at $k=0$, with decay rate $\Gamma_+(0)=M^2(\tau_{\mathcal E,1}+\tau_b)/2$.
For $\tau_{\mathcal E,1}+\tau_b>0$, the rotational mode therefore
decays much faster than either acoustic mode at sufficiently small
$k$. There is then a time interval
$1/\Gamma_+(0)\ll t\ll 1/\max(\Gamma_{\mathrm L},\Gamma_-)$
in which an initial rotational excitation has decayed while both
acoustic modes remain weakly attenuated.

\subsection{Low-energy scalar-charge SK theory}
\label{sec:scalar-charge-limit}

To describe the two acoustic modes at frequencies $|\omega|\ll M$
and long wavelengths, we integrate out the rotational sector on
the SK contour. This procedure preserves the
fluctuation--dissipation relation and noise positivity, as shown in
appendix~\ref{app:md-low-energy-elimination}.

The leading constraint in this limit is
$f=0$ \cite{Hirono:2024symmetry}. It implies
\begin{equation}
 (\mathcal A_i)_0=\partial_i a_0-\partial_t a_i,\qquad
 (\mathcal A_{[i})_{j]}=\partial_{[i}a_{j]} .
 \label{eq:monopole-dipole-low-energy-constraint}
\end{equation}
The remaining symmetric field
\begin{equation}
 A_{ij}=(\mathcal A_{(i})_{j)}+\partial_{(i}a_{j)},\qquad
 \delta A_{ij}=\partial_i\partial_j\lambda
 \label{eq:scalar-charge-field}
\end{equation}
is invariant under the dipole transformations and gives the
scalar-charge gauge theory.
In the $r/a$ basis, the field strengths and gauge transformations of
$A_{s,ij}$ ($s=r,a$) are
\begin{equation}
 \mathcal E_{s,ij}=\partial_t A_{s,ij}
                 -\partial_i\partial_j a_{s,0},\qquad
 \mathcal B_{s,i}=\epsilon_{jk}\partial_j A_{s,ik},\qquad
 \delta A_{s,ij}=\partial_i\partial_j\lambda_s .
 \label{eq:md-ir-field-strengths}
\end{equation}
In this limit the electric tensor is symmetric. Keeping the leading low-energy
quadratic terms and expanding through first order in frequency gives
\begin{equation}
 \begin{aligned}
 \mathcal L_{\mathrm{IR}}^{(2)}={}&
 \frac{(P_0\mathcal E_a)_{ij}(P_0\mathcal E_r)_{ij}}{2K}
 +\frac{(P_2\mathcal E_a)_{ij}(P_2\mathcal E_r)_{ij}}{2\mu}
 -\frac{\mathcal B_{a,i}\mathcal B_{r,i}}\rho
 \\
 &\color{SKdiss}-\frac{\tau_{\mathcal E,0}}{2K}
 (P_0\mathcal E_a)_{ij}(P_0\dot{\mathcal E}_r)_{ij}
 -\frac{\tau_{\mathcal E,2}}{2\mu}
 (P_2\mathcal E_a)_{ij}(P_2\dot{\mathcal E}_r)_{ij}
 -\frac{\tau_{\mathcal B}}\rho
 \mathcal B_{a,i}\dot{\mathcal B}_{r,i}
 \\
 &\color{SKnoise}+\im T\bigg[
 \frac{\tau_{\mathcal E,0}}{2K}(P_0\mathcal E_a)_{ij}(P_0\mathcal E_a)_{ij}
 +\frac{\tau_{\mathcal E,2}}{2\mu}
 (P_2\mathcal E_a)_{ij}(P_2\mathcal E_a)_{ij}
 +\frac{\tau_{\mathcal B}}\rho\mathcal B_{a,i}\mathcal B_{a,i}\bigg] .
 \end{aligned}
 \label{eq:md-ir-sk-action}
\end{equation}
Equation~\eqref{eq:md-ir-sk-action} gives the quadratic
Schwinger--Keldysh Lagrangian for the scalar-charge gauge theory in
$2+1$ dimensions. To our knowledge, this is the first explicit
construction of its dissipative effective action satisfying
dynamical KMS symmetry.

The surviving quadratic channels are $P_0\mathcal E$,
$P_2\mathcal E$, and $\mathcal B$. The eliminated $e,b$, and
antisymmetric $\mathcal E$ sectors, together with the reversible
operators, generate higher-derivative terms through
 eq.~\eqref{eq:md-sk-low-energy-schur}. The leading cubic
interactions inherited from eq.~\eqref{eq:md-cubic-sk-action}
are displayed in eq.~\eqref{eq:md-ir-cubic-action}.

\section{Dissipative gauge theory dual to Cosserat elasticity in \texorpdfstring{$3+1$}{3+1} dimensions}
\label{sec:two-form-theory}
\par\penalty0\relax
We next consider Cosserat elasticity in three spatial dimensions,
where displacement and local rotation each have three components.
Dislocations and disclinations are line defects, whose worldsheets
couple to two-form gauge potentials~\cite{Beekman:2017dual3d,Hirono:2022cosserat}.
As in two dimensions, we derive the gauge transformations from the
defect algebra and construct the SK action. We calculate the dispersion
and attenuation of the six bulk modes. In section~\ref{sec:dislocation-dynamics}
we study how these modes couple to a moving dislocation.

\subsection{Symmetry algebra and gauge structure}
\label{sec:two-form-symmetries}

We start from the translation algebra of dislocation and disclination
charges in the elastic description. Under duality, it becomes the
electric symmetry algebra that determines the gauge transformations.
Let $u_i$ and $\vartheta_k$ denote displacement and local rotation,
with spatial indices $i,j,k=1,2,3$ and $\epsilon_{123}=1$.
For a closed loop $S_1$ encircling the defect line, the linearized
charges are
\begin{equation}
 \begin{aligned}
 \mathcal P_i^{\mathrm m}(S_1)
 &=\oint_{S_1}\left[\dd u_i+
 \epsilon_{ijk}(\vartheta^k\dd x^j+x^j\dd\vartheta^k)\right],
 \\
 \mathcal L_k^{\mathrm m}(S_1)&=\oint_{S_1}\dd\vartheta_k .
 \end{aligned}
 \label{eq:c3-elastic-defect-charges}
\end{equation}
The integrands are closed away from defect insertions. Translating
the fields while leaving the explicit $x^j$ fixed gives
\begin{equation}
 [\im P_i,\mathcal P_j^{\mathrm m}]
 =\epsilon_{ijk}\mathcal L_k^{\mathrm m},\qquad
 [\im P_i,\mathcal L_k^{\mathrm m}]=0 .
 \label{eq:c3-elastic-magnetic-algebra}
\end{equation}
This is the three-dimensional counterpart of
 eq.~\eqref{eq:elastic-magnetic-algebra} within the linearized
rotation theory \cite{Hirono:2024symmetry,Hirono:2022cosserat}.
\par
{\postdisplaypenalty=10000\relax Thus, by eq.~\eqref{eq:charge-change-under-translation},
displacing a disclination by $\delta\boldsymbol x$ changes its
dislocation charge by
\[
 \delta\boldsymbol{\mathcal P}^{\mathrm m}
 =\delta\boldsymbol x\times\boldsymbol{\mathcal L}^{\mathrm m},
\]
while its disclination charge remains unchanged.}
For line defects, the corresponding local constraint is expressed
in terms of worldsheet currents, as discussed in
appendix~\ref{app:worldsheet-response}.

Under duality, dislocations and disclinations become electrically
charged strings of the gauge theory. Their magnetic charges in the
elastic description map to electric two-form symmetry charges,
$Q_i=\mathcal P_i^{\mathrm m}$ and
$Q_k^{\mathrm{rot}}=\mathcal L_k^{\mathrm m}$, so that
\begin{equation}
 [\im P_i,Q_j]=\epsilon_{ijk}Q_k^{\mathrm{rot}},\qquad
 [\im P_i,Q_k^{\mathrm{rot}}]=0 .
 \label{eq:c3-dual-electric-algebra}
\end{equation}
We introduce two-form gauge potentials $B_i$ and $C_k$ associated
with the electric charges $Q_i$ and $Q_k^{\mathrm{rot}}$, respectively.
The labels $i$ and $k$ transform as vector indices under proper
rotations. In components, the potentials read
\begin{equation}
 B_i=\frac12(B_i)_{\mu\nu}\dd x^\mu\wedge\dd x^\nu,\qquad
 C_k=\frac12(C_k)_{\mu\nu}\dd x^\mu\wedge\dd x^\nu .
 \label{eq:c3-two-form-potentials}
\end{equation}
Applying the argument of section~\ref{sec:symmetry-algebra} to the
electric symmetry algebra in eq.~\eqref{eq:c3-dual-electric-algebra},
we obtain the gauge transformations
\begin{equation}
 \delta B_i=\dd\Lambda_i,\qquad
 \delta C_k=\dd\Sigma_k+\epsilon_{ijk}\Lambda^i\wedge\dd x^j ,
 \label{eq:c3-gauge-transformations}
\end{equation}
where $\Lambda_i$ and $\Sigma_k$ are one-form gauge parameters.
The corresponding gauge-invariant three-form field strengths are
\begin{equation}
 H_i=\dd B_i,\qquad
 G_k=\dd C_k-\epsilon_{ijk}B^i\wedge\dd x^j .
 \label{eq:c3-curvatures}
\end{equation}
The field strengths obey the Bianchi identities
\begin{equation}
 \dd H_i=0,\qquad
 \dd G_k+\epsilon_{ijk}H^i\wedge \dd x^j=0 .
 \label{eq:c3-bianchi}
\end{equation}

We decompose the three-form field strengths into electric and magnetic
components as
\begin{equation}
 \begin{aligned}
 H_i&=\frac12\epsilon_{jlm}e_{ji}\,
 \dd x^0\wedge\dd x^l\wedge\dd x^m
 +b_i\,\dd x^1\wedge\dd x^2\wedge\dd x^3,
 \\
 G_k&=\frac12\epsilon_{jlm}\mathcal E_{jk}\,
 \dd x^0\wedge\dd x^l\wedge\dd x^m
 +\mathcal B_k\,\dd x^1\wedge\dd x^2\wedge\dd x^3 .
 \end{aligned}
 \label{eq:c3-field-strength-decomposition}
\end{equation}
Inverting these relations gives
\begin{equation}
 \begin{aligned}
 e_{ji}&=\frac12\epsilon_{jlm}(H_i)_{0lm},&
 b_i&=(H_i)_{123},
 \\
 \mathcal E_{jk}&=\frac12\epsilon_{jlm}(G_k)_{0lm},&
 \mathcal B_k&=(G_k)_{123} .
 \end{aligned}
 \label{eq:c3-gauge-em-fields}
\end{equation}
The electric components carry one spatial index and one gauge-field
label; the magnetic components carry only the gauge-field label.

\subsection{Leading-order Lagrangian and power counting}
\label{sec:two-form-power-counting}

To construct the SK theory, we introduce the two-form potentials
on the forward and backward time branches,
$(B_{+,i},C_{+,k})$ and $(B_{-,i},C_{-,k})$. Their average and
difference fields are
\begin{equation}
 \begin{aligned}
 B_{r,i}&\coloneqq\frac{B_{+,i}+B_{-,i}}2,&
 B_{a,i}&\coloneqq B_{+,i}-B_{-,i},
 \\
 C_{r,k}&\coloneqq\frac{C_{+,k}+C_{-,k}}2,&
 C_{a,k}&\coloneqq C_{+,k}-C_{-,k} .
 \end{aligned}
 \label{eq:c3-sk-potentials}
\end{equation}
Gauge transformations act independently on the two branches.
Using $B_{s,i}$ and $C_{s,k}$ in
 eqs.~\eqref{eq:c3-curvatures} and~\eqref{eq:c3-gauge-em-fields}
defines $e_{s,ij}$, $b_{s,i}$, $\mathcal E_{s,ij}$, and
$\mathcal B_{s,i}$, with $s=r,a$.

To classify rotationally invariant electric terms, we decompose each
electric tensor into trace, antisymmetric, and symmetric traceless
parts. The corresponding projectors act on a rank-two tensor $X_{ij}$
in three spatial dimensions as follows:
\begin{equation}
 \begin{aligned}
 (P_0X)_{ij}&=\frac13\delta_{ij}X_{kk},\\
 (P_1X)_{ij}&=\frac12(X_{ij}-X_{ji}),\\
 (P_2X)_{ij}&=\frac12(X_{ij}+X_{ji})-\frac13\delta_{ij}X_{kk} .
 \end{aligned}
 \label{eq:c3-projectors}
\end{equation}
The trace ($\ell=0$), antisymmetric ($\ell=1$), and symmetric
traceless ($\ell=2$) parts have one, three, and five independent
components, respectively.
Under spatial reflections, $e$ is a true tensor,
$\mathcal E$ a pseudotensor, $b$ a polar vector, and $\mathcal B$
an axial vector. The electric fields are time-reversal even and the
magnetic fields odd. These symmetries separate the leading quadratic
response into the six electric sectors and two magnetic sectors:
\begin{equation}
 \color{revision}
 \mathcal L_0^{(2)}=
 -\frac{b_{a,i}b_{r,i}}\rho
 -\frac{\mathcal B_{a,i}\mathcal B_{r,i}}{\mathcal I}
 +\sum_{\ell=0}^2\bigg[
 \frac{(P_\ell e_a)_{ij}(P_\ell e_r)_{ij}}{c_{e,\ell}}
 +\frac{(P_\ell\mathcal E_a)_{ij}(P_\ell\mathcal E_r)_{ij}}{c_{\mathcal E,\ell}}
 \bigg] .
 \label{eq:c3-leading-sk-lagrangian}
\end{equation}
We have parametrized the coefficients in terms of the phenomenological
parameters of Cosserat elasticity (see appendix~\ref{app:three-dimensional-duality}).
Here $\rho$ is the mass density and $\mathcal I$ is the rotational
inertia density. The moduli $c_{e,\ell}$ and $c_{\mathcal E,\ell}$
characterize the elastic response to distortion and to gradients of
the local rotation, respectively. We assume that all eight coefficients
are positive.

\begingroup\color{revision}
As in two dimensions, we assume that the rotational gap is small
compared with the cutoff of the effective theory. To describe the
dynamics at frequencies comparable to this gap, we count the gap,
frequency, and wave number at the same order in the derivative expansion.
To put the magnetic terms in
eq.~\eqref{eq:c3-leading-sk-lagrangian} in canonical form, we
normalize the potentials as $\widehat B_i=B_i/\sqrt\rho$ and
$\widehat C_k=C_k/\sqrt{\mathcal I}$. Their field strengths obey
\begin{equation}
 \frac{H_i}{\sqrt\rho}=\dd\widehat B_i,\qquad
 \frac{G_k}{\sqrt{\mathcal I}}
 =\dd\widehat C_k-m\epsilon_{ijk}\widehat B^i\wedge\dd x^j,
 \qquad m\coloneqq\sqrt{\rho/\mathcal I} .
 \label{eq:c3-normalized-field-strengths}
\end{equation}
Assigning $[m]=1$ makes the derivative and mixing terms
the same order when the normalized $r$ potentials have weight zero
and their $a$ partners have weight one. With $c_{e,\ell}/\rho$ and
$c_{\mathcal E,\ell}/\mathcal I$ at order zero, the homogeneous rotational
gap $M\coloneqq\sqrt{2c_{e,1}/\mathcal I}=\sqrt{2c_{e,1}/\rho}\,m$
also has weight one. Normalizing each field in
 eq.~\eqref{eq:c3-leading-sk-lagrangian} by the square root of its
response coefficient gives
\endgroup
\begin{equation}
 \begin{aligned}
 &[\partial_t]=[\partial_i]=[m]=[\rev{M}]=1,
 \\
 &\left[\frac{b_r}{\sqrt\rho}\right]
 =\left[\frac{\mathcal B_r}{\sqrt{\mathcal I}}\right]
 =\left[\frac{P_\ell e_r}{\sqrt{c_{e,\ell}}}\right]
 =\left[\frac{P_\ell\mathcal E_r}{\sqrt{c_{\mathcal E,\ell}}}\right]=1,
 \\
 &\left[\frac{b_a}{\sqrt\rho}\right]
 =\left[\frac{\mathcal B_a}{\sqrt{\mathcal I}}\right]
 =\left[\frac{P_\ell e_a}{\sqrt{c_{e,\ell}}}\right]
 =\left[\frac{P_\ell\mathcal E_a}{\sqrt{c_{\mathcal E,\ell}}}\right]=2 .
 \end{aligned}
 \label{eq:c3-counting}
\end{equation}
Here $\ell=0,1,2$, with tensor indices suppressed.
As in two dimensions, we assign weight zero to the temperature and
the transport coefficients. For any normalized field strength $F$ in
eq.~\eqref{eq:c3-counting}, the dynamical KMS transformation preserves
this power counting since $[F_a]=[\im\beta\dot F_r]=2$.
We work at fixed temperature in the classical thermal regime
$\rev{M},|\omega|\ll T$. The dual elastic interpretation of this
counting is given in appendix~\ref{app:three-dimensional-duality}.

\subsection{Next-to-leading-order effective action and equations of motion}
\label{sec:two-form-action}

We now construct the Schwinger--Keldysh effective Lagrangian at
next-to-leading order. In terms of the power counting introduced in the
previous subsection, this amounts to identifying all terms of weight
four. These include quadratic terms with one additional derivative,
noise terms, and cubic interactions without additional derivatives.

Let us first consider the dissipative terms, which take the form
$F_a\partial_t F_r$. Each of the eight sectors $P_\ell e$, $P_\ell\mathcal E$
($\ell=0,1,2$), $b_i$, and $\mathcal B_i$ admits an independent
dissipative coefficient.

Rotational and reflection symmetries alone allow only two pairs to mix.
Under these symmetries, the axial vector associated with $P_1e$ can mix with $\mathcal B_i$,
and the polar vector associated with $P_1\mathcal E$ can mix with
$b_i$. However, in both pairs the fields have opposite time-reversal parities.
Onsager reciprocity therefore excludes dissipative mixing between them as well.

We next consider reversible corrections. As in two dimensions,
integration by parts and the Bianchi identities reduce these corrections
to bilinears with one spatial derivative (see appendix~\ref{app:complete-curvature-action}).
In the electric sector, the derivative transforms as a vector, so
$P_\ell e$ and $P_{\ell'}\mathcal E$ can couple through it to form a
scalar only if $|\ell-\ell'|\leq 1\leq\ell+\ell'$. The allowed pairs
form the set $\mathcal S\coloneqq\{(0,1),(1,0),(1,1),(1,2),(2,1),(2,2)\}$.
For each pair, the unique contraction
$\epsilon_{ijk}(P_\ell e)_{im}\partial_j(P_{\ell'}\mathcal E)_{km}$
has coefficient $\lambda_{\ell\ell'}$. It is even under reflections
because $e$ and $\mathcal E$ have opposite parities.
In the magnetic sector, the only allowed term is
$\epsilon_{ijk}b_i\partial_j\mathcal B_k$, with coefficient
$\lambda_{b\mathcal B}$.

Through weight four, the SK Lagrangian takes the form
\begin{equation}
 \mathcal L
 =\mathcal L^{(2)}+\mathcal L^{(3)} ,
 \label{eq:c3-full-sk-lagrangian}
\end{equation}
where the superscripts denote the powers of the field strengths.
Combining the leading terms in eq.~\eqref{eq:c3-leading-sk-lagrangian}
with the reversible and dissipative corrections and the corresponding
noise terms, we obtain the following terms quadratic in the field strengths:
\begin{equation}
 \begin{aligned}
 &\mathcal L^{(2)}=
 -\frac{b_{a,i}b_{r,i}}\rho
 -\frac{\mathcal B_{a,i}\mathcal B_{r,i}}{\mathcal I}
 +\sum_{\ell=0}^2\bigg[
 \frac{(P_\ell e_a)_{ij}(P_\ell e_r)_{ij}}{c_{e,\ell}}
 +\frac{(P_\ell\mathcal E_a)_{ij}(P_\ell\mathcal E_r)_{ij}}{c_{\mathcal E,\ell}}\bigg]
 \\[1mm]
 &+\sum_{(\ell,\ell')\in\mathcal S}
 \lambda_{\ell\ell'}
 \epsilon_{ijk}\big[
 (P_\ell e_a)_{im}\partial_j(P_{\ell'}\mathcal E_r)_{km}
 +(P_\ell e_r)_{im}\partial_j(P_{\ell'}\mathcal E_a)_{km}\big]
 \\
 &+\lambda_{b\mathcal B}\epsilon_{ijk}
 [b_{a,i}\partial_j\mathcal B_{r,k}
  +b_{r,i}\partial_j\mathcal B_{a,k}]
 \\[1mm]
 &\color{SKdiss}-\frac{\tau_b}{\rho}b_{a,i}\dot b_{r,i}
 -\frac{\tau_{\mathcal B}}{\mathcal I}\mathcal B_{a,i}\dot{\mathcal B}_{r,i}
 -\sum_{\ell=0}^2\bigg[
 \frac{\tau_{e,\ell}}{c_{e,\ell}}(P_\ell e_a)_{ij}(P_\ell\dot e_r)_{ij}
 +\frac{\tau_{\mathcal E,\ell}}{c_{\mathcal E,\ell}}
 (P_\ell\mathcal E_a)_{ij}(P_\ell\dot{\mathcal E}_r)_{ij}\bigg]
 \\[1mm]
 &\color{SKnoise}+\im T\bigg[
 \frac{\tau_b}{\rho}b_{a,i}b_{a,i}
 +\frac{\tau_{\mathcal B}}{\mathcal I}\mathcal B_{a,i}\mathcal B_{a,i}
 +\sum_{\ell=0}^2\bigg(
 \frac{\tau_{e,\ell}}{c_{e,\ell}}(P_\ell e_a)_{ij}(P_\ell e_a)_{ij}
 +\frac{\tau_{\mathcal E,\ell}}{c_{\mathcal E,\ell}}
 (P_\ell\mathcal E_a)_{ij}(P_\ell\mathcal E_a)_{ij}\bigg)\bigg] .
 \end{aligned}
 \label{eq:c3-real-space-sk-action}
\end{equation}
Dots as usual denote time derivatives. The dissipative terms in \textcolor{SKdiss}{blue}
are parametrized by eight transport times $\tau$, one for each channel.
Dynamical KMS symmetry fixes the noise terms in \textcolor{SKnoise}{orange},
and noise positivity requires all eight transport times to be nonnegative.

The terms cubic in the field strengths are given by
\begin{equation}
 \begin{aligned}
 \mathcal L^{(3)}={}&
 \frac12 g^{eee}_{ij,kl,mn}e_{a,ij}e_{r,kl}e_{r,mn}
 \\
 &+g^{e\mathcal E\mathcal E}_{ij,kl,mn}
 \big[\tfrac12 e_{a,ij}\mathcal E_{r,kl}\mathcal E_{r,mn}
      +e_{r,ij}\mathcal E_{a,kl}\mathcal E_{r,mn}\big]
 \\
 &+g^{ebb}_{ij,kl}
 \big[\tfrac12 e_{a,ij}b_{r,k}b_{r,l}+e_{r,ij}b_{a,k}b_{r,l}\big]
 \\
 &+g^{e\mathcal B\mathcal B}_{ij,kl}
 \big[\tfrac12 e_{a,ij}\mathcal B_{r,k}\mathcal B_{r,l}
      +e_{r,ij}\mathcal B_{a,k}\mathcal B_{r,l}\big]
 \\
 &+g^{\mathcal E b\mathcal B}_{ij,kl}
 \big[\mathcal E_{a,ij}b_{r,k}\mathcal B_{r,l}
      +\mathcal E_{r,ij}b_{a,k}\mathcal B_{r,l}
      +\mathcal E_{r,ij}b_{r,k}\mathcal B_{a,l}\big] .
 \end{aligned}
 \label{eq:c3-cubic-sk-action}
\end{equation}
As in section~\ref{sec:monopole-dipole-action}, each $g$ is an
independent real invariant tensor, symmetric under exchange of
identical fields, while the superscript labels the associated coupled fields.
All rotationally invariant contractions with the required reflection
parity are included: for example,
$g^{ebb}_{ij,kl}$ is a linear combination of
$\delta_{ij}\delta_{kl}$ and
$\delta_{ik}\delta_{jl}+\delta_{il}\delta_{jk}$.
Time reversal requires an even number of magnetic fields, so
reflection symmetry then selects $eee$ and $e\mathcal E\mathcal E$
in the purely electric sector, as well as $ebb$, $e\mathcal B\mathcal B$,
and $\mathcal E b\mathcal B$ in the sector with two magnetic fields.

Likewise, as in section~\ref{sec:monopole-dipole-action}, the terms multiplying
each $g$ follow by expanding the difference of the same cubic interaction
on the two branches to first order in the $a$ fields.
The KMS variation of the cubic terms is a total time derivative, as shown in
appendix~\ref{app:complete-curvature-action}. No cubic noise partner
is needed through weight four: cubic dissipative terms and
field-dependent noise start at weight five, and terms with three
$a$ fields have weight six.

Analogously to the $2+1$ dimensional case, we integrate by
parts and write the terms linear in the $a$ fields in the total Lagrangian
eq.~\eqref{eq:c3-full-sk-lagrangian} as
\[
 b_{a,i}G_{b,i}+\mathcal B_{a,k}G_{\mathcal B,k}
 +e_{a,ij}G_{e,ij}+\mathcal E_{a,ij}G_{\mathcal E,ij}.
\]
The cubic contribution to each coefficient is the derivative of
$\mathcal L^{(3)}$ with respect to the corresponding $a$ field strength.
Varying the action with respect to $B_{a,i}$ and $C_{a,k}$ and then
setting the $a$ fields to zero gives
\begin{equation}
 \begin{aligned}
 \dd[-G_{\mathcal B,k}\dd t+G_{\mathcal E,jk}\dd x^j]&=0,
 \\
 \dd[-G_{b,i}\dd t+G_{e,ji}\dd x^j]
 +\epsilon^{ijk}\dd x^j\wedge
 [-G_{\mathcal B,k}\dd t+G_{\mathcal E,lk}\dd x^l]&=0 .
 \end{aligned}
 \label{eq:c3-gauge-eom}
\end{equation}
The Bianchi identities in eq.~\eqref{eq:c3-bianchi} take the
following form for the physical $r$ fields:
\begin{equation}
 \dot b_{r,i}=\partial_j e_{r,ji},\qquad
 \dot{\mathcal B}_{r,k}=\partial_j\mathcal E_{r,jk}
                         +\epsilon_{kji}e_{r,ji} .
 \label{eq:c3-momentum-torque-balance}
\end{equation}

\subsection{Collective modes and attenuation}
\label{sec:two-form-modes}

We now study the dispersion relations and attenuation rates of the
collective modes of the gauge theory. To this end, we linearize the
equations of motion in eq.~\eqref{eq:c3-gauge-eom} about an
equilibrium state in which the electric and magnetic fields vanish.
The cubic interactions contribute only at second order in the $r$
fields. To linear order, $\mathcal L^{(2)}$ therefore gives the
following expressions for $G_{b,i}$, $G_{\mathcal B,k}$, $G_{e,ij}$,
and $G_{\mathcal E,ij}$:
\begingroup\color{revision}
\begin{equation}
 \begin{aligned}
 G_{b,i}={}&-\frac{b_{r,i}+\tau_b\dot b_{r,i}}\rho
 +\lambda_{b\mathcal B}
 \epsilon_{ijk}\partial_j\mathcal B_{r,k},
 \\
 G_{\mathcal B,k}={}&-\frac{\mathcal B_{r,k}
                          +\tau_{\mathcal B}\dot{\mathcal B}_{r,k}}{\mathcal I}
 +\lambda_{b\mathcal B}
 \epsilon_{kji}\partial_j b_{r,i},
 \\
 G_{e,ij}={}&
 \sum_{\ell=0}^2\frac{[P_\ell(e_r-\tau_{e,\ell}\dot e_r)]_{ij}}{c_{e,\ell}}
 +\sum_{(\ell,\ell')\in\mathcal S}
 \lambda_{\ell\ell'}
 (P_\ell)_{ij,am}\epsilon_{abc}\partial_b(P_{\ell'}\mathcal E_r)_{cm},
 \\
 G_{\mathcal E,ij}={}&
 \sum_{\ell=0}^2\frac{[P_\ell(\mathcal E_r
                    -\tau_{\mathcal E,\ell}\dot{\mathcal E}_r)]_{ij}}{c_{\mathcal E,\ell}}
 -\sum_{(\ell,\ell')\in\mathcal S}
 \lambda_{\ell\ell'}
 (P_{\ell'})_{ij,cm}\epsilon_{abc}\partial_b(P_\ell e_r)_{am} .
 \end{aligned}
 \label{eq:c3-explicit-constitutive-fields}
\end{equation}
\endgroup
Here $(P_\ell X)_{ij}=(P_\ell)_{ij,ab}X_{ab}$.
We seek plane-wave solutions of eqs.~\eqref{eq:c3-gauge-eom}
and~\eqref{eq:c3-momentum-torque-balance} proportional to
$\exp(-\im\omega t+\im kz)$, with $k\geq0$.
For $\omega\ne0$, the time--space components of
eq.~\eqref{eq:c3-gauge-eom} determine $G_{e,ij}$ and
$G_{\mathcal E,ij}$ in terms of the six gauge-invariant amplitudes
$G_{b,i}$ and $G_{\mathcal B,i}$. We invert
eq.~\eqref{eq:c3-explicit-constitutive-fields} and substitute the
field strengths into the Bianchi identities. The equations for
$G_{b,z}$ and $G_{\mathcal B,z}$ decouple, while the pairs
$(G_{b,x},G_{\mathcal B,y})$ and $(G_{b,y},-G_{\mathcal B,x})$
obey identical two-component equations.

At leading order, $G_{b,i}=-b_i/\rho$ and
$G_{\mathcal B,i}=-\mathcal B_i/\mathcal I$. The duality relations
$b_i=\rho\dot u_i$ and $\mathcal B_i=\mathcal I\dot\vartheta_i$
(appendix~\ref{app:three-dimensional-duality}) identify the two
decoupled modes as longitudinal sound and longitudinal rotation.
Each transverse branch is doubly degenerate.

We express the frequencies in terms of the compression modulus $K$,
shear modulus $\mu$, and relative-rotation stiffness $\kappa$.
The projections of the elastic distortion in
eq.~\eqref{eq:c3-distortion-projections} give
\begin{equation}
 c_{e,0}=3K,\qquad c_{e,1}=\frac\kappa2,\qquad c_{e,2}=2\mu .
 \label{eq:c3-stiffness-identification}
\end{equation}

For each branch $j$, the positive-frequency pole is
\begin{equation}
 \omega_j=\Omega_j-\im\Gamma_j+\text{higher-order terms},
 \label{eq:c3-longitudinal-real-shifts}
\end{equation}
with negative-frequency partner $-\omega_j^*$.
Here $\Omega_j$ is the real frequency including reversible
corrections, and $\Gamma_j=-\operatorname{Im}\omega_j$ is the
amplitude attenuation rate. We retain first order in the reversible
coefficients and transport times. \rev{Their products affect
attenuation only at the next derivative order.}

For bulk plane waves the rotation-gradient coefficients enter through
\begin{equation}
 \begin{aligned}
 c_{\mathcal E,\mathrm L}&=\frac{c_{\mathcal E,0}+2c_{\mathcal E,2}}{3},&
 c_{\mathcal E,\mathrm T}&=\frac{c_{\mathcal E,1}+c_{\mathcal E,2}}{2},
 \\
 \tau_{\mathcal E,\mathrm L}&=\frac{c_{\mathcal E,0}\tau_{\mathcal E,0}+2c_{\mathcal E,2}\tau_{\mathcal E,2}}{3c_{\mathcal E,\mathrm L}},&
 \tau_{\mathcal E,\mathrm T}&=\frac{c_{\mathcal E,1}\tau_{\mathcal E,1}+c_{\mathcal E,2}\tau_{\mathcal E,2}}{2c_{\mathcal E,\mathrm T}} .
 \end{aligned}
 \label{eq:c3-long-transverse-moduli}
\end{equation}
\rev{At leading order, the three rotation-gradient moduli enter the plane-wave stiffness
only through $c_{\mathcal E,\mathrm L}$ and $c_{\mathcal E,\mathrm T}$.
The corresponding transport times $\tau_{\mathcal E,\mathrm L}$ and
$\tau_{\mathcal E,\mathrm T}$ describe loss from longitudinal and
transverse rotation gradients. The third combination multiplies a total derivative in the leading
elastic action, as shown in eq.~\eqref{eq:b-gradient-boundary-identity}.
The reversible corrections can depend on the individual moduli,
as seen in $\alpha_{\mathrm L}$ below.}

The dispersion relations and attenuation rates are derived in
appendix~\ref{app:cosserat-pole-reduction}. We present the results for
the longitudinal and transverse modes in turn.

\rev{The longitudinal frequencies are}
\begin{equation}
 \Omega_{u,\mathrm L}^2=\frac{K+4\mu/3}{\rho}k^2,\qquad
 \Omega_{\vartheta,\mathrm L}^2=\frac{\kappa+(c_{\mathcal E,\mathrm L}-\alpha_{\mathrm L})k^2}{\mathcal I},
 \label{eq:c3-leading-longitudinal-frequencies}
\end{equation}
where
\[
 \alpha_{\mathrm L}
 \coloneqq\frac43\left[-\lambda_{10}c_{e,1}c_{\mathcal E,0}
                 +\lambda_{12}c_{e,1}c_{\mathcal E,2}\right].
\]
\rev{The longitudinal attenuation rates are}
\begin{equation}
 \begin{aligned}
 \Gamma_{u,\mathrm L}
 &=\frac{k^2}{2}\left[\frac{K\tau_{e,0}+4\mu\tau_{e,2}/3}{\rho}
                  +\frac{\tau_b}{\rho}(K+4\mu/3)\right],
 \\
 \Gamma_{\vartheta,\mathrm L}
 &=\frac{M^{2}}{2}\left(\tau_{e,1} + \tau_{\mathcal B}\right) + \frac{k^2}{2}\left[\frac{c_{\mathcal E,\mathrm L}\tau_{\mathcal E,\mathrm L}}{\mathcal I} + \frac{c_{\mathcal E,\mathrm L}\tau_{\mathcal B}}{\mathcal I}\right].
 \end{aligned}
 \label{eq:c3-longitudinal-eight-widths}
\end{equation}

\rev{We next consider the transverse modes. We denote the acoustic and
rotational branches by $-$ and $+$, respectively. Expanding the dispersion
relation and attenuation rate of the acoustic branch at small $k$, we obtain}
\begin{equation}
 \begin{aligned}
 \Omega_-
 ={}&c_{\mathrm T}k
 +\bigg[\frac{c_{\mathcal E,\mathrm T}-{\mathcal I}\mu/\rho}
                 {8\rho c_{\mathrm T}}
 +\frac{\beta_{\mathrm T}-\alpha_{\mathrm T}/4
         -\lambda_{b\mathcal B}\rho\mathcal I\,\mu/\rho}
        {2\rho c_{\mathrm T}}\bigg]k^3+O(k^5),
 \\
 \Gamma_-
 ={}&\frac{\mu k^2}{2\rho}(\tau_{e,2}+\tau_b)+O(k^4),
 \end{aligned}
 \label{eq:c3-acoustic-limits}
\end{equation}
where $c_{\mathrm T}\coloneqq\sqrt{\mu/\rho}$ is the transverse sound speed.
The reversible electric terms enter the transverse dispersion relations
through the combinations
\begingroup\color{revision}
\begin{equation}
 \begin{aligned}
 \alpha_{\mathrm T}
 &\coloneqq -\lambda_{11}c_{e,1}c_{\mathcal E,1}
   +\lambda_{12}c_{e,1}c_{\mathcal E,2},
 \\
 \beta_{\mathrm T}
 &\coloneqq \frac14\big[-\lambda_{11}c_{e,1}c_{\mathcal E,1}
   +\lambda_{12}c_{e,1}c_{\mathcal E,2}
   +\lambda_{21}c_{e,2}c_{\mathcal E,1}
   -\lambda_{22}c_{e,2}c_{\mathcal E,2}\big].
 \end{aligned}
 \label{eq:c3-reversible-spectral-combinations}
\end{equation}
\endgroup
\rev{These combinations,
$\alpha_{\mathrm L}$, and the magnetic correction proportional to
$\lambda_{b\mathcal B}$ are derived in Appendix~\ref{app:c3-reversible-projections}, alongside an explanation of why $\lambda_{01}$ does not
contribute to the dispersion relations at this order.}

\rev{The rotational branch starts at the homogeneous gap $M$.
Its leading wave-number dependence is quadratic,}
\begin{equation}
 \begin{aligned}
 \Omega_+
 ={}&\rev{M}+
 \bigg[\frac{c_{\mathcal E,\mathrm T}/{\mathcal I}+\kappa/(4\rho)}{2\rev{M}}
 -\frac{\alpha_{\mathrm T}
        -\kappa\lambda_{b\mathcal B}\mathcal I}
        {2{\mathcal I}\rev{M}}\bigg]k^2+O(k^4),
 \\
 \Gamma_+
 ={}&\frac{M^{2}}{2}\left(\tau_{e,1}+\tau_{\mathcal B}\right)
 +\bigg[\frac{c_{\mathcal E,\mathrm T}\tau_{\mathcal E,\mathrm T}}{2{\mathcal I}}
       +\frac{c_{\mathcal E,\mathrm T}\tau_{\mathcal B}}{2{\mathcal I}}
       +\frac{\kappa\tau_{e,1}}{8\rho}+\frac{\kappa\tau_b}{8\rho}\bigg]k^2+O(k^4).
 \end{aligned}
 \label{eq:c3-transverse-rotational-small-k}
\end{equation}

While the attenuation rates of the three acoustic modes vanish as $k^2$,
the three rotational modes have a common attenuation rate at $k=0$,
\begin{equation}
 \Gamma_{\vartheta,\mathrm L}(0)=\Gamma_+(0)
 =\frac{M^2}{2}(\tau_{e,1}+\tau_{\mathcal B}).
 \label{eq:c3-homogeneous-rotational-attenuation}
\end{equation}
At finite wave number, the longitudinal and transverse rotational
modes generally decay at different rates.

\section{Dislocation dynamics and attenuation}
\label{sec:dislocation-dynamics}
\subsection{Effective action for a fluctuating dislocation}
\label{sec:dislocation-action}

\rev{So far, we have studied the dynamics of the gauge fields in the
absence of defects. We now turn to the dynamics of the defects
themselves. In the dual gauge theory of three-dimensional Cosserat
elasticity, dislocations are strings charged under the two-form gauge
fields. A moving dislocation excites these fields, and their response
in turn affects the motion of the dislocation.}

\rev{We consider bending waves propagating along a screw dislocation
and investigate how the surrounding medium affects their dispersion
and attenuation. By integrating out the bulk gauge fields~\cite{FeynmanVernon:1963},
we derive an effective SK action for the transverse displacement
of the dislocation.
This extends the elastic-string
description of dislocation--phonon coupling~\cite{Lund:2019dislocations}
to a Cosserat medium with internal dissipation.}

We consider a straight screw dislocation along the $z$ axis with
Burgers vector $\boldsymbol b=b\hat{\boldsymbol z}$. We parametrize
the fluctuating dislocation by
\begin{equation}
 \boldsymbol R(z,t)=(X_1(z,t),X_2(z,t),z).
 \label{eq:d6-line-geometry}
\end{equation}

In the absence of vacancy or interstitial transport, the line velocity
$\boldsymbol v$ and unit tangent $\boldsymbol t$ must satisfy the glide
constraint $\boldsymbol v\cdot(\boldsymbol t\times\boldsymbol b)=0$.
As in two dimensions, this condition does not follow from the symmetry
algebra in eq.~\eqref{eq:c3-dual-electric-algebra}.
For the line in eq.~\eqref{eq:d6-line-geometry}, we have
\[
 \boldsymbol v=\partial_t\boldsymbol R=(\dot X_1,\dot X_2,0),\qquad
 \boldsymbol t=\frac{(\partial_z X_1,\partial_z X_2,1)}
                         {|\partial_z\boldsymbol R|}.
\]
The glide constraint thus reads
\[
 \boldsymbol v\cdot(\boldsymbol t\times\boldsymbol b)
 =\frac{b}{|\partial_z\boldsymbol R|}
 \left(\dot X_1\partial_z X_2-\dot X_2\partial_z X_1\right)=0 .
\]
Since the numerator is quadratic in the displacements, the constraint
allows both transverse polarizations at linear order.

We now construct an effective theory for the dislocation line, with
the two transverse displacements $X_\alpha(z,t)$, $\alpha=1,2$, as
its dynamical fields. The effective action for the line has two
contributions. A local action $I_{\mathrm{core}}$ describes the
short-distance physics of the dislocation core. Integrating out the
bulk gauge fields generates an additional contribution that describes
the response and thermal fluctuations of the surrounding solid.

We first write down $I_{\mathrm{core}}$. On the two branches of the
SK contour, we introduce the line configurations $X_{+,\alpha}$ and
$X_{-,\alpha}$ and define
$X_{r,\alpha}=(X_{+,\alpha}+X_{-,\alpha})/2$ and
$X_{a,\alpha}=X_{+,\alpha}-X_{-,\alpha}$.
A screw dislocation has a definite handedness. A reflection reverses
this handedness, so the two circular polarizations of a given screw
can have different frequencies and decay rates. The terms that
distinguish them involve the antisymmetric tensor $\epsilon_{\alpha\beta}$
in the transverse plane, with $\epsilon_{12}=1$.

For an unstressed solid, the quadratic core action through three
derivatives in the equations of motion is
\begin{equation}
 \begin{aligned}
 I_{\mathrm{core}}=\int\dd t\,\dd z\,\Big\{&
 M_{\mathrm c}\dot X_{a,\alpha}\dot X_{r,\alpha}
 -\mathcal T_{\mathrm c}\partial_zX_{a,\alpha}\partial_zX_{r,\alpha}
 \\
 &+\epsilon_{\alpha\beta}\big(
 h_M\dot X_{a,\alpha}\partial_z\dot X_{r,\beta}
 +h_{\mathcal T}\partial_z X_{a,\alpha}\partial_z^2 X_{r,\beta}\big)
 \\
 &\color{SKdiss}-X_{a,\alpha}
 \big(\zeta_{\mathrm c,0}-\zeta_{\mathrm c,z}\partial_z^2
 -\zeta_{\mathrm c,t}\partial_t^2\big)\dot X_{r,\alpha}
 \\
 &\color{SKdiss}-\zeta_{\mathrm c,H}\epsilon_{\alpha\beta}
 X_{a,\alpha}\partial_z\dot X_{r,\beta}
 \\
 &\color{SKnoise}+\im T X_{a,\alpha}
 \big(\zeta_{\mathrm c,0}-\zeta_{\mathrm c,z}\partial_z^2
 -\zeta_{\mathrm c,t}\partial_t^2\big)X_{a,\alpha}
 \\
 &\color{SKnoise}+\im T\zeta_{\mathrm c,H}\epsilon_{\alpha\beta}
 X_{a,\alpha}\partial_z X_{a,\beta}\color{black}\Big\}.
 \end{aligned}
 \label{eq:d6-local-core-sk-action}
\end{equation}
Here $M_{\mathrm c}$ is the inertia per unit length and
$\mathcal T_{\mathrm c}$ is the line tension. The reversible terms
with coefficients $h_M$ and $h_{\mathcal T}$ modify the inertia
and tension, respectively. The drag per unit length at zero
frequency and wave number is $\zeta_{\mathrm c,0}$.
The coefficients $\zeta_{\mathrm c,z}$ and $\zeta_{\mathrm c,t}$
describe its wave-number and frequency dependence, while
$\zeta_{\mathrm c,H}$ distinguishes the two polarizations.
Dynamical KMS symmetry fixes the noise terms in
\textcolor{SKnoise}{orange} in terms of the drag coefficients in
\textcolor{SKdiss}{blue}. These core parameters are independent
of the bulk coefficients (appendix~\ref{app:line-core-operators}).

Varying with respect to $X_{a,\alpha}$ and setting $X_a=0$ gives
the equation of motion of the uncoupled line,
\[
 \begin{aligned}
 0={}&M_{\mathrm c}\ddot X_{r,\alpha}
 -\mathcal T_{\mathrm c}\partial_z^2 X_{r,\alpha}
 +\epsilon_{\alpha\beta}\big(
 h_M\partial_z\ddot X_{r,\beta}
 +h_{\mathcal T}\partial_z^3 X_{r,\beta}\big)\\
 &+\big(\zeta_{\mathrm c,0}-\zeta_{\mathrm c,z}\partial_z^2
 -\zeta_{\mathrm c,t}\partial_t^2\big)\dot X_{r,\alpha}
 +\zeta_{\mathrm c,H}\epsilon_{\alpha\beta}\partial_z\dot X_{r,\beta}.
 \end{aligned}
\]
For a wave proportional to $e^{-\im\omega t+\im kz}$, the two
circular polarizations are eigenvectors of $\im\epsilon_{\alpha\beta}$
with eigenvalues $s=\pm1$. The two transverse displacements then
have equal amplitudes and a relative phase of $\pm\pi/2$.
In each polarization the equation of motion reduces to
$D^R_{\mathrm{core},s}(\omega,k)X_{r,s}(\omega,k)=0$, where the
inverse retarded response and the noise kernel are
\begin{equation}
 \begin{aligned}
 D^R_{\mathrm{core},s}
 &=(M_{\mathrm c}+s h_M k)\omega^2
 -(\mathcal T_{\mathrm c}-s h_{\mathcal T} k)k^2
 +\im\omega\zeta_{\mathrm c,s}(\omega,k),\\
 N_{\mathrm{core},s}&=2T\zeta_{\mathrm c,s}(\omega,k),\qquad
 \zeta_{\mathrm c,s}(\omega,k)
 =\zeta_{\mathrm c,0}+\zeta_{\mathrm c,z}k^2
 +\zeta_{\mathrm c,t}\omega^2+s\zeta_{\mathrm c,H}k .
 \end{aligned}
 \label{eq:d-core-circular-response}
\end{equation}

We next consider the coupling of the dislocation to the bulk gauge
fields. Since the Burgers vector is $\boldsymbol b=b\hat{\boldsymbol z}$,
the dislocation couples to the two-form gauge field $B_z$. The minimal
coupling is
\[
 I_{\mathrm{int}}=b\int_{\Sigma_X}B_z ,
\]
where $\Sigma_X$ is the worldsheet swept out by the dislocation.\footnote{After
rescaling time by $\sqrt{\mathcal T_{\mathrm c}/M_{\mathrm c}}$, the
leading reversible terms in eq.~\eqref{eq:d6-local-core-sk-action}
have the same form as the Schwinger--Keldysh action for transverse
fluctuations of a straight bosonic string in the Polyakov
formulation~\cite{Polyakov:1981bosonic}. The two-form gauge field
$B_z$ plays the role of the Kalb--Ramond field~\cite{Kalb:1974interstring}.}

We first consider a displacement along $x$, with $X_1=X$ and $X_2=0$.
The coupling for a displacement along $y$ follows by rotation about $z$.
Expanding the worldsheet integral about the straight line and
integrating by parts, we obtain
\begin{equation}
 I_{\mathrm{int}}[X,B]
 =b\int\dd t\,\dd z\,
 \left[(B_z)_{0z}+X e_{yz}
       +\frac{X^2}{2}\partial_x e_{yz}\right]_{x=y=0}
 +O(X^3).
 \label{eq:d6-gauge-worldsheet-vertex}
\end{equation}
Here $e_{yz}$ is the electric component of $H_z=\dd B_z$ defined in
 eq.~\eqref{eq:c3-gauge-em-fields}. In terms of the gauge potential, the electric field is
\begin{equation}
 e_{yz}=\partial_x(B_z)_{0z}-\partial_z(B_z)_{0x}
                           -\partial_t(B_z)_{xz} .
 \label{eq:d6-explicit-electric-vertex}
\end{equation}
By the duality map in
eq.~\eqref{eq:c3-current-components}, it equals
$\sigma_{yz}$, the $z$-directed force per unit area on a surface
normal to $y$. Appendix~\ref{app:worldsheet-response} derives
eq.~\eqref{eq:d6-gauge-worldsheet-vertex} from the worldsheet coupling.

The linear term $b\int\dd t\,\dd z\,X\sigma_{yz}$ in
eq.~\eqref{eq:d6-gauge-worldsheet-vertex} shows that the stress
$\sigma_{yz}$ exerts a force per unit length $b\sigma_{yz}$ on the
dislocation in the $x$ direction. This is the $x$ component of the
Peach--Koehler force~\cite{Peach:1950force}. In general, the force per unit length exerted
by a stress field $\sigma_{ij}$ on a dislocation with Burgers vector
$\boldsymbol b$ and unit tangent $\boldsymbol t$ is
\[
 f_{\mathrm{PK},i}=\epsilon_{ijk}\sigma_{j\ell}b_\ell t_k .
\]
For the screw dislocation considered here, this reduces to
$\boldsymbol f_{\mathrm{PK}}=b(\sigma_{yz},-\sigma_{xz},0)$.

\rev{The difference between the forward and backward linear
couplings gives $b\int\dd t\,\dd z\,\allowbreak[X_a e_{r,yz}+X_r e_{a,yz}]$,
as derived in eq.~\eqref{eq:d-worldsheet-sk-vertex}.}

We now integrate out the bulk gauge fields to obtain their contribution
to the effective action of the dislocation. Since the continuum
description breaks down at the core, we restrict the transverse
momentum $\boldsymbol p=(p_x,p_y)$ to $|\boldsymbol p|<\Lambda$,
where $\Lambda^{-1}$ is of the order of the core radius.
The expansion in the displacement requires $\Lambda|X|\ll1$ and
$|kX|\ll1$.

\rev{Two contributions to the effective action are quadratic in $X$.
The first comes from two insertions of $bX e_{yz}$ in
eq.~\eqref{eq:d6-gauge-worldsheet-vertex}. The second comes from
evaluating $\tfrac12 bX^2\partial_x e_{yz}$ in the static field
produced by the straight dislocation through the coupling $b(B_z)_{0z}$.}

\rev{To evaluate the first contribution, we integrate over the bulk
fields with the quadratic action of section~\ref{sec:two-form-action}
at fixed $X_r$ and $X_a$,}
\begin{equation}
 \begin{aligned}
 e^{\im\rev{I_{\mathrm{ind}}^{\mathrm{lin}}}[X_r,X_a]}
 ={}&\int\mathcal D B_r\mathcal D B_a\mathcal D C_r\mathcal D C_a
 \\
 &\times\exp\bigg\{\im I_{\mathrm{bulk}}[B,C]
 +\im b\int\dd t\,\dd z\,
 [X_a e_{r,yz}+X_r e_{a,yz}]\bigg\} .
 \end{aligned}
 \label{eq:d6-bulk-influence-integral}
\end{equation}
\rev{Evaluating this Gaussian integral gives}
\begin{equation}
 \rev{I_{\mathrm{ind}}^{\mathrm{lin}}}=\int\frac{\dd\omega\,\dd k}{(2\pi)^2}
 \bigg[-X_a(-\omega,-k)\Pi^R(\omega,k)X_r(\omega,k)
 +\frac{\im}{2}X_a(-\omega,-k)N_X(\omega,k)X_a(\omega,k)\bigg] .
 \label{eq:d6-induced-line-action}
\end{equation}
The kernel $\Pi^R$ determines the force exerted by the induced
stress on the line, and $N_X$ describes the fluctuations of this
force.

\begingroup\color{revision}
\readedit{For the second contribution, the difference between the two
branches gives $(X_+^2-X_-^2)/2=X_aX_r$. The resulting term is local
in $t$ and $z$. A uniform translation of the straight line costs
no energy, so this contribution must cancel the static response
$\Pi^R(0,0)$ from the linear coupling. The induced action is therefore}
\begin{equation}
 I_{\mathrm{ind}}
 =I_{\mathrm{ind}}^{\mathrm{lin}}
 +\int\frac{\dd\omega\,\dd k}{(2\pi)^2}\,
 X_a(-\omega,-k)\Pi^R(0,0)X_r(\omega,k) .
 \label{eq:d6-static-induced-action}
\end{equation}
\readedit{Combining the two terms gives the self-energy of the line,}
\endgroup
\begin{equation}
 \Sigma^R(\omega,k)=\Pi^R(\omega,k)-\Pi^R(0,0),
 \qquad\Sigma^R(0,0)=0 .
 \label{eq:d6-main-influence-kernel}
\end{equation}

The self-energy is thus determined by $\Pi^R$.
To see how $\Pi^R$ is related to the bulk response, let
$e_{yz}^{\mathrm{ind}}(\omega,\boldsymbol p,k)$ denote the retarded
change in $e_{yz}$ per unit source $bX_r(\omega,k)$ in
eq.~\eqref{eq:d6-bulk-influence-integral}. The source is localized
at $x=y=0$, so all transverse momenta contribute to the stress
at the line. Varying eqs.~\eqref{eq:d6-bulk-influence-integral}
and~\eqref{eq:d6-induced-line-action} with respect to $X_a$ at
$X_a=0$ gives the same force per unit length
from the linear coupling,
\[
 -\Pi^R(\omega,k)X_r(\omega,k)
 =b\,\delta\langle e_{yz}\rangle_{\rm line}
 =b^2 X_r(\omega,k)\int_{|\boldsymbol p|<\Lambda}
 \frac{\dd^2\boldsymbol p}{(2\pi)^2}\,
 e_{yz}^{\mathrm{ind}}(\omega,\boldsymbol p,k).
\]
The term $bX_r e_{a,yz}$ shifts the coefficient $G_{e,yz}$ in
the gauge equations of motion by $bX_r$. Solving these equations
together with the Bianchi identities gives $e_{yz}^{\mathrm{ind}}$
and hence $\Pi^R$, including both the contact response and the
contribution from propagating bulk modes
(appendix~\ref{app:defect-self-energy-derivation}).

We now combine the core and bulk contributions for both transverse
displacements. Writing the kernels in eq.~\eqref{eq:d-core-circular-response}
in the Cartesian basis $(X_1,X_2)$ as in
appendix~\ref{app:line-core-operators}, we obtain the quadratic line action
\begin{equation}
 \begin{aligned}
 I_{\mathrm{line}}=\int_q\bigg[&
 X_{a,\alpha}(-q)
 [D^R_{\mathrm{core},\alpha\beta}-\Sigma^R\delta_{\alpha\beta}]
 X_{r,\beta}(q)
 \\
 &+\frac{\im}{2}X_{a,\alpha}(-q)
 [N_{\mathrm{core},\alpha\beta}+N_X\delta_{\alpha\beta}]
 X_{a,\beta}(q)\bigg],
 \end{aligned}
 \label{eq:d6-line-sk-action}
\end{equation}
where $q=(\omega,k)$ and
$\int_q=\int\dd\omega\,\dd k/(2\pi)^2$. The bulk noise is
\begin{equation}
 N_X=-\frac{2T}{\omega}\operatorname{Im}\Sigma^R .
 \label{eq:d6-line-noise}
\end{equation}
At order $b^2$, isotropy, reflection, and reciprocity make the bulk
self-energy proportional to $\delta_{\alpha\beta}$. The core response
can distinguish the two circular polarizations.

\subsection{Drag, line tension and inertia}
\label{sec:screw-drag}
\begingroup\color{revision}
Two limits of the self-energy isolate the effects of the surrounding
solid on the line. A static bend probes the line tension, whereas
a rigid transverse oscillation probes the inertia and drag per unit
length. Projecting eq.~\eqref{eq:d6-line-sk-action} onto the circular
polarizations of eq.~\eqref{eq:d-core-circular-response}, we obtain
\begin{equation}
 \mathcal T_{\mathrm{eff},s}(k)=\mathcal T_{\mathrm c}-s h_{\mathcal T}k
 +\frac{\operatorname{Re}\Sigma^R(0,k)}{k^2},\qquad
 M_{\mathrm{eff}}(\omega)=M_{\mathrm c}
 -\frac{\operatorname{Re}\Sigma^R(\omega,0)}{\omega^2}.
 \label{eq:screw-inertia-tension}
\end{equation}
The bulk shifts the tension equally for both polarizations.
For uniform motion ($k=0$), the core correction $s h_M k$ vanishes.
The total drag at zero frequency is $\zeta_{\mathrm c,0}+\zeta_{\mathrm{ind}}$,
where
\begin{equation}
 \zeta_{\mathrm{ind}}\coloneqq\lim_{\omega\to0^+}
 \frac{-\operatorname{Im}\Sigma^R(\omega,0)}{\omega} .
 \label{eq:d6-low-frequency-drag}
\end{equation}

The drag is sensitive to the structure of the core. At transverse
wave numbers well below $p_{\mathrm s}\coloneqq
\sqrt{2c_{e,1}/c_{\mathcal E,\mathrm L}}$, the local rotation follows
the rotation of the displacement field. At shorter distances the
energy cost of rotation gradients suppresses this adjustment, and
the antisymmetric stress contributes to the drag. For the sharp
cutoff used here, appendix~\ref{app:screw-limits} gives
\begin{equation}
 \zeta_{\mathrm{ind}}\simeq\frac{b^2\Lambda^2}{16\pi}
 \begin{cases}
 c_{e,2}\tau_{e,2},&\Lambda\ll p_{\mathrm s},\\
 c_{e,2}\tau_{e,2}+c_{e,1}\tau_{e,1},&\Lambda\gg p_{\mathrm s}.
 \end{cases}
\end{equation}

The long-range strain field gives a logarithmic contribution to
both the tension and the inertia.
In an infinite medium, the bend wavelength and the distance sound
travels in one oscillation period set the respective infrared scales.
For the minimal coupling in eq.~\eqref{eq:d6-gauge-worldsheet-vertex},
we find, up to additive constants,
\begin{equation}
 \begin{aligned}
 \mathcal T_{\mathrm{eff},s}(k)-(\mathcal T_{\mathrm c}-s h_{\mathcal T}k)
 &=\frac{b^2}{4\pi}\frac{3c_{e,0}c_{e,2}}{2(c_{e,0}+2c_{e,2})}
 \ln\frac{\Lambda}{|k|}+o(1),\\
 M_{\mathrm{eff}}(\omega)-M_{\mathrm c}
 &=\frac{\rho b^2}{4\pi}\ln\frac{\Lambda c_{\mathrm T}}{|\omega|}
 -\frac{\rho b^2}{8}\tau_b|\omega|+o(|\omega|).
 \end{aligned}
 \label{eq:screw-nonlocal}
\end{equation}
Both logarithms have the same coefficients as in isotropic elasticity.
Using $c_{e,0}=3K$ and $c_{e,2}=2\mu$, we can write the coefficient
in the line tension as
\[
 \frac{b^2}{4\pi}\frac{9K\mu}{3K+4\mu}
 =\frac{\mu b^2}{4\pi}\frac{1+\nu}{1-\nu},
\]
where $\nu$ is Poisson's ratio. This is the elastic line tension
coefficient for a screw dislocation~\cite{deWit:1959line,Szajewski:2015tension}.
The coefficient $\rho b^2/(4\pi)$ in the inertia likewise agrees
with the low-frequency result for an oscillating screw
dislocation~\cite{Pillon:2007inertia,Pellegrini:2010mass}.

The same transverse sound response that gives the radiative drag
$\rho b^2|\omega|/8$ in elastodynamics~\cite{Pillon:2007inertia,Pellegrini:2010mass}
also gives a correction to the inertia when the bulk is dissipative.
For the minimal coupling, this correction is $-\tau_b$ times the
radiative drag at leading order in $|\omega|$, as derived in
appendix~\ref{app:screw-limits}. A dissipative correction to the
dislocation coupling linear in frequency would enter at the same order.
\endgroup

\subsection{Dispersion and attenuation of bending waves}
\label{sec:bending-waves}

We now study the propagation and attenuation of bending waves along a
screw dislocation. In section~\ref{sec:screw-drag}, we considered a
static deformation ($\omega=0$) and a spatially uniform oscillation
($k=0$) separately. For a propagating wave, we must evaluate the
self-energy $\Sigma^R(\omega,k)$ with both $\omega$ and $k$ nonzero.

Since the bulk self-energy is the same for both polarizations,
it shifts each inverse response in eq.~\eqref{eq:d-core-circular-response}
by $-\Sigma^R$. The bending-wave pole $\omega_s=\Omega_s-\im\Gamma_s$
therefore satisfies
\begin{equation}
 D^R_{\mathrm{core},s}(\omega,k)-\Sigma^R(\omega,k)=0 .
 \label{eq:d6-line-pole}
\end{equation}
The amplitude decays at rate $\Gamma_s$ and the energy at rate
$2\Gamma_s$. For a narrow resonance, expanding the inverse response
to first order in $\Gamma_s$ gives
\begin{equation}
 \operatorname{Re}D^R_{\mathrm{core},s}(\Omega_s,k)
 -\operatorname{Re}\Sigma^R(\Omega_s,k)=0,\qquad
 \Gamma_s=\left.
 \frac{\operatorname{Im}D^R_{\mathrm{core},s}
       -\operatorname{Im}\Sigma^R}
 {\partial_\omega\operatorname{Re}(D^R_{\mathrm{core},s}-\Sigma^R)}
 \right|_{\omega=\Omega_s} .
 \label{eq:d6-resonance-width}
\end{equation}

We expand about the bare bending-wave frequency, obtained by
setting the core drag and $\Sigma^R$ to zero in eq.~\eqref{eq:d6-line-pole},
\begin{equation}
 \omega_{0,s}^2(k)
 =\frac{(\mathcal T_{\mathrm c}-s h_{\mathcal T} k)k^2}{M_{\mathrm c}+s h_M k} .
 \label{eq:d6-core-reference-frequency}
\end{equation}
The slope of the real inverse core response at $\omega_{0,s}$
determines the corresponding inertia per unit length,
\begin{equation}
 M_{\mathrm c,s}(k)\coloneqq
 \frac{\partial_\omega\operatorname{Re}D^R_{\mathrm{core},s}
       (\omega_{0,s},k)}{2\omega_{0,s}}
 =M_{\mathrm c}+s h_M k .
 \label{eq:d6-effective-core-inertia}
\end{equation}

For a simple pole with positive slope and a self-energy smooth
near $\omega_{0,s}$, the bulk changes the slope by $O(b^2)$.
Keeping terms linear in the core drag and in $\Sigma^R=O(b^2)$,
and dropping their products, we obtain
\begin{equation}
 \begin{aligned}
 \Omega_s&=\omega_{0,s}
 +\frac{\operatorname{Re}\Sigma^R(\omega_{0,s},k)}
 {2M_{\mathrm c,s}\omega_{0,s}},\\
 \Gamma_s&=\frac{\operatorname{Im}D^R_{\mathrm{core},s}(\omega_{0,s},k)}
 {2M_{\mathrm c,s}\omega_{0,s}}
 -\frac{\operatorname{Im}\Sigma^R(\omega_{0,s},k)}
 {2M_{\mathrm c,s}\omega_{0,s}} .
 \end{aligned}
 \label{eq:d6-plotted-poles}
\end{equation}
The first term in $\Gamma_s$ is the intrinsic core loss. The second
is the loss induced by the bulk, whose modes retain their finite
widths. Evaluating the response at the bare bending-wave frequency $\omega_{0,s}$
allows us to determine the contribution of each bulk channel from
the power dissipated in it (section~\ref{sec:dissipation-channels}).

\begin{figure}[H]
 \centering
 \includegraphics[width=\linewidth]{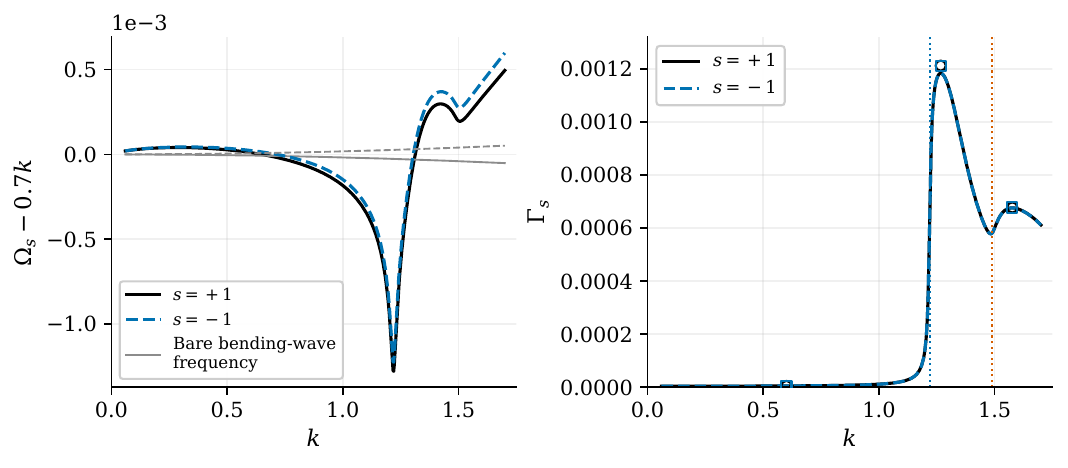}
 \caption{Bending waves for the parameters in
 eq.~\eqref{eq:d6-numerical-parameters}. Left: real frequency
 shifts relative to $\sqrt{\mathcal T_{\mathrm c}/M_{\mathrm c}}\,k=0.7k$
 for the two circular polarizations and
 \rev{the corresponding bare bending-wave frequencies $\omega_{0,s}$ (gray). Right: lines show the total leading-order
 attenuation in eq.~\eqref{eq:d6-plotted-poles}. Markers show direct solutions of
 the complex pole equation (appendix~\ref{app:numerics}).}
 Dotted lines mark the crossings of the bare bending-wave frequency ($s=+1$) with the bulk dispersions shown in fig.~\ref{fig:d6-crossings}.}
 \label{fig:d6-dispersion}
\end{figure}

Figure~\ref{fig:d6-dispersion} shows the dispersion and attenuation
of both circular polarizations obtained from eq.~\eqref{eq:d6-plotted-poles}
with the parameters in eq.~\eqref{eq:d6-numerical-parameters}.
The two polarizations have nearly equal bare bending-wave frequencies,
$\omega_{0,s}\simeq0.7k$.

The right panel of fig.~\ref{fig:d6-dispersion} shows two peaks in
the attenuation rate of each polarization, a dominant one near
$k=1.267$ and a smaller one near $k=1.576$. Near each peak, the moving
dislocation excites bulk modes more strongly, which increases the rate
at which the bending wave loses energy. In the following subsections,
we identify the bulk mode responsible for each peak.

\subsection{Resonant coupling to bulk excitations}
\label{sec:bulk-resonances}

A bending wave fixes the component $k$ of the bulk wave vector
along the line. The transverse momentum $p_\perp$ is free to vary,
so each bulk branch in section~\ref{sec:two-form-modes} contributes
a continuum of frequencies. Resonant excitation is possible when
\begin{equation}
 \omega_{0,s}(k)\simeq\Omega_j(Q),\qquad
 Q=\sqrt{k^2+p_\perp^2},\qquad 0\leq p_\perp<\Lambda,
 \label{eq:d6-bulk-overlap}
\end{equation}
and the stress coupled to the line has a nonzero matrix element
for that mode. The frequencies $\Omega_j$ include the reversible
corrections.

\begin{figure}[tbp]
 \centering
 \includegraphics[width=0.88\linewidth]{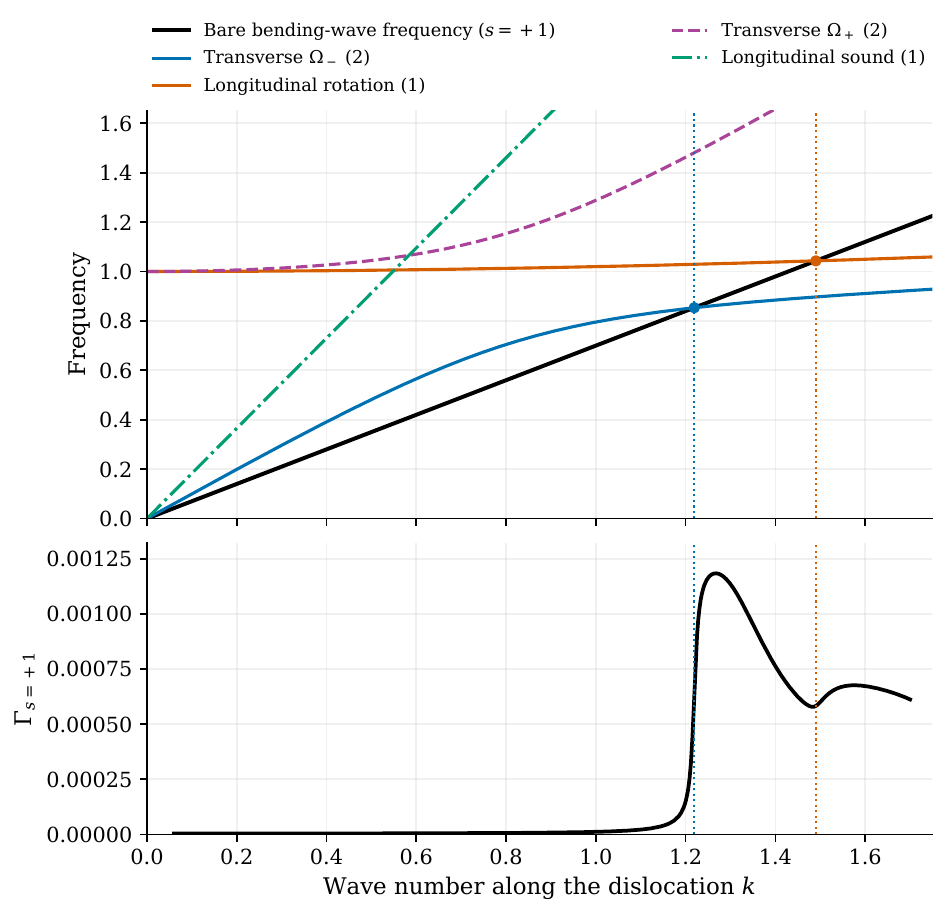}
 \caption{Crossings of the bending-wave and bulk dispersions,
 compared with the attenuation peaks. Top: the bare bending-wave frequency
 $\omega_{0,s}$ for $s=+1$ and the four distinct bulk frequencies at
 $Q=k$, calculated without dissipation and with the seven reversible
 terms retained; numbers in parentheses count polarizations. Bottom:
 the attenuation rate $\Gamma_{s=+1}$ of the bending wave from
 fig.~\ref{fig:d6-dispersion} on the same horizontal axis. Dotted lines
 mark the crossings of the bare bending-wave frequency with the bulk dispersions.}
 \label{fig:d6-crossings}
\end{figure}

Figure~\ref{fig:d6-crossings} compares the bare bending-wave frequency $\omega_{0,s}(k)$ for $s=+1$ with the four
distinct bulk frequencies at $Q=k$, the edge of the transverse
momentum continuum. There are two nonzero intersections for the parameters given in
 eq.~\eqref{eq:d6-numerical-parameters}:
\begin{equation}
 k\simeq1.2192\quad\text{with }\Omega_-(Q=k),\qquad
 k\simeq1.4902\quad\text{with }\Omega_{\vartheta,\mathrm L}(Q=k) .
 \label{eq:d6-reference-crossings}
\end{equation}
The longitudinal phonon and upper transverse branch remain
off resonance with the line in this range, but their dissipative
responses are included in the bulk kernel.

The first crossing involves the gapless transverse branch. At finite momentum
this mode contains both transverse displacement and local rotation.
Its enhanced response produces the dominant attenuation maximum.
Since the bending wave begins to excite this mode with finite strength right above the crossing,
the attenuation would jump there if the bulk modes were undamped.
Damping broadens their resonances, so the bending wave also excites modes slightly off resonance,
and makes the attenuation rise smoothly.
The maximum occurs above the crossing because the response integrates
over transverse momenta with weights set by the stress matrix elements
and the bulk mode widths.

For the second crossing, on the other hand, the amplitude
for exciting longitudinal rotation is shown below to vanish. At the
crossing point, the bulk wave vector is identical to that of the
bending wave. Under rotations about the dislocation, longitudinal
rotation is then invariant, whereas the bending displacement is not.
Rotational symmetry therefore forbids a coupling between them.
Above the crossing, eq.~\eqref{eq:d6-bulk-overlap} is satisfied at
finite $p_\perp$, where the amplitude becomes nonzero.

\subsection{Dissipation channels and the origin of the second peak}
\label{sec:dissipation-channels}

Figure~\ref{fig:d6-crossings} suggests that the second peak in the
attenuation rate arises from longitudinal rotation. Yet the
longitudinal rotational mode at the crossing has zero transverse
momentum and does not couple to the bending wave. We therefore
examine whether longitudinal rotations at finite transverse
momentum account for the peak.

\begin{figure}[tbp]
 \centering
 \includegraphics[width=\linewidth]{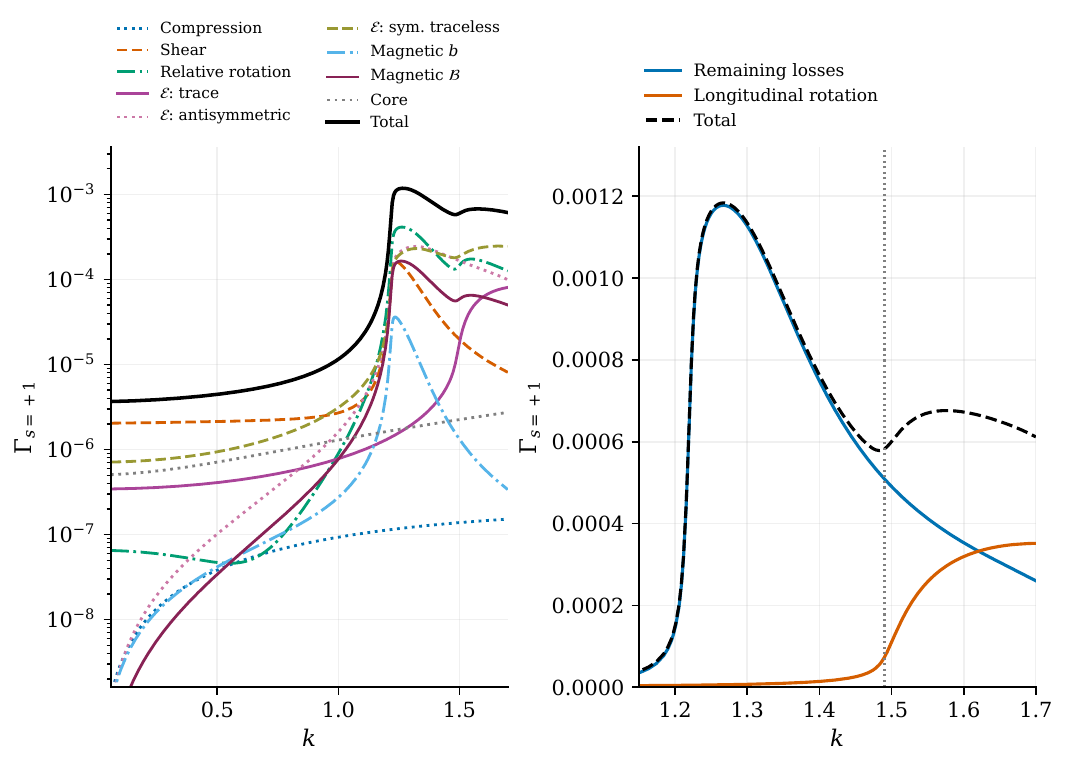}
 \caption{Contributions of the dissipation channels to the attenuation of the bending wave.
 \rev{Left: separate contributions from the eight bulk dissipative channels, the core loss,}
 \rev{and the total for $s=+1$, on a logarithmic scale. This total is the
 same leading-order curve shown in fig.~\ref{fig:d6-dispersion}, evaluated
 at the bare bending-wave frequency $\omega_{0,s}$.} Right: the contribution of
 rotation parallel to the bulk wave vector, together with all
 remaining losses (including the core) and their total for $s=+1$.
 The vertical dotted line marks where the bare bending-wave frequency crosses the longitudinal rotational branch.
 The parameters are those of
 eq.~\eqref{eq:d6-numerical-parameters}.}
 \label{fig:d6-loss-channels}
\end{figure}

Figure~\ref{fig:d6-loss-channels} shows two decompositions of the
same attenuation rate. The left panel separates the core loss and
the eight bulk dissipation channels in eq.~\eqref{eq:c3-real-space-sk-action}.
Since a single mode can dissipate energy through several channels,
the right panel isolates the contribution of longitudinal rotation
across all eight channels.

To evaluate the individual losses, we express
$\operatorname{Im}\Sigma^R$ in terms of the power
dissipated in the solid (appendix~\ref{app:defect-self-energy-derivation}).
The leading-order rate in eq.~\eqref{eq:d6-plotted-poles} then takes the form
\[
 \Gamma_s =
 \frac{\operatorname{Im}D^R_{\mathrm{core},s}(\omega_{0,s},k)}
      {2M_{\mathrm c,s}\omega_{0,s}}
 +\sum_{\ell=0}^2\bigl(\Gamma_{e,\ell}+\Gamma_{\mathcal E,\ell}\bigr)
 +\Gamma_b+\Gamma_{\mathcal B} .
\]
The first term is the core loss. To evaluate the bulk terms, we
use the electric and magnetic fields induced by the bending wave
at the bare bending-wave frequency $\omega_{0,s}(k)$. The superscript
$\mathrm{ind}$ denotes the response per unit $bX$, as defined in
eq.~\eqref{eq:d6-induced-fields}. For $\ell=0,1,2$, we find
\begin{equation}
 \begin{aligned}
 \Gamma_{e,\ell}&=\frac{b^2}{2M_{\mathrm c,s}}
 \int\frac{\dd^2\boldsymbol p}{(2\pi)^2}\,
 \frac{\tau_{e,\ell}}{c_{e,\ell}}
 |P_\ell e^{\mathrm{ind}}|^2,\\
 \Gamma_{\mathcal E,\ell}&=\frac{b^2}{2M_{\mathrm c,s}}
 \int\frac{\dd^2\boldsymbol p}{(2\pi)^2}\,
 \frac{\tau_{\mathcal E,\ell}}{c_{\mathcal E,\ell}}
 |P_\ell\mathcal E^{\mathrm{ind}}|^2,\\
 \Gamma_b&=\frac{b^2\tau_b}{2\rho M_{\mathrm c,s}}
 \int\frac{\dd^2\boldsymbol p}{(2\pi)^2}|b^{\mathrm{ind}}|^2,\\
 \Gamma_{\mathcal B}&=\frac{b^2\tau_{\mathcal B}}{2{\mathcal I} M_{\mathrm c,s}}
 \int\frac{\dd^2\boldsymbol p}{(2\pi)^2}|\mathcal B^{\mathrm{ind}}|^2 .
 \end{aligned}
 \label{eq:d6-positive-loss-channels}
\end{equation}
The integrals have the same cutoff $|\boldsymbol p|<\Lambda$ as
the self-energy. Each contribution is nonnegative.

Shear and rotation-gradient losses dominate at small $k$ in the
range shown in the left panel of fig.~\ref{fig:d6-loss-channels}.
To isolate the contribution of longitudinal rotation in the right
panel, we project the source onto this mode before evaluating
the dissipated power.

The bulk response is proportional to $\delta_{\alpha\beta}$, so we
may take the line displacement along $x$ for either circular
polarization. The coupling $bX e_{yz}$ then selects the source
$P_{ij}=\delta_{iy}\delta_{jz}$. Longitudinal rotation is a rotation
about the bulk wave vector $\boldsymbol q=(p_x,p_y,k)$. Writing
$\boldsymbol n=\boldsymbol q/Q$, we project the axial vector of
$P_{ij}$ onto this direction,
\begin{equation}
 (P_{\mathrm{rot,L}})_{ij}
 =\frac12\epsilon_{ijk}n_k n_m\epsilon_{abm}P_{ab} .
 \label{eq:d6-longitudinal-rotation-response}
\end{equation}
The projected source is proportional to $n_x=p_x/Q$. Thus the
coupling vanishes at the continuum edge $p_\perp=0$ but is nonzero
for $p_x\ne0$.

We sum the eight bulk losses for this projected source to obtain
the contribution $\Gamma_{\mathrm{rot,L}}$ of longitudinal rotation
to the attenuation rate, as in eq.~\eqref{eq:d6-longitudinal-loss}. Rotations about $\boldsymbol q$ and
reflection symmetry forbid interference with the other components
in the dissipated power. We can therefore subtract
$\Gamma_{\mathrm{rot,L}}$ from $\Gamma_s$ to obtain the remaining
losses, including the core loss.

The right panel of fig.~\ref{fig:d6-loss-channels} shows that
the second peak disappears when the longitudinal rotational
contribution is subtracted. For $s=+1$, longitudinal rotation
accounts for about $44\%$ of the total attenuation at the second
peak ($k\simeq1.576$), compared with only $0.5\%$ at the first
($k\simeq1.267$). Above the longitudinal rotation threshold,
$\Gamma_{\mathrm{rot,L}}$ initially grows faster than the remaining
losses decrease. The total attenuation reaches its maximum when
these slopes balance, while $\Gamma_{\mathrm{rot,L}}$ is still rising.

\section{Discussion and outlook}
\label{sec:discussion}

We have developed a Schwinger--Keldysh construction of dissipative
gauge theories with nonuniform higher-form symmetries, extending
the conservative framework of ref.~\cite{Hirono:2024symmetry}.
The dissipative theory preserves the restrictions on charged-probe
\rev{motion fixed by the symmetry algebra. Dynamical KMS symmetry
constrains both nonlinear interactions and the relation between
quadratic dissipation and thermal fluctuations~\cite{Yoshimura:2026photons}.}

For the gauge theories dual to Cosserat elasticity in two and three
spatial dimensions, we classified the symmetry-allowed terms through
next-to-leading order, including reversible corrections, dissipation,
thermal noise, and cubic interactions. In both theories, acoustic
attenuation rates vanish as $k^2$. At $k=0$, rotational modes can
still decay at a rate proportional to the squared rotational gap.
In two dimensions, integrating out the rotational mode yields the
dissipative scalar-charge gauge theory.

In three dimensions, we \rev{integrated out the bulk fields to obtain
their contribution to the SK action of a screw dislocation. Together
with the local core action, this determines the dispersion, attenuation,
and thermal noise of bending waves.
For a straight dislocation, the induced drag depends on the core
cutoff. With minimal coupling, damped transverse sound gives a
nonanalytic $|\omega|$ correction to the inertia.}
In our numerical example, transverse sound produces the dominant
attenuation peak and gapped longitudinal rotation produces a second
peak at a larger wave number.

Including energy transport would allow temperature fluctuations and coupling
between defect motion and heat flow. Nonlinear viscoelastic hydrodynamics provides a framework
for treating thermal and elastic variables together, and has a dual
higher-form description~\cite{ArmasJain:2020viscoelastic}. Extending
this description to an independent local rotation would allow us
to examine how heat transport modifies the rotational relaxation
and the force on a moving defect.

A finite density of dynamical defects is another direction. Dual
gauge descriptions of dislocation-mediated melting in two and three
spatial dimensions provide an equilibrium starting point for such
an extension~\cite{Beekman:2017dual2d,Beekman:2017dual3d}. An SK action
could then describe defect transport and relaxation.

\acknowledgments
S.~A.\ is supported by the National Research Foundation of Korea
(NRF) through the Grants: RS-2023-NR077094 funded by the Korean government (MSIT); RS-2024-00441954 (G-LAMP); and RS-2020-NR049598, the Center for Quantum Spacetime (CQUeST) of Sogang University under the Basic Science Research Program funded by the Ministry of Education. Y.~H.\ is supported in part by JSPS KAKENHI Grant Numbers
JP22H05111, JP22H05118, and JP24K23186, and by JST, PRESTO
Grant Number JPMJPR24K8. G.~Y.\ is supported by JST SPRING, Japan Grant Number JPMJSP2138.

\begin{samepage}
The authors used ChatGPT and Codex (OpenAI) and Claude (Anthropic)
to assist with analytical derivations, numerical calculations, literature
searches, and the preparation and revision of the manuscript. We used SymPy to check analytical
calculations, including the dispersion relations and the dynamical
KMS invariance of the cubic interactions. The authors take full
responsibility for the content of this work.
\par\end{samepage}

\appendix
\section{Conventions}
\label{app:conventions}

\label{app:form-conventions}

We use $x^\mu=(x^0,x^i)$, with $x^0\coloneqq t$,
$\mu=0,\ldots,d$, and $i=1,\ldots,d$, in $D=d+1$ dimensions.
The metric is
$\eta_{\mu\nu}=\operatorname{diag}(-1,+1,\ldots,+1)$ and the orientation is
\begin{equation}
 \mathrm{vol}_D=\rev{\dd x^0}\wedge\dd x^1\wedge\cdots\wedge\dd x^d,
 \qquad \epsilon_{01\cdots d}=1 .
 \label{eq:a-orientation}
\end{equation}
Spatial Levi--Civita symbols have $\epsilon_{12}=1$ in two dimensions
and $\epsilon_{123}=1$ in three. Spatial indices are raised and
lowered with $\delta_{ij}$, whereas raising all spacetime indices
gives $\epsilon^{01\cdots d}=-1$. Exterior products and derivatives
are defined by
\begin{equation}
 A^{(p)}=\frac1{p!}A_{\mu_1\cdots\mu_p}
 \dd x^{\mu_1}\wedge\cdots\wedge\dd x^{\mu_p},\qquad
 (\dd A)_{\mu_0\cdots\mu_p}
 =(p+1)\partial_{[\mu_0}A_{\mu_1\cdots\mu_p]} .
 \label{eq:a-exterior-derivative}
\end{equation}
Antisymmetrization includes the factorial weight. The Hodge dual
satisfies
\begin{equation}
 \alpha\wedge\star\beta
 =\frac1{p!}\alpha_{\mu_1\cdots\mu_p}
                 \beta^{\mu_1\cdots\mu_p}\mathrm{vol}_D,
 \qquad
 \star\star\alpha=(-1)^{p(D-p)+1}\alpha .
 \label{eq:a-hodge-convention}
\end{equation}
In particular, for a two-form $f$ in $2+1$ dimensions with
$f_{0i}=e_i$ and $f_{12}=b$,
$f\wedge\star f=(b^2-e_i e_i)\mathrm{vol}_3$.

Tensor norms sum all ordered Cartesian indices. Thus
$X_{[ij]}X_{[ij]}$ includes both orders of an antisymmetric pair.
The projectors in eqs.~\eqref{eq:md-electric-projectors} and
\eqref{eq:c3-projectors} are orthogonal for this norm and satisfy
$P_\ell P_m=\delta_{\ell m}P_\ell$ and
$\sum_\ell P_\ell=1$. All Fourier transforms use
\begin{equation}
 F(t,\boldsymbol x)=\int\frac{\dd\omega\,\dd^d\boldsymbol k}{(2\pi)^{d+1}}
 e^{-\im\omega t+\im\boldsymbol k\cdot\boldsymbol x}
 F(\omega,\boldsymbol k) .
 \label{eq:a-fourier-convention}
\end{equation}
We write $q=(\omega,\boldsymbol q)$ and
$\int_q\coloneqq\int\dd\omega\,\dd^d\boldsymbol q/(2\pi)^{d+1}$.
Thus $\partial_t\mapsto-\im\omega$ and retarded kernels are
continued from the upper half frequency plane. In the $r/a$ basis
we use averages and differences, without a factor of $1/2$ in the
$a$ field, as in eq.~\eqref{eq:sk-ra-fields}.

\section{Duality in the Schwinger--Keldysh formalism}
\label{app:duality}

\readedit{The displacement and local rotation of the elastic solid arise
as Lagrange multipliers for the gauge-field Bianchi identities.
To see this, we write the SK actions of
sections~\ref{sec:monopole-dipole-action} and~\ref{sec:two-form-action}
as integrals over independent field strengths, using the path-integral
duality of section~4.5 of ref.~\cite{Yoshimura:2026photons}.
Integrating over the multipliers imposes the identities and recovers
the gauge theory. Integrating over the field strengths gives the
elastic SK action, including its reversible, dissipative, and noise
terms.}
We work locally in a smooth sector on a contractible patch.

\subsection{Duality in two spatial dimensions}
\label{app:two-dimensional-duality}

We extend the duality of refs.~\cite{Gromov:2019cosserat,Hirono:2022cosserat}
to the dissipative theory of section~\ref{sec:monopole-dipole-action}.
We write the gauge action as
$I_{\mathrm{gauge}}[f_r,f_a,\mathcal F_r,\mathcal F_a]$.
For $s=r,a$, we decompose $f_s$ and $\mathcal F_{s,i}$ as in
eq.~\eqref{eq:md-field-strength-decomposition}.
The gauge path integral can be written as
\begin{equation}
 \begin{aligned}
 Z&=\int_{\mathrm{g.f.}}\prod_{s=r,a}
 \mathcal D a_s\mathcal D\mathcal A_s\,
 e^{\im I_{\mathrm{gauge}}}
 \\
 &=\int\prod_{s=r,a}\Big[\mathcal D f_s\mathcal D\mathcal F_s\,
 \delta[\dd\mathcal F_{s,i}]
 \delta[\dd f_s-\mathcal F_{s,i}\wedge\dd x^i]\Big]\,
 e^{\im I_{\mathrm{gauge}}} .
 \end{aligned}
 \label{eq:b-md-constrained-path-integral}
\end{equation}
The equivalence follows because these constraints have the local
solutions $\mathcal F_{s,i}=\dd\mathcal A_{s,i}$ and
$f_s=\dd a_s+\mathcal A_{s,i}\wedge\dd x^i$.
On each contour branch we introduce a scalar multiplier $\vartheta$
for the mixed identity and two multipliers $u_i$ for the identities
$\dd\mathcal F_i=0$. We define their average and difference fields
as in eq.~\eqref{eq:sk-ra-fields}. The path integral becomes
\begin{equation}
 Z=\int\prod_{s=r,a}
 \mathcal D f_s\mathcal D\mathcal F_s
 \mathcal D u_s\mathcal D\vartheta_s\,
 \exp\!\left\{\im\big(I_{\mathrm{gauge}}
                         +I_{\mathrm{pair}}\big)\right\},
 \label{eq:b-md-first-order-path-integral}
\end{equation}
where the normalization of the multipliers is chosen as
\begin{equation}
 I_{\mathrm{pair}}=\int_X\Big[
 \vartheta_a(\dd f_r-\mathcal F_{r,i}\wedge\dd x^i)
 -\epsilon_{ij}u_{a,j}\dd\mathcal F_{r,i}
 +(r\leftrightarrow a)\Big].
 \label{eq:b-md-bianchi-multipliers}
\end{equation}
Here and below $(r\leftrightarrow a)$ exchanges every branch label
in the preceding terms. Integrating over $u_a,\vartheta_a$ imposes
the $r$-field Bianchi identities, and integrating over
$u_r,\vartheta_r$ imposes the $a$-field identities. This recovers
 eq.~\eqref{eq:b-md-constrained-path-integral}.

To obtain the elastic description, integrate by parts in
 eq.~\eqref{eq:b-md-bianchi-multipliers}. With $\epsilon_{12}=1$, it becomes
\begin{equation}
 \begin{aligned}
 I_{\mathrm{pair}}=\int\dd^3x\Big[&
 \epsilon_{ij}\mathcal B_{r,i}\dot u_{a,j}
 -b_r\dot\vartheta_a-\epsilon_{ij}e_{r,i}\partial_j\vartheta_a
 \\
 &-(\mathcal E_{r,ij}-\delta_{ij}\mathcal E_{r,kk})\partial_i u_{a,j}
 +\epsilon_{ij}\mathcal E_{r,ij}\vartheta_a
 +(r\leftrightarrow a)\Big].
 \end{aligned}
 \label{eq:b-md-multiplier-components}
\end{equation}

\paragraph{Integrating the field strengths.}
\label{app:sk-duality}

Integrating the independent field strengths in
 eq.~\eqref{eq:b-md-first-order-path-integral} defines the elastic
SK action, including interactions:
\begin{equation}
 e^{\im I_{\mathrm{el}}[u_r,u_a,\vartheta_r,\vartheta_a]}
 =\int\mathcal D\mathbf F_r\mathcal D\mathbf F_a\,
 e^{\im(I_{\mathrm{gauge}}+I_{\mathrm{pair}})},
 \label{eq:b-elastic-influence-functional}
\end{equation}
where $\mathbf F_s$ contains the independent electric and magnetic
components. We normalize the integral so that the elastic action
satisfies the SK condition $I_{\mathrm{el}}[u_r,0,\vartheta_r,0]=0$.
For the quadratic action, this integral can be evaluated exactly.
To write the Gaussian integral in matrix form, arrange the fields
as the column vectors
\begin{equation}
 \begin{aligned}
 \mathbf F_s&\coloneqq
 (e_{s,1},e_{s,2},b_s,\mathcal E_{s,11},\mathcal E_{s,12},
 \mathcal E_{s,21},\mathcal E_{s,22},\mathcal B_{s,1},\mathcal B_{s,2})^T,
 \\
 \phi_s&\coloneqq(u_{s,1},u_{s,2},\vartheta_s)^T,
 \qquad s=r,a .
 \end{aligned}
 \label{eq:b-md-field-vectors}
\end{equation}
The $9\times3$ differential operator $\mathsf L=\mathsf L_2$ is
defined by the coefficient of each field in
 eq.~\eqref{eq:b-md-multiplier-components}:
\begin{equation}
 \begin{aligned}
 (\mathsf L\phi_s)_{e,i}&=-\epsilon_{ij}\partial_j\vartheta_s,&
 (\mathsf L\phi_s)_b&=-\dot\vartheta_s,
 \\
 (\mathsf L\phi_s)_{\mathcal E,ij}
 &=-\partial_i u_{s,j}+\delta_{ij}\partial_k u_{s,k}
   +\epsilon_{ij}\vartheta_s,&
 (\mathsf L\phi_s)_{\mathcal B,i}&=\epsilon_{ij}\dot u_{s,j} .
 \end{aligned}
 \label{eq:b-md-explicit-pairing}
\end{equation}
\rev{Equation~\eqref{eq:b-md-multiplier-components} therefore has the
matrix form}
$I_{\mathrm{pair}}=\int\dd^3x\,[\mathbf F_r^T\mathsf L\phi_a
+\mathbf F_a^T\mathsf L\phi_r]$.

In Fourier space, $\partial_t\mapsto-\im\omega$ and
$\partial_i\mapsto\im q_i$. We use $\dagger$ for transposition and
complex conjugation at real frequency; right arguments are
$q=(\omega,\boldsymbol q)$ and left arguments are $-q$.
The matrix $\mathsf J^R$ is the $9\times9$ coefficient of the
$\mathbf F_a^\dagger\mathbf F_r$ terms in the gauge action
 eq.~\eqref{eq:md-real-space-sk-action}, including all four
reversible corrections and all six dissipative coefficients.
Similarly, $N_F$ is the coefficient in
$\im\mathbf F_a^\dagger N_F\mathbf F_a/2$ of that same action.
Writing $\mathsf J^R=\mathsf J^R_{\mathrm{diag}}
+\Delta\mathsf J_{\mathrm{rev}}$, its diagonal part is
\begin{equation}
 \begin{aligned}
 \mathbf F_a^T\mathsf J^R_{\mathrm{diag}}\mathbf F_r={}&
 \frac{1+\im\omega\tau_e}{A}e_{a,i}e_{r,i}
 -\frac{1-\im\omega\tau_b}{\mathcal I}b_ab_r
 -\frac{1-\im\omega\tau_{\mathcal B}}\rho\mathcal B_{a,i}\mathcal B_{r,i}
 \\
 &+\frac{(1+\im\omega\tau_{\mathcal E,0})}{2K}
 (P_0\mathcal E_a)_{ij}(P_0\mathcal E_r)_{ij}
 +\frac{2(1+\im\omega\tau_{\mathcal E,1})}{\kappa}
 (P_1\mathcal E_a)_{ij}(P_1\mathcal E_r)_{ij}
 \\
 &+\frac{(1+\im\omega\tau_{\mathcal E,2})}{2\mu}
 (P_2\mathcal E_a)_{ij}(P_2\mathcal E_r)_{ij} .
 \end{aligned}
 \label{eq:md-diagonal-curvature-kernel}
\end{equation}
The reversible off-diagonal blocks are
\begin{equation}
 \begin{aligned}
 (\Delta\mathsf J)_{e_i,\mathcal E_{ab}}
 &=\im[\lambda_1q_i\delta_{ab}
       +\lambda_2\delta_{ai}q_b+\lambda_3q_a\delta_{bi}],
 \\
 (\Delta\mathsf J)_{b,\mathcal B_i}&=\im\lambda_4q_i .
 \end{aligned}
 \label{eq:c-md-reversible-blocks}
\end{equation}
The transposed blocks are their Hermitian conjugates; all other
off-diagonal blocks vanish. The noise is
\begin{equation}
 N_F=\frac{2T}{\omega}
 \frac{\mathsf J^R-(\mathsf J^R)^\dagger}{2\im}\geq0 .
 \label{eq:md-curvature-noise}
\end{equation}
Before integrating out the field strengths, we treat $\mathbf F_s$
and the elastic multipliers $\phi_s$ as independent variables.
Adding the two couplings in eq.~\eqref{eq:b-md-multiplier-components}
to the quadratic gauge action gives
\begin{equation}
 \begin{aligned}
 I_{\mathrm{first}}^{(2)}=\int_q\big[&
 \mathbf F_a^\dagger\mathsf J^R\mathbf F_r
 +\mathbf F_a^\dagger\mathsf L\phi_r
 +\phi_a^\dagger\mathsf L^\dagger\mathbf F_r
 +\frac{\im}{2}\mathbf F_a^\dagger N_F\mathbf F_a\big].
 \end{aligned}
 \label{eq:b-full-first-order-sk}
\end{equation}
Integrating over $\mathbf F_r$ first imposes
$(\mathsf J^R)^\dagger\mathbf F_a=-\mathsf L\phi_a$.
Substitution in the remaining terms, with the field-independent
Gaussian determinant absorbed in the normalization, gives
\begin{equation}
 \begin{aligned}
 I_{\mathrm{el}}^{(2)}&=\int_q\left[
 \phi_a^\dagger D^R_{\mathrm{el}}\phi_r
 +\frac{\im}{2}\phi_a^\dagger N_{\mathrm{el}}\phi_a\right],\\
 D^R_{\mathrm{el}}&=-\mathsf L^\dagger(\mathsf J^R)^{-1}\mathsf L,\\
 N_{\mathrm{el}}&=\mathsf L^\dagger(\mathsf J^R)^{-1}
 N_F[(\mathsf J^R)^\dagger]^{-1}\mathsf L .
 \end{aligned}
 \label{eq:b-exact-elastic-sk}
\end{equation}
These identities hold wherever the constitutive kernel is invertible.
Positivity of $N_F$
implies positivity of $N_{\mathrm{el}}$. The gauge fluctuation--dissipation
relation gives
$N_{\mathrm{el}}=(2T/\omega)
(D^R_{\mathrm{el}}-D^{R\dagger}_{\mathrm{el}})/(2\im)$.
This is an exact Gaussian correspondence for the specified quadratic
action.

To obtain the local dual Lagrangian, expand the inverse kernel
through the same derivative order as the gauge action, as in
ref.~\cite{Yoshimura:2026photons}. Write
$\mathsf J^R=\mathsf J_0+\Delta\mathsf J_{\mathrm{rev}}
+\Delta\mathsf J_{\mathrm{loss}}$, where $\mathsf J_0$ is the
leading conservative kernel. Then
\begin{equation}
 \begin{aligned}
 D^R_{\mathrm{el}}={}&-\mathsf L^\dagger\mathsf J_0^{-1}\mathsf L
 +\mathsf L^\dagger\mathsf J_0^{-1}
 (\Delta\mathsf J_{\mathrm{rev}}+\Delta\mathsf J_{\mathrm{loss}})
 \mathsf J_0^{-1}\mathsf L+\cdots,\\
 N_{\mathrm{el}}={}&\mathsf L^\dagger\mathsf J_0^{-1}
 N_F\mathsf J_0^{-1}\mathsf L+\cdots .
 \end{aligned}
 \label{eq:b-local-elastic-kernels}
\end{equation}
The omitted terms contain higher orders in the derivative expansion.
The reversible correction to the local dual action is
\begin{equation}
 \int\dd^Dx\,\mathcal L_{\mathrm{el,rev}}^{(2)}
 =\int_q\phi_a^\dagger\mathsf L^\dagger\mathsf J_0^{-1}
 \Delta\mathsf J_{\mathrm{rev}}\mathsf J_0^{-1}\mathsf L\phi_r .
 \label{eq:b-elastic-reversible-action}
\end{equation}
In two dimensions, $\mathsf L=\mathsf L_2$ and
$\Delta\mathsf J_{\mathrm{rev}}$ is given in
 eq.~\eqref{eq:c-md-reversible-blocks}. The same elastic correction
in eq.~\eqref{eq:b-elastic-reversible-action} follows by substituting the leading
stationary fluxes into every reversible term of the gauge action.

\begingroup\color{revision}
\paragraph{Coefficient matching.}
In eq.~\eqref{eq:b-md-multiplier-components}, the coefficients of
$-\partial_i u_{a,j}$ and $-\partial_i\vartheta_a$ give the stress
$\sigma_{ij}$ and couple stress $m_i$, respectively.
Stationarity with respect to the magnetic fields in the leading
quadratic action fixes the momentum densities. Suppressing the
$r$ label, we obtain
\begin{equation}
 e_i=\epsilon_{ij}m_j,\qquad b=-{\mathcal I}\dot\vartheta,\qquad
 \mathcal B_i=\rho\epsilon_{ij}\dot u_j,\qquad
 \mathcal E_{ij}=\sigma_{ij}-\delta_{ij}\sigma_{kk} .
 \label{eq:md-elastic-flux-map}
\end{equation}
The same leading relations hold for the $a$ fields.
With these identifications, the Bianchi identities
\eqref{eq:md-physical-bianchi} become
\begin{equation}
 \rho\ddot u_j=\partial_i\sigma_{ij},\qquad
 {\mathcal I}\ddot\vartheta=\epsilon_{ij}\sigma_{ij}+\partial_i m_i .
 \label{eq:md-elastic-conservation}
\end{equation}
The first equation expresses momentum conservation. In the second,
the couple stress transports local angular momentum, and the
antisymmetric stress transfers angular momentum between orbital
motion and local rotation.

The map
$\sigma_{ij}=\mathcal E_{ij}-\delta_{ij}\mathcal E_{kk}$ reverses
the trace while preserving the other two tensor sectors, so their
quadratic forms agree,\footnote{The two-coupling theory of
ref.~\cite{Hirono:2024symmetry} corresponds to
$A=\mathcal I=g_0^{-1}$, $\rho=g_1^{-1}$,
$K=\mu=(2g_1)^{-1}$, $\kappa=2g_1^{-1}$, and $m^2=g_0/g_1$.}
\begin{equation}
 \frac{(\sigma_{kk})^2}{8K}
 +\frac{\sigma_{[ij]}\sigma_{[ij]}}{\kappa}
 +\frac{(P_2\sigma)_{ij}(P_2\sigma)_{ij}}{4\mu}
 =\frac{(\mathcal E_{kk})^2}{8K}
 +\frac{\mathcal E_{[ij]}\mathcal E_{[ij]}}{\kappa}
 +\frac{(P_2\mathcal E)_{ij}(P_2\mathcal E)_{ij}}{4\mu} .
 \label{eq:a-two-dimensional-compliance}
\end{equation}
\endgroup

\paragraph{Dual SK Lagrangian.}
\label{app:md-elastic-sk}

We define the compression, traceless shear strain, and
rotation of the displacement field by
\begin{equation}
 s=\partial_i u_i,\qquad
 s_{ij}=\frac12(\partial_i u_j+\partial_j u_i)-\frac{\delta_{ij}}2s,\qquad
 w=\frac12\epsilon_{ij}\partial_i u_j .
 \label{eq:md-elastic-strains}
\end{equation}
Under a rigid rotation by $\alpha$,
$\delta u_i=-\alpha\epsilon_{ij}x_j$ and
$\delta\vartheta=\delta w=\alpha$. The relative rotation
$\vartheta-w$ is therefore invariant.
\rev{The stiffness $\kappa$ penalizes this relative rotation, while
$A$ penalizes spatial gradients of $\vartheta$. The homogeneous
rotational gap is $\sqrt{\kappa/\mathcal I}$.}

Applying eq.~\eqref{eq:md-elastic-strains} to $u_r$ and $u_a$
separately gives the strains in the local quadratic SK Lagrangian,
\begin{equation}
 \begin{aligned}
 \mathcal L_{\mathrm{el}}^{(2)}={}&
 \rho\dot u_{a,i}\dot u_{r,i}+{\mathcal I}\dot\vartheta_a\dot\vartheta_r
 -K s_a s_r-2\mu s_{a,ij}s_{r,ij}
 \\
 &-\kappa(\vartheta_a-w_a)(\vartheta_r-w_r)
 -A\partial_i\vartheta_a\partial_i\vartheta_r
 +\mathcal L_{\mathrm{el,rev}}^{(2)}
 \\
 &\color{SKdiss}-K\tau_{\mathcal E,0}s_a\dot s_r
 -2\mu\tau_{\mathcal E,2}s_{a,ij}\dot s_{r,ij}
 -\kappa\tau_{\mathcal E,1}(\vartheta_a-w_a)
                          (\dot\vartheta_r-\dot w_r)
 \\
 &\color{SKdiss}-A\tau_e\partial_i\vartheta_a\partial_i\dot\vartheta_r
 -\rho\tau_{\mathcal B}\dot u_{a,i}\ddot u_{r,i}
 -{\mathcal I}\tau_b\dot\vartheta_a\ddot\vartheta_r
 \\
 &\color{SKnoise}+\im T\Big[
 K\tau_{\mathcal E,0}s_a^2
 +2\mu\tau_{\mathcal E,2}s_{a,ij}s_{a,ij}
 +\kappa\tau_{\mathcal E,1}(\vartheta_a-w_a)^2
 \\
 &\color{SKnoise}\hspace{12mm}
 +A\tau_e\partial_i\vartheta_a\partial_i\vartheta_a
 +\rho\tau_{\mathcal B}\dot u_{a,i}\dot u_{a,i}
 +{\mathcal I}\tau_b\dot\vartheta_a^2\Big] .
 \end{aligned}
 \label{eq:b-md-elastic-sk-lagrangian}
\end{equation}
This is the dual of the quadratic gauge SK Lagrangian in
 eq.~\eqref{eq:md-real-space-sk-action}, through the retained order.
The higher time derivatives are treated within the derivative
expansion, without introducing additional high-frequency modes.

\subsection{Duality in three spatial dimensions}
\label{app:three-dimensional-duality}

We now extend the three-dimensional duality of
ref.~\cite{Hirono:2022cosserat} to the SK action of
section~\ref{sec:two-form-action}. We integrate over the three-form field
strengths $H_{s,i}$ and $G_{s,k}$ ($s=r,a$) subject to the Bianchi
identities in eq.~\eqref{eq:c3-bianchi}. Their component form follows
from eq.~\eqref{eq:c3-field-strength-decomposition} and is given
for $s=r$ in eq.~\eqref{eq:c3-momentum-torque-balance}. Thus
\begin{equation}
 \begin{aligned}
 Z&=\int_{\mathrm{g.f.}}\prod_{s=r,a}
 \mathcal D B_s\mathcal D C_s\,
 e^{\im I_{\mathrm{gauge}}}
 \\
 &=\int\prod_{s=r,a}\Big[\mathcal D H_s\mathcal D G_s\,
 \delta[\dd H_{s,i}]
 \delta[\dd G_{s,k}-\epsilon^{ijk}\dd x^j\wedge H_{s,i}]\Big]\,
 e^{\im I_{\mathrm{gauge}}} .
 \end{aligned}
 \label{eq:b-c3-constrained-path-integral}
\end{equation}
The first delta functional imposes $\dd H_{s,i}=0$. Locally it is solved by
$H_i=\dd B_i$. The second then states that
$G_k+\epsilon^{ijk}\dd x^j\wedge B_i$ is closed, so
\begin{equation}
 G_k=\dd C_k-\epsilon^{ijk}\dd x^j\wedge B_i .
 \label{eq:a-curvature-solution}
\end{equation}
The one-form parameters $\Lambda_i,\Sigma_k$ in
 eq.~\eqref{eq:c3-gauge-transformations} have a redundancy. For
zero-form parameters $\lambda_i,\sigma_k$, the replacements
\begin{equation}
 \Lambda_i\mapsto\Lambda_i+\dd\lambda_i,\qquad
 \Sigma_k\mapsto\Sigma_k+\dd\sigma_k
                  -\epsilon^{ijk}\dd x^j\lambda_i
 \label{eq:a-parameter-redundancy}
\end{equation}
leave the variations of $B_i,C_k$ unchanged. Gauge fixing therefore
removes only independent gauge directions.

We introduce a displacement $u_i$ and a local rotation $\vartheta_k$
on each branch as multipliers for the two sets of Bianchi identities.
We define their $r$ and $a$ fields as in eq.~\eqref{eq:sk-ra-fields}.
The path integral then takes the form
\begin{equation}
 Z=\int\prod_{s=r,a}
 \mathcal D H_s\mathcal D G_s\mathcal D u_s\mathcal D\vartheta_s\,
 \exp\!\left\{\im\big(I_{\mathrm{gauge}}
                          +I_{\mathrm{pair}}\big)\right\},
 \label{eq:b-c3-first-order-path-integral}
\end{equation}
with
\begin{equation}
 I_{\mathrm{pair}}=-\int_X\Big[
 u_{a,i}\dd H_{r,i}
 +\vartheta_{a,k}(\dd G_{r,k}
        -\epsilon^{ijk}\dd x^j\wedge H_{r,i})
 +(r\leftrightarrow a)\Big].
 \label{eq:b-c3-bianchi-multipliers}
\end{equation}
The integral over $u_s,\vartheta_s$ returns
 eq.~\eqref{eq:b-c3-constrained-path-integral}. Integrating by parts
instead gives
\begin{equation}
 \begin{aligned}
 I_{\mathrm{pair}}=\int_X\Big[&
 (\dd u_{a,i}+\epsilon^{ijk}\vartheta_{a,k}\dd x^j)\wedge H_{r,i}
 +\dd\vartheta_{a,k}\wedge G_{r,k}
 +(r\leftrightarrow a)\Big]
 \\
 =\int\dd^4x\Big[&
 b_{r,i}\dot u_{a,i}+\mathcal B_{r,k}\dot\vartheta_{a,k}
 -e_{r,ji}(\partial_j u_{a,i}-\epsilon_{jik}\vartheta_{a,k})
 \\
 &-\mathcal E_{r,jk}\partial_j\vartheta_{a,k}
 +(r\leftrightarrow a)\Big].
 \end{aligned}
 \label{eq:a-first-order-three-dimensional}
\end{equation}
The Cosserat distortion
$\partial_j u_{s,i}-\epsilon_{jik}\vartheta_{s,k}$ and the rotation
gradient therefore follow from the mixed Bianchi identities.
The coefficients of the distortion and rotation gradient identify
the stress $\sigma_{ji}$ and couple stress $m_{jk}$. As in two
dimensions, the stationary magnetic fields give the momentum
densities. At leading order the following relations hold separately
for the $r$ and $a$ fields:
\begin{equation}
 b_i=\rho\dot u_i,\qquad \mathcal B_k={\mathcal I}\dot\vartheta_k,\qquad
 e_{ji}=\sigma_{ji},\qquad \mathcal E_{jk}=m_{jk} .
 \label{eq:c3-current-components}
\end{equation}
Thus $b_i$ carries linear momentum and $\mathcal B_k$ carries the
angular momentum of local rotation, reversing the roles of the
magnetic fields in eq.~\eqref{eq:md-elastic-flux-map}.
The Bianchi identities \eqref{eq:c3-momentum-torque-balance} express
momentum conservation and the exchange of angular momentum between
orbital motion and local rotation.

For the Gaussian integration, use the column vectors
\begin{equation}
 \begin{aligned}
 \mathbf F_s&\coloneqq
 (b_{s,1},b_{s,2},b_{s,3},\mathcal B_{s,1},\mathcal B_{s,2},
 \mathcal B_{s,3},e_{s,11},\ldots,e_{s,33},
 \mathcal E_{s,11},\ldots,\mathcal E_{s,33})^T,
 \\
 \phi_s&\coloneqq
 (u_{s,1},u_{s,2},u_{s,3},\vartheta_{s,1},\vartheta_{s,2},
 \vartheta_{s,3})^T,\qquad s=r,a .
 \end{aligned}
 \label{eq:b-c3-field-vectors}
\end{equation}
In each tensor block, the components are ordered as
$(11,12,13,21,22,23,31,32,33)$. The $24\times6$ differential
operator $\mathsf L_3$ is defined by
\begin{equation}
 \begin{aligned}
 (\mathsf L_3\phi_s)_{b,i}&=\dot u_{s,i},&
 (\mathsf L_3\phi_s)_{\mathcal B,k}&=\dot\vartheta_{s,k},
 \\
 (\mathsf L_3\phi_s)_{e,ij}
 &=-\partial_i u_{s,j}+\epsilon_{ijk}\vartheta_{s,k},&
 (\mathsf L_3\phi_s)_{\mathcal E,ij}&=-\partial_i\vartheta_{s,j} .
 \end{aligned}
 \label{eq:b-c3-explicit-pairing}
\end{equation}
\rev{Equation~\eqref{eq:a-first-order-three-dimensional} has the
matrix form}
$I_{\mathrm{pair}}=\int\dd^4x\,[\mathbf F_r^T\mathsf L_3\phi_a
+\mathbf F_a^T\mathsf L_3\phi_r]$.

Here $\mathsf J^R$ is the $24\times24$ coefficient of the
$\mathbf F_a^\dagger\mathbf F_r$ terms in the gauge action
 eq.~\eqref{eq:c3-real-space-sk-action}, including all seven
reversible corrections and all eight dissipative coefficients;
$N_F$ is its noise kernel, defined by the term
$\im\mathbf F_a^\dagger N_F\mathbf F_a/2$.
The quadratic action therefore has the form
 eq.~\eqref{eq:b-full-first-order-sk} with $\mathsf L=\mathsf L_3$.
Integrating $\mathbf F_r$ imposes
$(\mathsf J^R)^\dagger\mathbf F_a=-\mathsf L_3\phi_a$;
substitution gives eq.~\eqref{eq:b-exact-elastic-sk} with
$\mathsf L=\mathsf L_3$. Expanding the inverse kernels as in
 eq.~\eqref{eq:b-local-elastic-kernels} gives the local SK
Lagrangian below. Its reversible part is
 eq.~\eqref{eq:b-elastic-reversible-action} with $\mathsf L_3$
and the seven reversible couplings of
 eq.~\eqref{eq:c3-real-space-sk-action}.

\paragraph{Coefficient matching.}
The distortion $\partial_i u_j-\epsilon_{ijk}\vartheta_k$ and
the rotation gradient $(\partial\vartheta)_{ik}=\partial_i\vartheta_k$
are invariant under linearized rigid translations and rotations.
We define the compression, traceless shear, and relative rotation by
\begin{equation}
 s=\partial_i u_i,\qquad
 s_{ij}=\frac12(\partial_i u_j+\partial_j u_i)-\frac{\delta_{ij}}3s,\qquad
 \varpi_k=\vartheta_k-\frac12\epsilon_{kij}\partial_i u_j .
 \label{eq:c3-strains}
\end{equation}
The three projections of the distortion are
\begin{equation}
 [P_0(\partial u-\epsilon\vartheta)]_{ij}=\frac{\delta_{ij}}3s,
 \quad
 [P_1(\partial u-\epsilon\vartheta)]_{ij}=-\epsilon_{ijk}\varpi_k,
 \quad
 [P_2(\partial u-\epsilon\vartheta)]_{ij}=s_{ij} .
 \label{eq:c3-distortion-projections}
\end{equation}
Their squared norms are $s^2/3$, $2\varpi_k\varpi_k$, and
$s_{ij}s_{ij}$, respectively. Matching the corresponding elastic
energy densities to $K s^2/2$, $\kappa\varpi_k\varpi_k/2$, and
$\mu s_{ij}s_{ij}$ gives eq.~\eqref{eq:c3-stiffness-identification}.
The coefficients $c_{\mathcal E,\ell}$ relate each projection of the
rotation gradient to the corresponding couple stress.

The relative-rotation gap is therefore
$\rev{M}=\sqrt{\kappa/\mathcal I}$, in agreement with
 eq.~\eqref{eq:c3-counting}. In elastic variables, that counting
assigns weight zero to $\sqrt\rho\,u_r$ and
$\sqrt{\mathcal I}\,\vartheta_r$, and weight one to their $a$
partners. The normalized relative rotation is
\[
 \sqrt\kappa\,\varpi_k
 =\rev{M}\sqrt{\mathcal I}\,\vartheta_k
 -\frac12\sqrt{\kappa/\rho}\,
 \epsilon_{kij}\partial_i(\sqrt\rho\,u_j).
\]
Both terms have weight one for $r$ fields, just as the normalized
electric and magnetic fields in eq.~\eqref{eq:c3-counting}.

\paragraph{Dual SK Lagrangian.}
\label{app:c3-elastic-sk}

\label{app:c3-elastic-loss}

Combining the leading response, all reversible corrections, and all
eight dissipative channels gives
\begin{equation}
 \begin{aligned}
 \mathcal L_{\mathrm{el}}^{(2)}={}&
 \rho\dot u_{a,i}\dot u_{r,i}
 +{\mathcal I}\dot\vartheta_{a,k}\dot\vartheta_{r,k}
 -K s_a s_r-2\mu s_{a,ij}s_{r,ij}
 -\kappa\varpi_{a,k}\varpi_{r,k}
 \\
 &-\sum_{\ell=0}^2 c_{\mathcal E,\ell}
 (P_\ell\partial\vartheta_a)_{ik}
 (P_\ell\partial\vartheta_r)_{ik}
 +\mathcal L_{\mathrm{el,rev}}^{(2)}
 +\mathcal L^{\mathrm{loss}}
 \\
 &\color{SKdiss}-\rho\tau_b\dot u_{a,i}\ddot u_{r,i}
 -{\mathcal I}\tau_{\mathcal B}\dot\vartheta_{a,k}\ddot\vartheta_{r,k}
 \color{SKnoise}+\im T\Big[
 \rho\tau_b\dot u_{a,i}\dot u_{a,i}
 +{\mathcal I}\tau_{\mathcal B}\dot\vartheta_{a,k}\dot\vartheta_{a,k}\Big] .
 \end{aligned}
 \label{eq:b-c3-elastic-sk-lagrangian}
\end{equation}
Here $\mathcal L_{\mathrm{el,rev}}^{(2)}$ is given by
 eq.~\eqref{eq:b-elastic-reversible-action}, and
$\mathcal L^{\mathrm{loss}}$ contains the six electric
loss channels and their noise partners:

\begin{equation}
 \begin{aligned}
 \mathcal L^{\mathrm{loss}}={}&
 -K\tau_{e,0} s_a\partial_t s_r
 -2\mu\tau_{e,2} s_{a,ij}\partial_t s_{r,ij}
 -\kappa\tau_{e,1}\varpi_{a,k}\partial_t\varpi_{r,k}
 \\
 &-\sum_{\ell=0}^2c_{\mathcal E,\ell}\tau_{\mathcal E,\ell}
 (P_\ell\partial\vartheta_a)_{ik}
 (P_\ell\partial\partial_t\vartheta_r)_{ik}
 \\
 &+\im T\bigg[K\tau_{e,0} s_a^2+2\mu\tau_{e,2} s_{a,ij}s_{a,ij}
 +\kappa\tau_{e,1}\varpi_{a,k}\varpi_{a,k}
 \\
 &\hspace{35mm}+\sum_{\ell=0}^2c_{\mathcal E,\ell}\tau_{\mathcal E,\ell}
 (P_\ell\partial\vartheta_a)_{ik}
 (P_\ell\partial\vartheta_a)_{ik}\bigg].
 \end{aligned}
 \label{eq:c3-mechanical-loss-noise}
\end{equation}
Since $u_i$ and $\vartheta_k$ are time-reversal even, each pair is
invariant under classical dynamical KMS. For nonnegative dissipative coefficients, the noise terms associated
with these six electric channels form a nonnegative quadratic form.

\begingroup\color{revision}
\paragraph{Constitutive response and equations of motion.}

\rev{Varying the dual SK action above gives the following
constitutive relations and balance equations.}

\rev{The diagonal electric part of the constitutive response, through
first order in the transport times, is}
\begin{equation}
 \begin{aligned}
 (P_\ell e)_{ij}
 &=(c_{e,\ell}(1+\tau_{e,\ell}\partial_t))
 [P_\ell(\partial u-\epsilon\vartheta)]_{ij},
 \\
 (P_\ell\mathcal E)_{ij}
 &=(c_{\mathcal E,\ell}(1+\tau_{\mathcal E,\ell}\partial_t))
 (P_\ell\partial\vartheta)_{ij},
 \qquad\text{no sum over }\ell .
 \end{aligned}
 \label{eq:c3-sector-constitutive-relations}
\end{equation}
\rev{The viscous coefficient in each sector is therefore the product of
its elastic modulus and transport time. The seven reversible
couplings mix the flux sectors; the full dual response is obtained
from eq.~\eqref{eq:b-exact-elastic-sk}, using the gauge kernel of
 eq.~\eqref{eq:c3-real-space-sk-action}.}

In elastic variables, the diagonal constitutive response gives

\begin{equation}
 \begin{aligned}
 \rho(\ddot u_i-\tau_b\partial_t^3u_i)&=\partial_j\sigma_{ji},\\
 {\mathcal I}(\ddot\vartheta_k-\tau_{\mathcal B}\partial_t^3\vartheta_k)
 &=\partial_jm_{jk}-\kappa(\varpi_k+\tau_{e,1}\dot\varpi_k),
 \\
 \sigma_{ji}&=(Ks+K\tau_{e,0}\dot s)\delta_{ji}
 +2\mu s_{ji}+2\mu\tau_{e,2}\dot s_{ji}
 \\
 &\quad-\frac{\kappa}{2}\epsilon_{kji}(\varpi_k+\tau_{e,1}\dot\varpi_k),
 \\
 m_{ik}&=\sum_{\ell=0}^2
 c_{\mathcal E,\ell}[P_\ell\partial(\vartheta+\tau_{\mathcal E,\ell}\dot\vartheta)]_{ik} .
 \end{aligned}
 \label{eq:c3-deterministic-eom}
\end{equation}
These equations follow by expanding the elastic response to first
order in the transport times. The torque in the local rotation
equation is balanced by the opposite torque in orbital angular
momentum, so total angular momentum is conserved. The magnetic
channels produce dissipative corrections to the inertial terms.
Their noise partners are the magnetic terms in
 eq.~\eqref{eq:b-c3-elastic-sk-lagrangian}. We treat the higher time
derivatives perturbatively and follow the poles continuously from
the conservative modes. The full linear response, including the
reversible couplings, is given in
appendix~\ref{app:cosserat-pole-reduction}.

\endgroup

\section{Invariant operators and dynamical KMS transformations}
\label{app:operators}

\subsection{Classical thermal transformations}
\label{app:kms-component-rules}

We use time reversal as the antiunitary symmetry in the dynamical
KMS transformation. For any real linear field-strength or strain
component $F$ of time-reversal parity $\eta_F=\pm1$, the classical
transformation of section~\ref{sec:effective-action} reads
\begin{equation}
 \widetilde F_r(t,\boldsymbol x)=\eta_F F_r(-t,\boldsymbol x),\qquad
 \widetilde F_a(t,\boldsymbol x)
 =\eta_F[F_a+\im\beta\partial_tF_r](-t,\boldsymbol x).
 \label{eq:b-component-kms}
\end{equation}
The derivative is evaluated before reflection. Component parities
include the transformation of the differential-form basis. For both
the one-form and two-form potentials, components with one temporal index are
time-reversal even, while purely spatial components are odd.
These assignments give even electric fields and odd magnetic fields
with the definitions in eqs.~\eqref{eq:md-electromagnetic-fields}
and~\eqref{eq:c3-gauge-em-fields}.

\readedit{To see how a transport coefficient fixes the corresponding noise,
consider a single component $F$ with diagonal loss coefficient
$\gamma$. Its contribution to the SK Lagrangian is}
\begin{equation}
 \mathcal L_F=-\gamma F_a\partial_tF_r+\im T\gamma F_a^2,
 \qquad \gamma\geq0 .
 \label{eq:b-diagonal-kms-pair}
\end{equation}
For the $P_\ell e$ sector of
eq.~\eqref{eq:c3-real-space-sk-action}, $\gamma=\tau_{e,\ell}/c_{e,\ell}$.
Applying eq.~\eqref{eq:b-component-kms} to $\mathcal L_F$ and changing
the integration variable $t\mapsto-t$ gives
\begin{equation}
 \begin{aligned}
 \widetilde{\mathcal L}_F
 ={}&\gamma(F_a+\im\beta\dot F_r)\dot F_r
       +\im T\gamma(F_a+\im\beta\dot F_r)^2
 \\
 ={}&-\gamma F_a\dot F_r+\im T\gamma F_a^2,
 \end{aligned}
 \label{eq:b-explicit-kms-cancellation}
\end{equation}
since $T\beta=1$. This holds for either sign of $\eta_F$.
The imaginary quadratic form is nonnegative, and the coefficient
of the noise is fixed by that of the loss. A conservative bilinear
$cF_aF_r$ instead changes by
$\im\beta\partial_t(cF_r^2)/2$, which is a boundary term for constant
$c$. The same statements apply to sums over tensor components with
the Cartesian norm specified in appendix~\ref{app:form-conventions}.

For several components the loss matrix is restricted by Onsager
reciprocity. Its symmetric part obeys
\begin{equation}
 \gamma_{AB}=\gamma_{BA},\qquad
 \gamma_{AB}=\eta_A\eta_B\gamma_{BA} .
 \label{eq:b-onsager-selection}
\end{equation}
Consequently a symmetric loss or local noise cross coefficient
between opposite time-reversal parities vanishes. Antisymmetric
response coefficients can describe reversible terms and are not
included in this symmetric loss matrix
\cite{Glorioso:2017fpd,Jensen:2018,Yoshimura:2026photons}.

\subsection{Quadratic gauge-invariant operators in \texorpdfstring{$2+1$}{2+1} dimensions}
\label{app:md-operator-basis}

We classify the quadratic action for the electric and magnetic fields of
section~\ref{sec:monopole-dipole-power-counting}, with derivative
weights as in eq.~\eqref{eq:md-power-counting}. The relevant
representations under planar rotations and reflections are
\begin{center}
\begin{tabular}{lll}
 Field sector & Spatial transformation & Time reversal\\\hline
 $e_i$ & vector & $+$\\
 $b$ & pseudoscalar & $-$\\
 $P_0\mathcal E$ & scalar & $+$\\
 $P_1\mathcal E$ & pseudoscalar & $+$\\
 $P_2\mathcal E$ & symmetric traceless tensor & $+$\\
 $\mathcal B_i$ & axial vector & $-$
\end{tabular}
\end{center}
The diagonal squared norms are
\begin{equation}
 e_i e_i,\quad b^2,\quad
 \frac{(\mathcal E_{ii})^2}{2},\quad
 \frac{(\epsilon_{ij}\mathcal E_{ij})^2}{2},\quad
 (P_2\mathcal E)_{ij}(P_2\mathcal E)_{ij},\quad
 \mathcal B_i\mathcal B_i .
 \label{eq:b-six-curvature-norms}
\end{equation}
The factors of $1/2$ follow from
$\delta_{ij}\delta_{ij}=\epsilon_{ij}\epsilon_{ij}=2$.
Reflection symmetry forbids a scalar--pseudoscalar contraction.
The additional parity-even bilinears
$e_i\epsilon_{ij}\mathcal B_j$ and
$b\epsilon_{ij}\mathcal E_{ij}$ connect opposite time-reversal
parities. Equation~\eqref{eq:b-onsager-selection} therefore excludes
their symmetric loss partners. Within local bilinears in these fields,
these rules give precisely the six dissipative operators in
 eq.~\eqref{eq:md-real-space-sk-action}.

Each norm in eq.~\eqref{eq:b-six-curvature-norms} supplies one copy
of eq.~\eqref{eq:b-diagonal-kms-pair}, with the tensor norm used for
$P_2\mathcal E$. This produces eq.~\eqref{eq:md-real-space-sk-action}. The
positivity conditions are the six independent inequalities
$\tau_e,\tau_b,\tau_{\mathcal E,\ell},
\tau_{\mathcal B}\geq0$.

At weight four there are also reversible quadratic corrections.
For fields normalized as in
 eq.~\eqref{eq:md-normalized-curvatures}, a spanning set with one
additional derivative is
\begin{equation}
 \widehat e_i\partial_i\widehat{\mathcal E}_{jj},\qquad
 \widehat e_i\partial_j\widehat{\mathcal E}_{ij},\qquad
 \widehat e_i\partial_j\widehat{\mathcal E}_{ji},\qquad
 \widehat b\,\partial_i\widehat{\mathcal B}_i .
 \label{eq:b-reversible-basis}
\end{equation}
A time derivative on two fields of the same time-reversal parity
is odd, apart from boundary terms. The parity- and time-reversal-even
cross terms with a time derivative reduce to
 eq.~\eqref{eq:b-reversible-basis} and the leading bilinears.
For example, the normalized Bianchi identities imply
\begin{equation}
 \begin{aligned}
 \widehat e_i\epsilon_{ij}\partial_t\widehat{\mathcal B}_j
 & =\widehat e_i\partial_i\widehat{\mathcal E}_{jj}
       -\widehat e_i\partial_j\widehat{\mathcal E}_{ji},
 \\
 \widehat b\,\partial_t(\epsilon_{ij}\widehat{\mathcal E}_{ij})
 &\simeq-\widehat e_i\partial_j\widehat{\mathcal E}_{ij}
       +\widehat e_i\partial_j\widehat{\mathcal E}_{ji}
       +m(\epsilon_{ij}\widehat{\mathcal E}_{ij})^2 .
 \end{aligned}
 \label{eq:b-bianchi-operator-reductions}
\end{equation}
Here $\simeq$ denotes equality after integration by parts; no
leading equations of motion were used. Their real SK extensions
are contour differences of the corresponding single-copy actions.
The last term in eq.~\eqref{eq:b-bianchi-operator-reductions} has
the same field structure as the leading antisymmetric electric
term and can be included in its coefficient. Cubic interactions at this weight are listed in
 eq.~\eqref{eq:md-cubic-sk-action}. Their KMS transformation is
discussed below. \textcolor[HTML]{7030A0}{In appendix~\ref{app:complete-curvature-action},
we impose gauge invariance directly on the quadratic action written
in terms of the gauge potentials. This also accounts for terms whose
gauge variation is a total derivative. We find no additional quadratic
operators at this order.}

\subsection{Internal viscous operators in \texorpdfstring{$3+1$}{3+1} dimensions}
\label{app:cosserat-viscous-basis}

\rev{For the diagonal electric constitutive response in
 eq.~\eqref{eq:c3-sector-constitutive-relations},}
the distortion $\partial_i u_j-\epsilon_{ijk}\vartheta_k$ and the
rotation gradient $\partial_i\vartheta_k$ each decompose into
one-, three-, and five-dimensional tensor sectors. Both are even
under time reversal. Their reflection parities differ, since
$u_i$ is polar and $\vartheta_k$ is axial, so reflection invariance
forbids a cross viscosity between the two tensors. Each tensor
therefore has three diagonal viscosity coefficients. Their positive
quadratic form is the Rayleigh density
\begin{equation}
 \mathcal R=\frac{K\tau_{e,0}}2\dot s^2+\mu\tau_{e,2}\dot s_{ij}\dot s_{ij}
 +\frac{\kappa\tau_{e,1}}2\dot\varpi_k\dot\varpi_k
 +\frac12\sum_{\ell=0}^2c_{\mathcal E,\ell}\tau_{\mathcal E,\ell}
 (P_\ell\partial\dot\vartheta)_{ik}
 (P_\ell\partial\dot\vartheta)_{ik} .
 \label{eq:c3-rayleigh-density}
\end{equation}
Here we used the moduli in eq.~\eqref{eq:c3-stiffness-identification}.
Differentiating $\mathcal R$ with respect to the rates of distortion
and rotation gradient gives the viscous contributions to the stress
and couple stress in eqs.~\eqref{eq:c3-sector-constitutive-relations}
and~\eqref{eq:c3-deterministic-eom}.
The relation between these
six local coefficients and the five combinations in the bulk
spectrum follows from a boundary identity. For a smooth vector
field $\vartheta_k$,
\begin{equation}
 \begin{aligned}
 &2(P_0\partial\vartheta)_{ik}(P_0\partial\vartheta)_{ik}
 +(P_1\partial\vartheta)_{ik}(P_1\partial\vartheta)_{ik}
 -(P_2\partial\vartheta)_{ik}(P_2\partial\vartheta)_{ik}
 \\
 &\qquad=(\partial_i\vartheta_i)^2
          -\partial_i\vartheta_j\partial_j\vartheta_i
 =\partial_i\left(\vartheta_i\partial_j\vartheta_j
                 -\vartheta_j\partial_j\vartheta_i\right).
 \end{aligned}
 \label{eq:b-gradient-boundary-identity}
\end{equation}
A shift of $c_{\mathcal E,\ell}$ proportional to $(2,1,-1)$ thus
changes the leading elastic action only by a boundary term.
Replacing $\vartheta$ by $\dot\vartheta$ gives the same result for
the Rayleigh functional under a shift of
$c_{\mathcal E,\ell}\tau_{\mathcal E,\ell}$ in the same direction.
The polarized identity
also applies to the $ar$ bilinears. It yields the longitudinal and
transverse combinations in
 eq.~\eqref{eq:c3-long-transverse-moduli}; boundaries and singular
defect configurations can retain dependence on the third local
combination.

\subsection{Allowed terms at the retained order}
\label{app:complete-curvature-action}

\rev{We classify the action by derivative weight and field order, using
the normalized electric and magnetic fields of
 eqs.~\eqref{eq:md-power-counting} and~\eqref{eq:c3-counting}.
Their $r$ components have weight one and their $a$ components weight
two. At weight four, new interactions include a bilinear
$F_a\partial F_r$ and a cubic term $F_aF_rF_r$, where $F$ denotes
one of these normalized components.} Terms with the same field and derivative
structure as a leading operator are included in its coefficient.
We impose rotations, reflection, and time reversal, and identify
operators related by integration by parts and the Bianchi identities.
We retain operators related by the leading equations of motion so
that the action also describes off-shell response.

The numbers of quadratic coefficients are summarized below:
\begin{center}
\begin{tabular}{lcc}
 & $2+1$ dimensions & $3+1$ dimensions\\\hline
Leading conservative coefficients & $6$ & $8$\\
Symmetric loss/noise coefficients & $6$ & $8$\\
One-derivative reversible spanning set & $4$ & $7$
\end{tabular}
\end{center}
Terms linear in the fields specify background stresses. The expansion
is about a stationary reference state; their background dependence
is included in the matched fluctuation coefficients.
In two dimensions the four reversible operators are those in
 eq.~\eqref{eq:b-reversible-basis}. In three dimensions the tensor products with one
spatial derivative couple the spin sectors $(\ell,\ell')$ satisfying
$|\ell-\ell'|\leq1\leq\ell+\ell'$:
\begin{equation}
 (\ell,\ell')=(0,1),(1,0),(1,1),(1,2),(2,1),(2,2) .
 \label{eq:audit-electric-pairs}
\end{equation}
Each pair has multiplicity one. Opposite reflection parity of $e$
and $\mathcal E$ permits these six contractions with the spatial
Levi--Civita tensor. The magnetic vectors admit one further
operator $b\cdot(\boldsymbol\nabla\times\mathcal B)$. Same-sector
one-spatial-derivative scalars are reflection odd. Opposite-time-
parity electric--magnetic terms with a spatial derivative are time
reversal odd. The two allowed electric--magnetic time-derivative
contractions reduce, by the Bianchi identities, to the spatial
operators above and bilinears already present in the leading action. This gives the quadratic basis at this weight, modulo integration
by parts and Bianchi identities.

The relative coefficients of the cubic interactions in
eqs.~\eqref{eq:md-cubic-sk-action} and~\eqref{eq:c3-cubic-sk-action}
make their KMS variation a total time derivative. For example, for the $g^{\mathcal Eee}$ term in
 eq.~\eqref{eq:md-cubic-sk-action}, the change after reflecting the
time integration variable is
\begin{equation}
 \color{revision}
 \frac{\im\beta}{2}g^{\mathcal Eee}_{ij,kl}
 \big[\dot{\mathcal E}_{r,ij}e_{r,k}e_{r,l}
       +2\mathcal E_{r,ij}\dot e_{r,k}e_{r,l}\big]
 =\frac{\im\beta}{2}\partial_t
 \big[g^{\mathcal Eee}_{ij,kl}\mathcal E_{r,ij}e_{r,k}e_{r,l}\big].
 \label{eq:audit-cubic-kms}
\end{equation}
The other cubic terms obey the same identity, using the symmetries
of their $g$ tensors and their even total time-reversal parity.
The associated $a^3$ term has weight six. Field-dependent noise
$F_rF_aF_a$ and cubic dissipative terms have weight five and enter
at the next order.

All cubic interactions have zero Hessian at the
homogeneous equilibrium with vanishing electric and magnetic fields, so they do not change the
classical linear dispersion calculated here. A straight dislocation
produces electric and magnetic fields of order $b$. Inserting this
background into a cubic vertex first changes the line influence
action at $O(b^3)$; the calculation in
section~\ref{sec:dislocation-dynamics} retains $O(b^2)$.

A term whose gauge variation is a total derivative could escape a
classification based on field strengths alone. We therefore count
independent quadratic actions directly in the gauge potentials and
compare the result with the number constructed from field strengths.

For the reversible part, let $D(q)$ be the Hermitian kernel in the
gauge potentials. We group its entries by their total polynomial
degree in $\omega$, $\boldsymbol k$ and $m$ as counted in
eqs.~\eqref{eq:md-power-counting} and~\eqref{eq:c3-counting}.
At each degree we write the most general quadratic action consistent
with $O(d)$ invariance, time reversal, and reality, identifying terms
related by integration by parts.
Each independent term has one unknown coefficient, and $D(q)$ is the kernel of this action.
Gauge invariance requires
\[
 D(q)\delta_\epsilon\phi(q)=0
\]
for every pure-gauge variation $\delta_\epsilon\phi(q)$.
By rotational symmetry we can align $\boldsymbol k$ with one axis.
Equating the coefficient of each monomial and each gauge parameter
to zero gives a linear system for the unknown coefficients.

Columns three and four give the number of independent coefficients
before and after imposing gauge invariance.
The last column gives the number of independent gauge-invariant terms constructed from the field strengths.
\begin{equation}
 \begin{array}{cc|cc|c}
 d & \text{Degree} & \text{\textcolor[HTML]{7030A0}{Before}} & \text{\textcolor[HTML]{7030A0}{After}} &
 \text{Field strengths}\\ \hline
 2 & 2 & 32 & 6 & 6\\
 2 & 3 & 47 & 10 & 6+4\\
 3 & 2 & 82 & 8 & 8\\
 3 & 3 & 136 & 15 & 8+7
 \end{array}
 \label{eq:audit-ward-dimensions}
\end{equation}
No gauge-invariant terms are allowed at degree zero or one.
Since $m=\sqrt{\rho/\mathcal I}$ has weight one, multiplying a degree-two
term by $m$ gives a term of degree three.
This accounts for six ($d=2$) or eight ($d=3$) of the independent terms at degree three.
The remaining four or seven are the independent reversible corrections.

We compute the rank of the linear system for the unknown coefficients,
obtained from $D(q)\delta_\epsilon\phi(q)=0$, modulo a large prime number.
This gives a lower bound on the true rank and hence an upper bound on the number of independent gauge-invariant terms.
Since this bound is saturated by the reversible terms constructed from the field strengths, no allowed terms are missing.

For the local noise the degree-two count gives
six and eight channels, respectively. Positivity constrains their
coefficients, and dynamical KMS symmetry fixes the corresponding
dissipative terms.

\section{Dispersion relations and defect self-energy}
\label{app:dispersion}

\subsection{\texorpdfstring{\rev{Bulk dispersion and attenuation in $2+1$ dimensions}}{Bulk dispersion and attenuation in 2+1 dimensions}}
\label{app:md-constraint-reduction}

For a plane wave with momentum $(k,0)$, we use the evolution
equations in eq.~\eqref{eq:md-field-strength-eom} to eliminate the
electric coefficients. Suppressing the $r$ index on physical fields,
we obtain
\[
 \omega G_e=(0,kG_b),\qquad
 \omega G_{\mathcal E}=
 \begin{pmatrix}0&kG_{\mathcal B,1}-\im G_b\\
 \im G_b&kG_{\mathcal B,2}\end{pmatrix}.
\]
These expressions satisfy both Gauss constraints. The remaining
equations are the Bianchi identities,
\[
 \omega\mathcal B_i+k\mathcal E_{i2}=0,\qquad
 \omega b+ke_2+\im(\mathcal E_{12}-\mathcal E_{21})=0 .
\]
We first work at nonzero $\omega$ and take the acoustic limit along
the resulting branches.

At leading order, eq.~\eqref{eq:md-explicit-constitutive-fields} gives
\[
 e=A G_e,\quad b=-\mathcal I G_b,\quad
 \mathcal B=-\rho G_{\mathcal B},\quad
 \mathcal E=(2K P_0+\tfrac{\kappa}{2}P_1+2\mu P_2)G_{\mathcal E}.
\]
In particular, $\omega\mathcal E_{22}=(K+\mu)kG_{\mathcal B,2}$.
Multiplying the $i=2$ Bianchi identity by $\omega$ gives
\begin{equation}
 [\rho\omega^2-(K+\mu)k^2]G_{\mathcal B,2}=0 .
 \label{eq:md-longitudinal-pole-equation}
\end{equation}
For the other two equations we use
\[
 \omega\mathcal E_{12}=(\mu+\kappa/4)kG_{\mathcal B,1}
 -\im\kappa G_b/2,\qquad
 \omega(\mathcal E_{12}-\mathcal E_{21})
 =\kappa kG_{\mathcal B,1}/2-\im\kappa G_b .
\]
In the basis $(G_{\mathcal B,1},-G_b)$ the leading pole equation is
\begin{equation}
 \det\begin{pmatrix}
 \rho\omega^2-(\mu+\kappa/4)k^2&-\im\kappa k/2\\
 \im\kappa k/2&{\mathcal I}\omega^2-\kappa-Ak^2
 \end{pmatrix}=0 .
 \label{eq:md-generic-transverse-matrices}
\end{equation}

To include the corrections, write the linear constitutive relations
as $\mathbf G=\mathsf J^R\mathbf F_r$, with $\mathbf F_r$ ordered as
in eq.~\eqref{eq:b-md-field-vectors} and $\mathbf G$ in the same order.
Let $\mathsf W(q)$ map $(G_{\mathcal B,2},G_{\mathcal B,1},-G_b)^T$
to $\im\omega\mathbf G$ by the evolution equations above, where
$q=(\omega,\boldsymbol k)$. For example, the first amplitude enters
only $\im\omega G_{\mathcal E,22}$ and $\im\omega G_{\mathcal B,2}$,
with coefficients $\im k$ and $\im\omega$. Thus the first row of
$\mathsf W(-q)^T\mathbf F_r$ is
$-\im(k\mathcal E_{22}+\omega\mathcal B_2)$. Setting all three rows to
zero gives the Bianchi identities. Eliminating $\mathbf F_r$ gives
the reduced kernel and its pole condition,
\[
 D^R=-\mathsf W(-q)^T(\mathsf J^R)^{-1}\mathsf W(q),\qquad
 \det D^R=0 .
\]
The overall sign gives positive coefficients of $\omega^2$.
For $\mathsf J^R=\mathsf J_0+\Delta\mathsf J$, we use
$(\mathsf J^R)^{-1}=\mathsf J_0^{-1}
-\mathsf J_0^{-1}\Delta\mathsf J\,\mathsf J_0^{-1}+\cdots$.
The reversible correction to the transverse matrix in
eq.~\eqref{eq:md-generic-transverse-matrices} is
\begin{equation}
 \begin{aligned}
 (\Delta D^R_{\mathrm{rev}})_{11}&=0,
 \\
 (\Delta D^R_{\mathrm{rev}})_{12}
 &=\im k\left\{Ak^2[(\mu-\kappa/4)\lambda_2
                 +(\mu+\kappa/4)\lambda_3]
                 +\rho {\mathcal I}\lambda_4\omega^2\right\},
 \\
 (\Delta D^R_{\mathrm{rev}})_{22}
 &=A\kappa k^2(\lambda_3-\lambda_2),\qquad
 (\Delta D^R_{\mathrm{rev}})_{21}
 =(\Delta D^R_{\mathrm{rev}})_{12}^* .
 \end{aligned}
 \label{eq:c-md-explicit-reversible-shift}
\end{equation}
In particular, the $\lambda_1$ term vanishes because it is proportional
to $k e_1$ after integration by parts and $e_1=A G_{e,1}=0$ at
leading order. The longitudinal block has no reversible correction
at this order. Including the transport times gives
\[
 \rho(1+\im\omega\tau_{\mathcal B})\omega^2
 -[K+\mu-\im\omega(K\tau_{\mathcal E,0}+\mu\tau_{\mathcal E,2})]k^2=0 .
\]
Expanding about the positive root of
eq.~\eqref{eq:md-longitudinal-pole-equation} gives
eq.~\eqref{eq:md-longitudinal-width-general}.

Let $\boldsymbol v_j$ be a null vector of the leading reduced
kernel at the unperturbed frequency, and let
$\mathsf M=\operatorname{diag}(\rho,\rho,\mathcal I)$ be the
coefficient of $\omega^2$. Projecting the first-order equation
onto $\boldsymbol v_j$ gives
\begin{equation}
 \begin{aligned}
 \Omega_j^2&=\left.\Omega_j^2\right|_{\lambda=0}
 -\frac{\boldsymbol v_j^\dagger\Delta D^R_{\mathrm{rev}}(\left.\Omega_j\right|_{\lambda=0},k)
                   \boldsymbol v_j}
 {\boldsymbol v_j^\dagger \mathsf M\boldsymbol v_j},\\
 \Delta D^R_{\mathrm{rev}}
 &=\mathsf W(-q)^T\mathsf J_0^{-1}
 \Delta\mathsf J_{\mathrm{rev}}\mathsf J_0^{-1}\mathsf W(q).
 \end{aligned}
 \label{eq:md-reversible-frequency-shift}
\end{equation}
The dissipative correction follows from the same inverse expansion
with the terms proportional to the transport times.

\begingroup\color{revision}
\paragraph{Finite-momentum frequencies and attenuation.}

At fixed $k$, expanding the squared transverse frequencies about
the roots of eq.~\eqref{eq:md-generic-transverse-matrices} gives,
to first order in the reversible coefficients $\lambda_i$,
\begin{equation}
 \begin{aligned}
 \Omega_\pm^2=\frac12\bigg[&\frac{\mu+\kappa/4}{\rho}k^2
 +\frac{\kappa+Ak^2}{\mathcal I}
 \\
 &\pm\sqrt{\left(\frac{\mu+\kappa/4}{\rho}k^2
 -\frac{\kappa+Ak^2}{\mathcal I}\right)^2+\frac{\kappa^2k^2}{\rho {\mathcal I}}}\bigg]
 \\
 &-\frac{\kappa k^2}
 {\rho\mathcal I\left.(\Omega_\pm^2-\Omega_\mp^2)\right|_{\lambda=0}}
 \bigg\{A(\lambda_3-\lambda_2)
 [\rho\left.\Omega_\pm^2\right|_{\lambda=0}-(\mu+\kappa/4)k^2]
 \\
 &\hspace{15mm}+Ak^2[(\mu-\kappa/4)\lambda_2+(\mu+\kappa/4)\lambda_3]
 +\rho\mathcal I\lambda_4\left.\Omega_\pm^2\right|_{\lambda=0}\bigg\} .
 \end{aligned}
 \label{eq:md-mixed-frequencies}
\end{equation}

\rev{The transverse attenuation is}
\begin{equation}
 \Gamma_\pm=\frac12\bigg[
 \mu\tau_{\mathcal E,2}\partial_\mu
 +\kappa\tau_{\mathcal E,1}\partial_\kappa
 +A\tau_e\partial_A
 -\rho\tau_{\mathcal B}\partial_\rho
 -{\mathcal I}\tau_b\partial_{\mathcal I}\bigg]\left.\Omega_\pm^2\right|_{\lambda=0} .
 \label{eq:md-mixed-attenuation}
\end{equation}
The attenuation rates can be obtained by evaluating the positive
dissipative form on each conservative polarization and dividing by
twice its inertial norm. Equivalently, they follow by replacing
$K,\mu,\kappa,A$ with
$K(1-\im\omega\tau_{\mathcal E,0})$,
$\mu(1-\im\omega\tau_{\mathcal E,2})$,
$\kappa(1-\im\omega\tau_{\mathcal E,1})$,
$A(1-\im\omega\tau_e)$, together with the replacements
$\rho\mapsto\rho(1+\im\omega\tau_{\mathcal B})$ and
${\mathcal I}\mapsto {\mathcal I}(1+\im\omega\tau_b)$.

The reversible coefficients affect the attenuation only through
products with dissipative coefficients, which are beyond this order.

\endgroup

\subsection{Eliminating the rotational mode}
\label{app:md-low-energy-elimination}

Below the rotational gap, only the two acoustic modes remain. We
obtain their SK action by integrating out the rotational sector,
including its noise. We work at long wavelengths with
$|\omega|\ll M\ll T$. After fixing the gauge and imposing the
constraints, we split the physical fluctuations into low-energy
fields (block $L$) and the gapped
rotational field (block $H$). Write $D^R$ and $N$ for their response
and noise kernels in this block basis. Gaussian integration gives
\begin{equation}
 D^R_{\mathrm{eff}}=D^R_{LL}
 -D^R_{LH}(D^R_{HH})^{-1}D^R_{HL},\qquad
 N_{\mathrm{eff}}=W N W^\dagger,\qquad
 W=\left(\boldsymbol1_L,-D^R_{LH}(D^R_{HH})^{-1}\right).
 \label{eq:md-sk-low-energy-schur}
\end{equation}
Since $W D^R W^\dagger=D^R_{\mathrm{eff}}$, the parent
fluctuation--dissipation relation implies
\begin{equation}
 N_{\mathrm{eff}}
 =\frac{2T}{\omega}
 \frac{D^R_{\mathrm{eff}}-(D^R_{\mathrm{eff}})^\dagger}{2\im} .
 \label{eq:md-low-energy-fdt}
\end{equation}
The effective noise is nonnegative because $N_{\mathrm{eff}}=WNW^\dagger$.

The leading quadratic action is eq.~\eqref{eq:md-ir-sk-action}.
At the same stage, the cubic interactions are obtained from
 eq.~\eqref{eq:md-cubic-sk-action} by setting $e=b=0$ and restricting
$\mathcal E_{ij}$ to its symmetric part. The surviving terms are
\begin{equation}
 \mathcal L_{\mathrm{IR}}^{(3)}=
 \frac12 g^{\mathcal E\mathcal E\mathcal E}_{ij,kl,mn}
 \mathcal E_{a,ij}\mathcal E_{r,kl}\mathcal E_{r,mn}
 +g^{\mathcal E\mathcal B\mathcal B}_{ij,kl}
 \big[\tfrac12\mathcal E_{a,ij}\mathcal B_{r,k}\mathcal B_{r,l}
      +\mathcal E_{r,ij}\mathcal B_{a,k}\mathcal B_{r,l}\big] .
 \label{eq:md-ir-cubic-action}
\end{equation}
The coefficients are the leading low-energy restrictions of the
parent $g$ tensors; all electric indices contract with symmetric
fields. Thus the infrared action through cubic field order is
$\mathcal L_{\mathrm{IR}}^{(2)}+\mathcal L_{\mathrm{IR}}^{(3)}$.
The remaining parent vertices generate terms with additional
low-energy derivatives when the eliminated fields are substituted.

The two acoustic poles of eq.~\eqref{eq:md-ir-sk-action} reproduce
both the sound speeds and the $O(k^2)$ attenuation rates of the
longitudinal and transverse modes in section~\ref{sec:monopole-dipole-modes}.

\subsection{Bulk polarizations and viscous widths in \texorpdfstring{$3+1$}{3+1} dimensions}
\label{app:cosserat-pole-reduction}

For momentum $\boldsymbol q=k\hat{\boldsymbol z}$ the time--space
components of eq.~\eqref{eq:c3-gauge-eom} give
\[
 \im\omega G_{e,ij}=\im q_iG_{b,j}-\epsilon_{ijk}G_{\mathcal B,k},
 \qquad
 \im\omega G_{\mathcal E,ij}=\im q_iG_{\mathcal B,j}.
\]
Substituting these expressions into the spatial components makes
them vanish identically. In particular, the curl of the second term
in $\im\omega G_e$ cancels the term involving $G_{\mathcal E}$.
The Bianchi identities in eq.~\eqref{eq:c3-momentum-torque-balance}
now give six equations,
\[
 \im\omega b_i+\im q_j e_{ji}=0,\qquad
 \im\omega\mathcal B_k+\im q_j\mathcal E_{jk}+\epsilon_{kji}e_{ji}=0 .
\]
As in appendix~\ref{app:md-constraint-reduction}, $\mathsf W(q)$ maps
the independent magnetic coefficients $(G_b,G_{\mathcal B})$ to
$\im\omega\mathbf G$, now with 24 components. The Bianchi identities
again read $\mathsf W(-q)^T\mathbf F_r=0$. Thus the six amplitudes
obey
\[
 D^R\begin{pmatrix}G_b\\G_{\mathcal B}\end{pmatrix}=0,\qquad
 D^R=-\mathsf W(-q)^T(\mathsf J^R)^{-1}\mathsf W(q),
\]
where $\mathsf J^R$ is given by
eq.~\eqref{eq:c3-explicit-constitutive-fields}. At leading order,
\[
 b=-\rho G_b,\quad \mathcal B=-\mathcal I G_{\mathcal B},\quad
 e=\sum_\ell c_{e,\ell}P_\ell G_e,\quad
 \mathcal E=\sum_\ell c_{\mathcal E,\ell}P_\ell G_{\mathcal E}.
\]
For example, $\omega e_{zz}=(c_{e,0}+2c_{e,2})kG_{b,z}/3$,
whereas $\omega(e_{xy}-e_{yx})=2\im c_{e,1}G_{\mathcal B,z}$.
The latter term in the Bianchi identity for $\mathcal B_z$ gives the gap
$M^2=2c_{e,1}/\mathcal I$. In the transverse sector,
$\omega e_{zx}=(\mu+\kappa/4)kG_{b,x}+\im\kappa G_{\mathcal B,y}/2$,
so the $i=x$ identity becomes
\[
 [\rho\omega^2-(\mu+\kappa/4)k^2]G_{b,x}
 -\im k\kappa G_{\mathcal B,y}/2=0 .
\]

We expand the inverse constitutive matrix as in
eq.~\eqref{eq:md-reversible-frequency-shift}.
The reversible blocks of the constitutive matrix are
\begin{equation}
 \begin{aligned}
 (\Delta\mathsf J)_{e_{ab},\mathcal E_{cd}}
 &=\im\sum_{(\ell,\ell')\in\mathcal S}
 \lambda_{\ell\ell'}
 (P_\ell)_{im,ab}\epsilon_{ijk}q_j(P_{\ell'})_{km,cd},
 \\
 (\Delta\mathsf J)_{b_i,\mathcal B_k}
 &=\im\lambda_{b\mathcal B}\epsilon_{ijk}q_j .
 \end{aligned}
 \label{eq:c-three-dimensional-reversible-blocks}
\end{equation}
The transposed blocks are their Hermitian conjugates. Together
with the diagonal response from
 eq.~\eqref{eq:c3-real-space-sk-action}, these specify every entry
of the constitutive kernel.

\begingroup\color{revision}
\subsubsection{Finite-momentum pole equations}
\label{app:c3-finite-momentum-poles}

\rev{The longitudinal frequencies in
 eq.~\eqref{eq:c3-leading-longitudinal-frequencies} follow from the
following inverse kernels and pole equations.}

The reversible corrections to the longitudinal inverse kernels are
\begin{equation}
 (\Delta D^R_{\mathrm{rev}})_{G_{b,z}G_{b,z}}=0,
 \qquad
 (\Delta D^R_{\mathrm{rev}})_{G_{\mathcal B,z}G_{\mathcal B,z}}
 =\alpha_{\mathrm L}k^2.
 \label{eq:c3-longitudinal-reversible-kernels}
\end{equation}
For longitudinal sound, we obtain
\begin{equation}
 \rho\omega^2(1+\im\omega\tau_b)
 -[K+4\mu/3-\im\omega(K\tau_{e,0}+4\mu\tau_{e,2}/3)]k^2=0 .
 \label{eq:c3-longitudinal-sound}
\end{equation}
For longitudinal rotation,
\begin{equation}
 {\mathcal I}\omega^2(1+\im\omega\tau_{\mathcal B})-\kappa-c_{\mathcal E,\mathrm L}k^2
 +\im\omega(\kappa\tau_{e,1}+c_{\mathcal E,\mathrm L}\tau_{\mathcal E,\mathrm L}k^2)
 +\alpha_{\mathrm L}k^2=0 .
 \label{eq:c3-longitudinal-rotation}
\end{equation}
The transverse blocks act on $(G_{b,x},G_{\mathcal B,y})$ and
$(G_{b,y},-G_{\mathcal B,x})$. Each has the same inverse retarded kernel
\begin{equation}
 D^R_{\mathrm T}=\begin{pmatrix}
 \begin{gathered}\rho\omega^2(1+\im\omega\tau_b)-(\mu+\kappa/4)k^2\\
       +\im\omega(\mu\tau_{e,2}+\kappa\tau_{e,1}/4)k^2\end{gathered}
 &-\frac{\im k}{2}(\kappa-\im\omega\kappa\tau_{e,1})\\[3mm]
 \frac{\im k}{2}(\kappa-\im\omega\kappa\tau_{e,1})
 &\begin{gathered}{\mathcal I}\omega^2(1+\im\omega\tau_{\mathcal B})-\kappa-c_{\mathcal E,\mathrm T}k^2\\
       +\im\omega(\kappa\tau_{e,1}+c_{\mathcal E,\mathrm T}\tau_{\mathcal E,\mathrm T}k^2)\end{gathered}
 \end{pmatrix}+\Delta D^R_{\mathrm{rev},\mathrm T} .
 \label{eq:c3-transverse-kernel}
\end{equation}
The reversible matrix appearing here is explicitly
\begin{equation}
 \Delta D^R_{\mathrm{rev},\mathrm T}
 =\begin{pmatrix}
 0&\im k[\beta_{\mathrm T}k^2-\lambda_{b\mathcal B}\rho\mathcal I\,\omega^2]\\
 -\im k[\beta_{\mathrm T}k^2-\lambda_{b\mathcal B}\rho\mathcal I\,\omega^2]
 &\alpha_{\mathrm T}k^2
 \end{pmatrix}.
 \label{eq:c3-explicit-transverse-reversible-kernel}
\end{equation}
The two polarizations are related by a rotation about $z$ and
therefore obey the same pole equation,
\begin{equation}
 \det D^R_{\mathrm T}(\omega,k)=0 .
 \label{eq:c3-transverse-pole-equation}
\end{equation}

\rev{Expanding the transverse pole equation at fixed $k$ to first
order in the reversible couplings gives}
\begin{equation}
 \begin{aligned}
 \Omega_\pm^2={}&\frac12\bigg[
 \frac{\mu+\kappa/4}{\rho}k^2+\frac{\kappa+c_{\mathcal E,\mathrm T}k^2}{\mathcal I}
 \pm\sqrt{
 \left(\frac{\mu+\kappa/4}{\rho}k^2
             -\frac{\kappa+c_{\mathcal E,\mathrm T}k^2}{\mathcal I}\right)^2
 +\frac{\kappa^2k^2}{\rho {\mathcal I}}}\,\bigg]
 \\
 &-\frac{k^2}{\rho {\mathcal I}\rev{\left.(\Omega_\pm^2-\Omega_\mp^2)\right|_{\lambda=0}}}
 \bigg\{\alpha_{\mathrm T}
 [\rho\rev{\left.\Omega_\pm^2\right|_{\lambda=0}}-(\mu+\kappa/4)k^2]
 \\ &\quad +\kappa[\beta_{\mathrm T}k^2
 -\lambda_{b\mathcal B}\rho\mathcal I\,\rev{\left.\Omega_\pm^2\right|_{\lambda=0}}]\bigg\} .
 \end{aligned}
 \label{eq:c3-transverse-frequencies}
\end{equation}
The first-order attenuation rates are
\begin{equation}
 \Gamma_\pm=\frac12\bigg(
 \mu\tau_{e,2}\frac{\partial}{\partial\mu}
 +\kappa\tau_{e,1}\frac{\partial}{\partial\kappa}
 +c_{\mathcal E,\mathrm T}\tau_{\mathcal E,\mathrm T}\frac{\partial}{\partial c_{\mathcal E,\mathrm T}}
 -\rho\tau_b\frac{\partial}{\partial\rho}
 -{\mathcal I}\tau_{\mathcal B}\frac{\partial}{\partial {\mathcal I}}\bigg)\left.\Omega_\pm^2\right|_{\lambda=0} .
 \label{eq:c3-transverse-widths}
\end{equation}
The attenuation formula follows by substituting
$\mu\mapsto\mu-\im\omega\mu\tau_{e,2}$,
$\kappa\mapsto\kappa-\im\omega\kappa\tau_{e,1}$, and
$c_{\mathcal E,\mathrm T}\mapsto c_{\mathcal E,\mathrm T}-\im\omega c_{\mathcal E,\mathrm T}\tau_{\mathcal E,\mathrm T}$
together with $\rho\mapsto\rho(1+\im\omega\tau_b)$ and
${\mathcal I}\mapsto {\mathcal I}(1+\im\omega\tau_{\mathcal B})$
into the conservative pole equation and expanding to first order.

\endgroup

\subsubsection{Derivation of the reversible coefficient combinations}
\label{app:c3-reversible-projections}

By eq.~\eqref{eq:md-reversible-frequency-shift}, each electric
correction is evaluated on the leading field strengths. In a given
sector the inverse constitutive matrix supplies one factor of
$c_{e,\ell}$ and one of $c_{\mathcal E,\ell'}$. The remaining
contraction multiplying $\lambda_{\ell\ell'}c_{e,\ell}c_{\mathcal E,\ell'}$
is
\begin{equation}
 [P_\ell(\im\omega G_e)]_{im}^*\,
 \epsilon_{ijk}\im q_j[P_{\ell'}(\im\omega G_{\mathcal E})]_{km}.
 \label{eq:d3-ordered-electric-contraction}
\end{equation}
Here we evaluate the reversible correction at real frequency.
The curl acts on the first tensor index. Adding the Hermitian
conjugate doubles each real diagonal contribution and supplies the
conjugate off-diagonal entry.

\paragraph{Longitudinal rotation.}
With only $G_{\mathcal B,z}$ nonzero among the magnetic amplitudes,
the nonzero electric projections are
\begin{equation}
 \begin{aligned}
 P_1(\im\omega G_e)
 &=G_{\mathcal B,z}\begin{pmatrix}0&-1&0\\1&0&0\\0&0&0\end{pmatrix},
 \\
 P_0(\im\omega G_{\mathcal E})
 &=\frac{\im kG_{\mathcal B,z}}{3}\boldsymbol1_3,\qquad
 P_2(\im\omega G_{\mathcal E})
 =\frac{\im kG_{\mathcal B,z}}{3}\operatorname{diag}(-1,-1,2).
 \end{aligned}
 \label{eq:d3-longitudinal-projected-tensors}
\end{equation}
Their curls are
\begin{equation}
 [\boldsymbol\nabla\times(P_0(\im\omega G_{\mathcal E}))]_{im}
 =\frac{k^2G_{\mathcal B,z}}{3}\epsilon_{im3},\qquad
 [\boldsymbol\nabla\times(P_2(\im\omega G_{\mathcal E}))]_{im}
 =-\frac{k^2G_{\mathcal B,z}}{3}\epsilon_{im3}.
 \label{eq:d3-longitudinal-projected-curls}
\end{equation}
Using $\sum_{im}\epsilon_{im3}^2=2$, the two nonzero ordered
contractions in eq.~\eqref{eq:d3-ordered-electric-contraction} are
\begin{equation}
 (\ell,\ell')=(1,0):\quad-\frac23k^2|G_{\mathcal B,z}|^2,
 \qquad
 (\ell,\ell')=(1,2):\quad+\frac23k^2|G_{\mathcal B,z}|^2.
 \label{eq:d3-longitudinal-contractions}
\end{equation}
Adding the two $a$-field placements therefore gives
\begin{equation}
 (\Delta D^R_{\mathrm{rev}})_{G_{\mathcal B,z}G_{\mathcal B,z}}
 =\frac43k^2\left[-\lambda_{10}c_{e,1}c_{\mathcal E,0}
                  +\lambda_{12}c_{e,1}c_{\mathcal E,2}\right]
 =\alpha_{\mathrm L}k^2.
 \label{eq:d3-alpha-longitudinal-derivation}
\end{equation}
Thus the factor $4/3$ contains the trace projection factor $1/3$,
the two nonzero antisymmetric entries, and the conjugate contribution.

\paragraph{Transverse displacement and rotation.}
For the pair $(G_{b,x},G_{\mathcal B,y})$, the first electric
tensor gives
\begin{equation}
 \begin{aligned}
 P_1(\im\omega G_e)
 &=\begin{pmatrix}
 0&0&G_{\mathcal B,y}-\im kG_{b,x}/2\\
 0&0&0\\
 -G_{\mathcal B,y}+\im kG_{b,x}/2&0&0
 \end{pmatrix},
 \\
 P_2(\im\omega G_e)
 &=\frac{\im kG_{b,x}}{2}
 \begin{pmatrix}0&0&1\\0&0&0\\1&0&0\end{pmatrix},\qquad
 P_0(\im\omega G_e)=0.
 \end{aligned}
 \label{eq:d3-transverse-projected-distortion}
\end{equation}
The second electric tensor gives
\begin{equation}
 P_1(\im\omega G_{\mathcal E})=\frac{\im kG_{\mathcal B,y}}{2}
 \begin{pmatrix}0&0&0\\0&0&-1\\0&1&0\end{pmatrix},\qquad
 P_2(\im\omega G_{\mathcal E})=\frac{\im kG_{\mathcal B,y}}{2}
 \begin{pmatrix}0&0&0\\0&0&1\\0&1&0\end{pmatrix},\qquad
 P_0(\im\omega G_{\mathcal E})=0.
 \label{eq:d3-transverse-projected-gradient}
\end{equation}
Their curls have only an $xz$ component:
\begin{equation}
 [\boldsymbol\nabla\times(P_1(\im\omega G_{\mathcal E}))]_{xz}
 =-\frac{k^2G_{\mathcal B,y}}{2},\qquad
 [\boldsymbol\nabla\times(P_2(\im\omega G_{\mathcal E}))]_{xz}
 =+\frac{k^2G_{\mathcal B,y}}{2}.
 \label{eq:d3-transverse-projected-curls}
\end{equation}
Consequently eq.~\eqref{eq:d3-ordered-electric-contraction} gives
\begin{equation}
 \begin{array}{c|l}
 (\ell,\ell')&\text{Ordered contraction}\\\hline
 (0,1),(1,0)&0\\[1mm]
 (1,1)&-\tfrac12 k^2|G_{\mathcal B,y}|^2
                   -\tfrac{\im}{4}k^3G_{b,x}^*G_{\mathcal B,y}\\[1mm]
 (1,2)&+\tfrac12 k^2|G_{\mathcal B,y}|^2
                   +\tfrac{\im}{4}k^3G_{b,x}^*G_{\mathcal B,y}\\[1mm]
 (2,1)&+\tfrac{\im}{4}k^3G_{b,x}^*G_{\mathcal B,y}\\[1mm]
 (2,2)&-\tfrac{\im}{4}k^3G_{b,x}^*G_{\mathcal B,y}
 \end{array}
 \label{eq:d3-transverse-contraction-table}
\end{equation}
Here the star denotes the complex conjugate Fourier amplitude.
The $|G_{\mathcal B,y}|^2$ terms, doubled by the conjugate contribution,
give
\begin{equation}
 (\Delta D^R_{\mathrm{rev}})_{G_{\mathcal B,y}G_{\mathcal B,y}}
 =k^2\left[-\lambda_{11}c_{e,1}c_{\mathcal E,1}
            +\lambda_{12}c_{e,1}c_{\mathcal E,2}\right]
 =\alpha_{\mathrm T}k^2.
 \label{eq:d3-alpha-transverse-derivation}
\end{equation}
The $G_{b,x}^*G_{\mathcal B,y}$ terms give the electric off-diagonal entry,
\begin{equation}
 \begin{aligned}
 (\Delta D^R_{\mathrm{rev}})_{G_{b,x}G_{\mathcal B,y}}\big|_{\rm electric}
 =\frac{\im k^3}{4}\big[&
 -\lambda_{11}c_{e,1}c_{\mathcal E,1}
 +\lambda_{12}c_{e,1}c_{\mathcal E,2}
 \\
 &+\lambda_{21}c_{e,2}c_{\mathcal E,1}
 -\lambda_{22}c_{e,2}c_{\mathcal E,2}\big]
 =\im\beta_{\mathrm T}k^3.
 \end{aligned}
 \label{eq:d3-beta-transverse-derivation}
\end{equation}
The factor $1/4$ comes from the two factors $1/2$ in the
transverse projections. For $G_{b,z}$ the first electric tensor
is diagonal, whereas the projected curls have zero diagonal.
The longitudinal sound mode therefore receives no reversible shift.
The same vanishing trace removes $\lambda_{01}$ from all branches.
In the magnetic block, inserting $b=-\rho G_b$ and
$\mathcal B=-\mathcal I G_{\mathcal B}$ gives
\begin{equation}
 (\Delta D^R_{\mathrm{rev}})_{G_{b,x}G_{\mathcal B,y}}\big|_{\rm magnetic}
 =-\im k\lambda_{b\mathcal B}\rho\mathcal I\,\omega^2.
\end{equation}
Combining these entries gives
 eqs.~\eqref{eq:c3-longitudinal-reversible-kernels} and
\eqref{eq:c3-explicit-transverse-reversible-kernel}.

\subsubsection{Attenuation rates}

For either transverse block, let
$\boldsymbol v_j=(v_{j,b},v_{j,\mathcal B})$ be a null vector of
the leading matrix in eq.~\eqref{eq:c3-transverse-kernel}. Projecting
the dissipative part of the kernel onto this vector gives
\begin{equation}
 \begin{aligned}
 \Gamma_j=\frac{1}{2(\rho|v_{j,b}|^2+{\mathcal I}|v_{j,\mathcal B}|^2)}\bigg[&
 \mu\tau_{e,2}k^2|v_{j,b}|^2
 +\kappa\tau_{e,1}\left|v_{j,\mathcal B}-\frac{\im k}{2}v_{j,b}\right|^2
 \\
 &+c_{\mathcal E,\mathrm T}\tau_{\mathcal E,\mathrm T}k^2
 |v_{j,\mathcal B}|^2
 \\
 &+\rev{\left.\Omega_j^2\right|_{\lambda=0}}\left(\rho\tau_b|v_{j,b}|^2
                 +{\mathcal I}\tau_{\mathcal B}|v_{j,\mathcal B}|^2\right)\bigg].
 \end{aligned}
 \label{eq:c-polarization-width}
\end{equation}
The four terms are the shear, relative-rotation, rotation-gradient,
and inertial losses. Each is nonnegative. Applying the Hellmann--Feynman theorem
to the leading generalized eigenvalue problem gives
eq.~\eqref{eq:c-polarization-width} from eq.~\eqref{eq:c3-transverse-widths}.

\subsection{Worldsheet source and gauge-field response}
\label{app:worldsheet-response}

\begingroup\color{revision}
We first describe the defect currents and their coupling on a single
branch of the time contour. We denote the dislocation and
disclination currents by
$J_i^{\mathrm{disl}}$ and $J_k^{\mathrm{disc}}$, respectively. In elastic variables they are obtained from
the singular parts of the displacement and orientation fields.
Their temporal components are the line
densities of Burgers and Frank charge, and their spatial components
represent transport of these charges. The Hodge duals
$\star J_i^{\mathrm{disl}}$ and $\star J_k^{\mathrm{disc}}$ are the
corresponding flux forms supported on the defect worldsheets.
The dual gauge fields couple to these currents through
\begin{equation}
 I_{\mathrm{def}}=\int_X\left(
 B_i\wedge\star J_i^{\mathrm{disl}}
 +C_k\wedge\star J_k^{\mathrm{disc}}\right).
 \label{eq:c3-defect-coupling}
\end{equation}
Under the gauge transformations in eq.~\eqref{eq:c3-gauge-transformations}, its
variation is, up to boundary terms,
\begin{equation}
 \delta I_{\mathrm{def}}=\int_X\left[
 \Lambda_i\wedge\left(\dd\star J_i^{\mathrm{disl}}
 +\epsilon^{ijk}\dd x^j\wedge\star J_k^{\mathrm{disc}}\right)
 +\Sigma_k\wedge\dd\star J_k^{\mathrm{disc}}\right] .
 \label{eq:c3-defect-gauge-variation}
\end{equation}
Gauge invariance therefore requires
\begin{equation}
 \dd\star J_k^{\mathrm{disc}}=0,\qquad
 \dd\star J_i^{\mathrm{disl}}
 +\epsilon^{ijk}\dd x^j\wedge\star J_k^{\mathrm{disc}}=0 .
 \label{eq:c3-defect-current-identities}
\end{equation}
These relations are the local current form of the charge algebra
in eq.~\eqref{eq:c3-dual-electric-algebra}. They express conservation
of disclination charge and the exchange between dislocation and
disclination currents. In the absence of disclinations,
$\dd\star J_i^{\mathrm{disl}}=0$, or equivalently
$\partial_\mu(J_i^{\mathrm{disl}})^{\mu\nu}=0$.
This condition permits bending of a dislocation line; a glide
restriction requires an additional conservation law.

For a moving dislocation with fixed Burgers vector $b_i$, the
current is determined by its worldsheet embedding $R^\mu(t,z)$:
\begin{equation}
 (J_i^{\mathrm{disl}})^{\mu\nu}(x)
 =b_i\int\dd t\,\dd z\,
 \left(\partial_tR^\mu\partial_zR^\nu
       -\partial_zR^\mu\partial_tR^\nu\right)
 \delta^{(4)}(x-R(t,z)) .
 \label{eq:d-dislocation-worldsheet-current}
\end{equation}
For the screw dislocation of section~\ref{sec:dislocation-action},
$R^\mu=(t,X_1,X_2,z)$ and $b_i=b\delta_{iz}$, with no disclination
current. Writing $\boldsymbol x_\perp=(x,y)$, the nonzero density and
linear transport components are
\begin{equation}
 \begin{aligned}
 (J_z^{\mathrm{disl}})^{03}
 &=b\delta^{(2)}(\boldsymbol x_\perp-\boldsymbol X),
 \\
 (J_z^{\mathrm{disl}})^{0\alpha}
 &=b\partial_zX_\alpha\,
       \delta^{(2)}(\boldsymbol x_\perp-\boldsymbol X),
 \\
 (J_z^{\mathrm{disl}})^{\alpha3}
 &=b\dot X_\alpha\,
       \delta^{(2)}(\boldsymbol x_\perp-\boldsymbol X),
 \qquad \alpha=1,2 .
 \end{aligned}
 \label{eq:d-moving-screw-current}
\end{equation}
The first component is the Burgers charge density along the
unperturbed line; the next two describe its tilt and transverse
motion. The remaining component $(J_z^{\mathrm{disl}})^{12}$,
fixed by eq.~\eqref{eq:d-dislocation-worldsheet-current}, is
quadratic in the displacements. Substituting the current into
 eq.~\eqref{eq:c3-defect-coupling} gives
$\frac12\int\dd^4x\,(B_z)_{\mu\nu}
(J_z^{\mathrm{disl}})^{\mu\nu}=b\int_{\Sigma_X}B_z$.
\endgroup

\rev{For an $x$-directed displacement, $X_1=X$ and $X_2=0$, the
current coupling is explicitly}
\begin{equation}
 I_{\mathrm{int}}=b\int_{\Sigma_X}B_z
 =b\int\dd t\,\dd z\,
 \left[(B_z)_{03}+\partial_zX(B_z)_{01}
                    +\partial_tX(B_z)_{13}\right]_{x=X,y=0} .
 \label{eq:d-worldsheet-pullback}
\end{equation}
Its first variation about $X=0$ is
\begin{equation}
 \begin{aligned}
 \delta I_{\mathrm{int}}
 &=b\int\dd t\,\dd z\,X
 \left[\partial_x(B_z)_{03}-\partial_z(B_z)_{01}
                         -\partial_t(B_z)_{13}\right]
 \\
 &=-b\int\dd t\,\dd z\,X(H_z)_{013}
 =b\int\dd t\,\dd z\,X e_{yz} .
 \end{aligned}
 \label{eq:d-worldsheet-electric-vertex}
\end{equation}
At second order, the last two terms of
eq.~\eqref{eq:d-worldsheet-pullback} contain
$X\partial_\mu X=\tfrac12\partial_\mu(X^2)$ for $\mu=z,t$.
Integrating by parts, we obtain
\[
 \frac b2\int\dd t\,\dd z\,X^2
 \left[\partial_x^2(B_z)_{03}-\partial_z\partial_x(B_z)_{01}
 -\partial_t\partial_x(B_z)_{13}\right]_{x=y=0}
 =\frac b2\int\dd t\,\dd z\,X^2
 \left.\partial_x e_{yz}\right|_{x=y=0} .
\]
\begingroup\color{revision}
We now pass to the SK contour. Taking the difference between the
forward and backward linear vertices, and using the average and
difference fields, gives
\begin{equation}
 b\int\dd t\,\dd z\,[X_+e_{+,yz}-X_-e_{-,yz}]
 =b\int\dd t\,\dd z\,[X_a e_{r,yz}+X_r e_{a,yz}] .
 \label{eq:d-worldsheet-sk-vertex}
\end{equation}
This is the source used in the bulk integral in
 eq.~\eqref{eq:d6-bulk-influence-integral}.
\endgroup

\subsection{Self-energy from the gauge-field response}
\label{app:defect-self-energy-derivation}

The force on the dislocation is determined by the electric field
$e_{yz}$ induced by its motion. We compute this field using the
same equations as for the bulk modes in
appendix~\ref{app:cosserat-pole-reduction}, now with the source in
eq.~\eqref{eq:d-worldsheet-sk-vertex}. We first consider the linear
vertex and then include the quadratic term in the worldsheet coupling.

\paragraph{Response to the linear vertex.}
For a displacement along $x$, the term $bX_r e_{a,yz}$ adds
$bX_r$ to the coefficient of $e_{a,yz}$ in the action. Thus in
the gauge equations of motion~\eqref{eq:c3-gauge-eom} we replace
\begin{equation}
 G_{e,ij}(q)\ \longrightarrow\
 G_{e,ij}(q)+bX_r(\omega,k)P_{ij},\qquad
 P_{ij}=\delta_{iy}\delta_{jz}.
 \label{eq:d6-electric-source}
\end{equation}
Here $q=(\omega,\boldsymbol q)$ with $\boldsymbol q=(p_x,p_y,k)$.
The source is independent of $\boldsymbol p=(p_x,p_y)$ because the
vertex is evaluated at $x=y=0$. The Bianchi identities
\eqref{eq:c3-momentum-torque-balance} are unchanged.

We denote the field strengths induced per unit $bX_r$ by
$\mathbf F^{\mathrm{ind}}$, in the order
$(b_i,\mathcal B_k,e_{ij},\mathcal E_{ij})$.
The constitutive relations~\eqref{eq:c3-explicit-constitutive-fields}
give $\mathbf G^{\mathrm{ind}}=\mathsf J^R\mathbf F^{\mathrm{ind}}$.
The time--space components of the gauge equations now read
\[
 \im\omega(G_{e,ij}^{\mathrm{ind}}+P_{ij})
 =\im q_i G_{b,j}^{\mathrm{ind}}-\epsilon_{ijk}G_{\mathcal B,k}^{\mathrm{ind}},
 \qquad
 \im\omega G_{\mathcal E,ij}^{\mathrm{ind}}
 =\im q_i G_{\mathcal B,j}^{\mathrm{ind}} .
\]
For $\omega\ne0$, we collect the six magnetic coefficients divided by
$\im\omega$ in $\boldsymbol g=(G_b^{\mathrm{ind}},
G_{\mathcal B}^{\mathrm{ind}})^T/(\im\omega)$. With the map
$\mathsf W(q)$ of appendix~\ref{app:cosserat-pole-reduction} and
$\mathbf P=(0,0,P_{ij},0)^T$, the equations of motion and Bianchi
identities become
\begin{equation}
 \mathsf J^R\mathbf F^{\mathrm{ind}}+\mathbf P=\mathsf W(q)\boldsymbol g,
 \qquad
 \mathsf W(-q)^T\mathbf F^{\mathrm{ind}}=0 .
 \label{eq:d6-sourced-gauge-system}
\end{equation}
Writing $\mathsf Q=(\mathsf J^R)^{-1}$, we solve the first equation
for the field strengths,
\begin{equation}
 \mathbf F^{\mathrm{ind}}=\mathsf Q(\mathsf W(q)\boldsymbol g-\mathbf P).
 \label{eq:d6-induced-fields}
\end{equation}
Substitution into the second equation gives the same retarded
kernel $D^R$ that determines the bulk poles,
\begin{equation}
 D^R\boldsymbol g=-\mathsf W(-q)^T\mathsf Q\mathbf P,\qquad
 D^R=-\mathsf W(-q)^T\mathsf Q\mathsf W(q).
 \label{eq:d6-bulk-kernel}
\end{equation}
For the static response we set $\omega=0$ in
eqs.~\eqref{eq:d6-induced-fields} and~\eqref{eq:d6-bulk-kernel}
at fixed $\boldsymbol q\ne0$, where the static kernel is invertible.
This takes the zero-frequency limit without dividing by $\omega$.

\paragraph{Force on the line.}
The other term in eq.~\eqref{eq:d-worldsheet-sk-vertex},
$bX_a e_{r,yz}$, gives the force exerted by the induced field.
Using $e_{yz}^{\mathrm{ind}}=\mathbf P^T\mathbf F^{\mathrm{ind}}$
in the force per unit length $-\Pi^R X_r$ gives
\begin{equation}
 \begin{aligned}
 \Pi^R(\omega,k)
 &=-b^2\int_{|\boldsymbol p|<\Lambda}
 \frac{\dd^2\boldsymbol p}{(2\pi)^2}\,e_{yz}^{\mathrm{ind}}(q)\\
 &=b^2\int_{|\boldsymbol p|<\Lambda}
 \frac{\dd^2\boldsymbol p}{(2\pi)^2}\Big[
 \mathbf P^T\mathsf Q\mathbf P
 +\mathbf P^T\mathsf Q\mathsf W(q)(D^R)^{-1}
           \mathsf W(-q)^T\mathsf Q\mathbf P\Big].
 \end{aligned}
 \label{eq:d6-self-energy}
\end{equation}
The first term comes directly from $-\mathsf Q\mathbf P$ in
eq.~\eqref{eq:d6-induced-fields}. This contact response and the
second term, which contains the bulk poles, both contribute to the
induced force.

To evaluate the quadratic vertex in eq.~\eqref{eq:d6-gauge-worldsheet-vertex},
let $e_{yz}^{(0)}(x,y)$ be the static field of the straight line.
A rigid displacement $X$ translates this field to
$e_{yz}^{(0)}(x-X,y)$. At the original line position the change in
force is therefore $-bX\partial_x e_{yz}^{(0)}(0,0)=-\Pi^R(0,0)X$.
The quadratic vertex evaluates the field at the displaced line and
adds $bX\partial_x e_{yz}^{(0)}(0,0)$ to the force. With the same
transverse cutoff in both terms we obtain
\begin{equation}
 \Sigma^R(\omega,k)=\Pi^R(\omega,k)-\Pi^R(0,0).
 \label{eq:d6-gauge-subtraction}
\end{equation}
The subtraction enforces $\Sigma^R(0,0)=0$ and is real. The poles
and the force noise thus follow from eqs.~\eqref{eq:d6-line-pole}
and~\eqref{eq:d6-line-noise}, respectively.

\paragraph{Power dissipated in the bulk.}
In a periodic steady state, the mean power transferred from the
line to the bulk equals the mean power dissipated in the solid.
For a displacement
$\operatorname{Re}[X e^{\im kz-\im\omega t}]$, the bulk force per
unit length has complex amplitude $-\Sigma^R X$. Averaging the
negative of the force times the velocity over one period gives
the power transferred per unit length,
\[
 -\frac12\operatorname{Re}\big[(-\Sigma^R X)(-\im\omega X)^*\big]
 =-\frac{\omega}{2}\operatorname{Im}\Sigma^R\,|X|^2 .
\]
To leading order the mean wave energy per unit length is
$M_{\mathrm c,s}\omega_{0,s}^2|X|^2/2$ for a normalized polarization.
The energy decays at twice the amplitude decay rate. Dividing the
power at $\omega_{0,s}$ by twice this energy thus gives the bulk
contribution to $\Gamma_s$ in eq.~\eqref{eq:d6-plotted-poles}.

For real $q$, $\mathsf W(-q)^T=\mathsf W(q)^\dagger$.
The Bianchi identities thus give
$(\mathbf F^{\mathrm{ind}})^\dagger\mathsf W(q)=0$.
Contracting the first equation in~\eqref{eq:d6-sourced-gauge-system}
with $(\mathbf F^{\mathrm{ind}})^\dagger$ yields
\[
 (\mathbf F^{\mathrm{ind}})^\dagger\mathsf J^R\mathbf F^{\mathrm{ind}}
 =-(\mathbf F^{\mathrm{ind}})^\dagger\mathbf P
 =-(e_{yz}^{\mathrm{ind}})^* .
\]
The dissipative part of the gauge kernel is related to the noise
matrix of appendix~\ref{app:three-dimensional-duality} by
\begin{equation}
 V_F=\frac{\mathsf J^R-(\mathsf J^R)^\dagger}{2\im\omega}
 =\frac{N_F}{2T}\geq0 .
 \label{eq:d6-viscosity-tensors}
\end{equation}
It follows that
$\operatorname{Im}e_{yz}^{\mathrm{ind}}
=\omega(\mathbf F^{\mathrm{ind}})^\dagger V_F\mathbf F^{\mathrm{ind}}$.
Since the static subtraction is real, integrating over transverse
momentum gives
\begin{equation}
 \frac{-\operatorname{Im}\Sigma^R(\omega,k)}{\omega}
 =b^2\int_{|\boldsymbol p|<\Lambda}\frac{\dd^2\boldsymbol p}{(2\pi)^2}
 (\mathbf F^{\mathrm{ind}})^\dagger V_F\mathbf F^{\mathrm{ind}} .
 \label{eq:d6-positive-work-balance}
\end{equation}
Evaluating eq.~\eqref{eq:d6-positive-work-balance} at the bare
bending-wave frequency $\omega_{0,s}(k)$ and dividing by
$2M_{\mathrm c,s}$ gives the bulk contribution to $\Gamma_s$.
Resolving $V_F$ into its eight diagonal sectors yields the
individual contributions in eq.~\eqref{eq:d6-positive-loss-channels}.
The reversible couplings affect the induced fields and hence the
losses in several channels, even though they dissipate no energy
directly.

The quadratic form includes interference between the contact and
propagating terms in eq.~\eqref{eq:d6-self-energy}. With the projected source in
eq.~\eqref{eq:d6-longitudinal-rotation-response}, the same argument gives
\[
 \Gamma_{\mathrm{rot,L}}
 =\frac{b^2}{2M_{\mathrm c,s}}
 \int\frac{\dd^2\boldsymbol p}{(2\pi)^2}
 (\mathbf F^{\mathrm{ind}}_{\mathrm{rot,L}})^\dagger
 V_F\mathbf F^{\mathrm{ind}}_{\mathrm{rot,L}} ,
\]
where $\mathbf F^{\mathrm{ind}}_{\mathrm{rot,L}}$ is the solution with
$P_{ij}$ replaced by $(P_{\mathrm{rot,L}})_{ij}$. In terms of
the individual contributions in eq.~\eqref{eq:d6-positive-loss-channels},
this gives
\begin{equation}
 \Gamma_{\mathrm{rot,L}}
 =\left[\sum_{\ell=0}^2(\Gamma_{e,\ell}+\Gamma_{\mathcal E,\ell})
       +\Gamma_b+\Gamma_{\mathcal B}\right]_{P\to P_{\mathrm{rot,L}}} .
 \label{eq:d6-longitudinal-loss}
\end{equation}

\subsection{Local core response}
\label{app:line-core-operators}

In the Cartesian basis used in eq.~\eqref{eq:d6-line-sk-action},
the inverse retarded response obtained by Fourier transforming
eq.~\eqref{eq:d6-local-core-sk-action} is
\begin{align}
 D^R_{\mathrm{core},\alpha\beta}
 ={}&[M_{\mathrm c}\omega^2-\mathcal T_{\mathrm c}k^2
       +\im\omega\zeta_{\mathrm c}(\omega,k)]\delta_{\alpha\beta}
 \nonumber\\
 &+\im[h_{\mathcal T} k^3+h_M\omega^2k
          +\im\omega\zeta_{\mathrm c,H}k]\epsilon_{\alpha\beta},
 \label{eq:d6-core-action}\\
 \zeta_{\mathrm c}(\omega,k)
 ={}&\zeta_{\mathrm c,0}+\zeta_{\mathrm c,z}k^2
                    +\zeta_{\mathrm c,t}\omega^2 .
 \label{eq:d6-core-loss-polynomial}
\end{align}
The associated noise is
\begin{equation}
 N_{\mathrm{core},\alpha\beta}
 =2T[\zeta_{\mathrm c}(\omega,k)\delta_{\alpha\beta}
       +\im\zeta_{\mathrm c,H}k\epsilon_{\alpha\beta}] .
 \label{eq:d6-core-noise}
\end{equation}
Projecting onto the eigenvectors of $\im\epsilon_{\alpha\beta}$
gives eq.~\eqref{eq:d-core-circular-response}. Both noise eigenvalues
are nonnegative if and only if
$\zeta_{\mathrm c}(\omega,k)\geq|\zeta_{\mathrm c,H}k|$ in the EFT
regime. The coefficients $h_M$, $h_{\mathcal T}$ and $\zeta_{\mathrm c,H}$
change sign when the handedness of the screw is reversed.
Onsager reciprocity gives the same spectrum upon reversing both
helicity and $k$.

For a straight screw dislocation at rest in a homogeneous,
unstressed medium, time reversal excludes odd numbers of time
derivatives in the Hermitian kernel. A uniform shift of the line costs no energy,
so the action contains no restoring term proportional to
$X_{a,\alpha}X_{r,\alpha}$ without derivatives. A term linear in
$k$ can arise from a uniform longitudinal stress. For example, $H_{z,0xy}=e_{zz}$ can be represented by
$(B_z)_{0x}=e_{zz}y/2$, $(B_z)_{0y}=-e_{zz}x/2$, giving
$-b e_{zz}(X_1\partial_zX_2-X_2\partial_zX_1)/2$.
We consider zero applied stress, so this term vanishes.
Fourth-derivative bending rigidity enters one derivative order
higher.

For propagating bending waves we assign $[\partial_t]=[\partial_z]=1$,
$[X_r]=0$, $[X_a]=1$, $[\zeta_{\mathrm c,0}]=2$, and
$[\zeta_{\mathrm c,H}]=1$. The other core coefficients have weight
zero. The terms proportional to $h_M$ and $h_{\mathcal T}$, the
dissipative terms and their noise partners in
eq.~\eqref{eq:d6-local-core-sk-action} all have weight four.

\subsection{Static bending and uniform motion}
\label{app:screw-limits}
\begingroup\color{revision}
Let $G(p^2;\omega,k)$ denote the angular average of the square
bracket in eq.~\eqref{eq:d6-self-energy}. The radial measure is
$b^2\,\dd(p^2)/(4\pi)$. We expand to first order in the weight-four
terms. Since $V_F$ in eq.~\eqref{eq:d6-positive-work-balance} is
already of this order, the leading static fields suffice for the drag.

At $k=0$, write $\boldsymbol n=\boldsymbol p/p$ and
$\boldsymbol t_\perp=\hat{\boldsymbol z}\times\boldsymbol n$.
The source $P_{ij}=\delta_{iy}\delta_{jz}$ has components
$P_{\parallel z}=p_y/p$ and $P_{t_\perp z}=p_x/p$ in this basis.
The static Bianchi identity sets $e_{\parallel z}^{\mathrm{ind}}=0$.
The perpendicular source excites longitudinal rotation. Denoting
the last three components of $\boldsymbol g$ by
$\boldsymbol g_{\mathcal B}$, the rotational Bianchi identity gives
\[
 (2c_{e,1}+c_{\mathcal E,\mathrm L}p^2)
 \boldsymbol n\cdot\boldsymbol g_{\mathcal B}
 =-c_{e,1}P_{t_\perp z}.
\]
Substituting into eq.~\eqref{eq:d6-induced-fields} and projecting
back onto $yz$ gives the static shear response
\begin{equation}
 G(p^2;0,0)=\frac12\left[
 \frac{c_{e,1}+c_{e,2}}2
 -\frac{c_{e,1}^2}{2c_{e,1}+c_{\mathcal E,\mathrm L}p^2}\right]
\end{equation}
at leading order, where the overall factor $1/2$ is the angular
average of the squared perpendicular projection.
Replacing each stiffness $c$ by $c(1-\im\omega\tau)$ with its
corresponding transport time gives the loss at fixed $p>0$.
Writing $p_{\mathrm s}^2=2c_{e,1}/c_{\mathcal E,\mathrm L}$, we obtain
\begin{equation}
 -\lim_{\omega\to0^+}\frac{\operatorname{Im}G(p^2;\omega,0)}{\omega}
 =\frac14\left[c_{e,2}\tau_{e,2}
 +c_{e,1}\frac{\tau_{e,1}p^4+\tau_{\mathcal E,\mathrm L}p_{\mathrm s}^2p^2}
 {(p^2+p_{\mathrm s}^2)^2}\right].
\end{equation}
The sound pole contributes a drag of order $|\omega|$, which
vanishes in this limit. Radial integration yields
\begin{equation}
 \begin{aligned}
 \zeta_{\mathrm{ind}}=\frac{b^2}{16\pi}\Bigg[&
 \Lambda^2(c_{e,2}\tau_{e,2}+c_{e,1}\tau_{e,1})
 +c_{e,1}p_{\mathrm s}^2(\tau_{e,1}-\tau_{\mathcal E,\mathrm L})
 \frac{\Lambda^2}{\Lambda^2+p_{\mathrm s}^2}\\
 &-c_{e,1}p_{\mathrm s}^2(2\tau_{e,1}-\tau_{\mathcal E,\mathrm L})
 \ln\left(1+\frac{\Lambda^2}{p_{\mathrm s}^2}\right)\Bigg].
 \end{aligned}
 \label{eq:screw-drag-integrated}
\end{equation}

For a static bend, only the term proportional to $k^2/p^2$ in the
range $|k|\ll p\ll p_{\mathrm s}$ contributes to the leading logarithm.
At long wavelengths the first three components of
eq.~\eqref{eq:d6-bulk-kernel}, after eliminating the rotational
sector, have the shear source
$\im\mu(k\hat{\boldsymbol y}+p_y\hat{\boldsymbol z})$.
The static transverse and longitudinal eigenvalues of the reduced
kernel are $-\mu Q^2$ and $-(K+4\mu/3)Q^2$ to leading order.
Projecting the source onto the two sectors in
eq.~\eqref{eq:d6-self-energy} and averaging $p_y^2$ to $p^2/2$ gives
\begin{equation}
 G(p^2;0,k)-G(p^2;0,0)
 \simeq\left[-\frac{\mu}{2}
 +2\mu\left(1-\frac{\mu}{K+4\mu/3}\right)\right]\frac{k^2}{p^2}.
\end{equation}
Using $c_{e,0}=3K$ and $c_{e,2}=2\mu$ and integrating over $p^2$
gives the first logarithm in eq.~\eqref{eq:screw-nonlocal}.
Changing the upper matching scale shifts the additive constant.

For a spatially uniform oscillation of the line ($k=0$), the
nonanalytic part of the inertia comes from transverse sound.
At small $p$ and $|\omega|\ll M$, the rotational Bianchi
identity suppresses the antisymmetric electric response by two
powers of $p$ or $\omega$. The symmetric shear and magnetic
coefficients in eq.~\eqref{eq:c3-explicit-constitutive-fields}
give, to first order in dissipation,
\[
 \mu_\omega\coloneqq\mu(1-\im\omega\tau_{e,2}),\qquad
 \rho_\omega\coloneqq\rho(1+\im\omega\tau_b).
\]
Only $P_{\parallel z}$ excites transverse sound at $k=0$.
Writing $g_z$ for the $z$ component of the first three entries of
$\boldsymbol g$, eq.~\eqref{eq:d6-induced-fields} gives
\[
 e_{\parallel z}^{\mathrm{ind}}
 =\mu_\omega(\im p g_z-P_{\parallel z}),\qquad
 b_z^{\mathrm{ind}}=-\im\omega\rho_\omega g_z .
\]
The Bianchi identity
$\im\omega b_z^{\mathrm{ind}}+\im p e_{\parallel z}^{\mathrm{ind}}=0$
then yields
\[
 (\mu_\omega p^2-\rho_\omega\omega^2)g_z
 =-\im p\mu_\omega P_{\parallel z}.
\]
Substituting back into $e_{\parallel z}^{\mathrm{ind}}$ and
projecting onto $yz$ gives a factor $p_y^2/p^2$, whose azimuthal
average is $1/2$. The sound contribution to the angular average
of $-e_{yz}^{\mathrm{ind}}$ is therefore
\begin{equation}
 G_{\rm sound}
 =\frac12\left[\mu_\omega
 -\frac{\mu_\omega^2p^2}{\mu_\omega p^2-\rho_\omega\omega^2}\right]
 =-\frac{\rho_\omega\omega^2}
 {2(p^2-\rho_\omega\omega^2/\mu_\omega)} .
 \label{eq:screw-sound-contact}
\end{equation}
The contact and pole terms cancel at $\omega=0$, as required by
$e_{\parallel z}^{\mathrm{ind}}=0$. At finite frequency the same
$\mu_\omega$ multiplies the source and $\im p g_z$, so it cancels
from the residue of the pole in $p^2$. Only $\tau_b$ enters the
numerator.

Both transport times enter the pole position,
\[
 \frac{\rho_\omega\omega^2}{\mu_\omega}
 =\frac{\omega^2}{c_{\mathrm T}^2}
 \left[1+\im\omega(\tau_b+\tau_{e,2})+O(\omega^2)\right].
\]
The radial integral of eq.~\eqref{eq:screw-sound-contact} gives,
up to terms analytic at $\omega=0$,
\[
 -\frac{\rho_\omega b^2\omega^2}{8\pi}
 \ln\frac{\Lambda^2}{-(\omega+\im0)^2\rho_\omega/\mu_\omega}.
\]
The shift of the pole changes the logarithm by
$-\im\omega(\tau_b+\tau_{e,2})+O(\omega^2)$, which contributes
only an analytic term at order $\omega^3$. The correction to the
residue multiplies the logarithm itself. Through order $\omega^3$
the nonanalytic part is therefore
\begin{equation}
 \left.\Sigma^R(\omega,0)\right|_{\mathrm{nonanalytic}}
 =-\frac{\rho b^2}{4\pi}\omega^2(1+\im\omega\tau_b)
 \ln\frac{\Lambda c_{\mathrm T}}{-\im(\omega+\im0)} .
\end{equation}
The imaginary part of the logarithm is
$(\pi/2)\operatorname{sgn}\omega$. It gives the radiative drag
$\rho b^2|\omega|/8$. Its product with $\im\omega\tau_b$ contributes
$-\rho b^2\tau_b|\omega|/8$ to
$-\operatorname{Re}\Sigma^R(\omega,0)/\omega^2$, as in
eq.~\eqref{eq:screw-nonlocal}.
\endgroup

\section{Numerical evaluation}
\label{app:numerics}

\readedit{To obtain the bending-wave curves in section~\ref{sec:dislocation-dynamics},
we compute the induced electric field from
eqs.~\eqref{eq:d6-induced-fields} and~\eqref{eq:d6-bulk-kernel}.
We combine the resulting self-energy in
eq.~\eqref{eq:d6-gauge-subtraction} with the local core response
in eq.~\eqref{eq:d6-line-pole}.
We retain the gauge terms through the derivative order of
section~\ref{sec:two-form-action}, with frequency-independent noise
fixed by dynamical KMS symmetry. The parameters are}
\begin{equation}
 \begin{aligned}
 &\rho={\mathcal I}=\mu=\kappa=1,\quad K=2,\quad
 c_{\mathcal E,0}=c_{\mathcal E,1}=c_{\mathcal E,2}=0.04,
 \\
 &(\tau_{e,0},\tau_{e,1},\tau_{e,2})=(0.002,0.008,0.004),
 \\
 & \tau_{\mathcal E,0}=\tau_{\mathcal E,1}=\tau_{\mathcal E,2}=0.05,
 \\
 &\tau_b=\tau_{\mathcal B}=0.002,\\
 &
 (\lambda_{01},\lambda_{10},\lambda_{11},\lambda_{12},\lambda_{21},\lambda_{22})
 \\ &\qquad=10^{-3}\bigl(1/\sqrt{0.24},\,2/\sqrt{0.02},\,3/\sqrt{0.02},\,4/\sqrt{0.02},\,5/\sqrt{0.08},\,6/\sqrt{0.08}\bigr),
 \\
 &\lambda_{b\mathcal B}=0.002,\quad
 M_{\mathrm c}=1,\quad\mathcal T_{\mathrm c}=0.49,\quad
 b=0.04,\quad\Lambda=4,
 \\
 &\zeta_{\mathrm c,0}=\zeta_{\mathrm c,z}=\zeta_{\mathrm c,t}=10^{-6},\quad
 \zeta_{\mathrm c,H}=10^{-7},\quad h_{\mathcal T}=2\times10^{-5},\quad h_M=10^{-5} .
 \end{aligned}
 \label{eq:d6-numerical-parameters}
\end{equation}
These dimensionless parameters give positive core inertias and
noise eigenvalues for both circular polarizations throughout the
plotted range.

For the low-frequency drag in eq.~\eqref{eq:d6-low-frequency-drag},
the parameters in eq.~\eqref{eq:d6-numerical-parameters} give
$\Lambda=4$ and $p_{\mathrm s}=5$. The crossover formula
\eqref{eq:screw-drag-integrated} gives $\zeta_{\mathrm{ind}}=6.28\times10^{-6}$ to first
order in the weight-four terms. Retaining these terms in the matrix
inversion gives $6.31\times10^{-6}$.

For the bulk dispersion curves in fig.~\ref{fig:d6-crossings}, we
retain all seven reversible corrections and set the dissipative
coefficients to zero. At each wave number $Q$ we solve the generalized
eigenvalue problem for the elastic stiffness and inertia matrices.
The eigenvalues are $\Omega_j^2(Q)$, and we plot their positive
square roots at $Q=k$. The bare bending-wave frequency $\omega_{0,s}(k)$ is given by
eq.~\eqref{eq:d6-core-reference-frequency}.

We integrate over the disk $|\boldsymbol p|<\Lambda$.
Changing $\Lambda$ requires rematching the local core coefficients. Writing
$p_\perp=|\boldsymbol p|$,
\begin{equation}
 \int\frac{\dd^2\boldsymbol p}{(2\pi)^2}F(\boldsymbol p)
 =\frac1{2\pi}\int_0^\Lambda p_\perp\,\dd p_\perp\,
 \langle F(p_\perp\cos\phi,p_\perp\sin\phi)\rangle_\phi .
 \label{eq:e-transverse-quadrature}
\end{equation}
The brackets denote the azimuthal average over $\phi$.
Isotropy allows the constitutive kernel to be evaluated with
$\boldsymbol q$ along $z$ and the source tensor rotated into that
frame. Eight equally spaced azimuths resolve the source average.
The equilibrium subtraction uses the same kernel and regulator
as the frequency-dependent response.

We use 260 wave numbers and 500 Gauss--Legendre nodes in
$p_\perp^2$, and verify convergence by increasing the number of
nodes to 900.

All attenuation curves in figs.~\ref{fig:d6-dispersion}--\ref{fig:d6-loss-channels} are obtained
by evaluating the bulk loss in eq.~\eqref{eq:d6-positive-work-balance}
at the bare bending-wave frequency $\omega_{0,s}$ and adding the core loss.
This calculation incorporates the damping of the bulk modes.
\rev{The markers in fig.~\ref{fig:d6-dispersion} instead show direct roots
of eq.~\eqref{eq:d6-line-pole}. The longitudinal rotational
contribution uses the source projection in
 eq.~\eqref{eq:d6-longitudinal-rotation-response}.}

To test the expansion in $b^2$ at fixed core drag, we use the
complex pole $\omega_{\mathrm{core},s}$ of the isolated line,
defined by $D^R_{\mathrm{core},s}(\omega_{\mathrm{core},s},k)=0$.
Expanding eq.~\eqref{eq:d6-line-pole} about this simple zero gives
\begin{equation}
 \omega_s=\omega_{\mathrm{core},s}
 +\frac{\Sigma^R(\omega_{\mathrm{core},s},k)}
 {\partial_\omega D^R_{\mathrm{core},s}(\omega_{\mathrm{core},s},k)}
 +O(b^4) .
 \label{eq:d6-perturbative-poles}
\end{equation}
This expansion retains the products of $b^2$ and the core drag
coefficients omitted in eq.~\eqref{eq:d6-plotted-poles}.
Table~\ref{tab:e-line-poles} compares the attenuation obtained from
eq.~\eqref{eq:d6-perturbative-poles} with direct solutions of
eq.~\eqref{eq:d6-line-pole}. At the main peak,
the two differ by approximately $2.4\%$ for $b=0.04$, with agreement
improving as the bulk coupling is reduced.
\begin{table}[tbp]
 \centering
 \begingroup\color{revision}
 \begin{tabular}{cccc}
 \hline
 $s$ & $b$ & $\Gamma$ from eq.~\eqref{eq:d6-perturbative-poles} & Direct pole $\Gamma$\\
 \hline
 $+1$ & $0.01$ & $7.56446\times10^{-5}$ & $7.57513\times10^{-5}$\\
 $+1$ & $0.04$ & $1.18393\times10^{-3}$ & $1.21240\times10^{-3}$\\
 $-1$ & $0.04$ & $1.18363\times10^{-3}$ & $1.21204\times10^{-3}$\\
 \hline
 \end{tabular}
 \endgroup
 \caption{\rev{Representative line-pole checks at $k=1.2668$, near
 the dominant attenuation maximum. The smaller Burgers magnitude
 tests convergence in the bulk coupling; the last two rows compare
 circular polarizations. Core coefficients are those of
 eq.~\eqref{eq:d6-numerical-parameters}.}}
 \label{tab:e-line-poles}
\end{table}

\bibliographystyle{JHEP}
\bibliography{references}
\end{document}